\documentclass[a4paper,11pt]{article}
\usepackage[hmargin=24mm,vmargin=23mm]{geometry}
\usepackage{amsmath,amssymb,amsthm,mathtools,booktabs,array}
\usepackage[T1]{fontenc}\usepackage{lmodern}
\usepackage{tikz}
\usepackage[hidelinks,hypertexnames=false]{hyperref}
\allowdisplaybreaks[2]
\newcommand{\E}{\mathbb E}\newcommand{\Pp}{\mathbb P}\newcommand{\R}{\mathbb R}\newcommand{\ind}{\mathbf 1}\newcommand{\Var}{\operatorname{Var}}\newcommand{\G}{\mathcal G}\newcommand{\F}{\mathcal F}\newcommand{\err}{\mathcal E}\newcommand{\NN}{\mathfrak N}\newcommand{\norm}[1]{\lVert #1\rVert_2}
\newtheorem{thm}{Theorem}[section]\newtheorem{lem}[thm]{Lemma}\newtheorem{prop}[thm]{Proposition}\newtheorem{cor}[thm]{Corollary}\theoremstyle{remark}\newtheorem{rem}[thm]{Remark}
\hypersetup{pdftitle={Brownian Information and Numerical Complexity of Markovian Approximations of the Volterra Square-Root Process},pdfauthor={Akihiro Tanaka}}
\begin{document}
\begin{center}
{\LARGE\bfseries Brownian Information and Numerical Complexity\par of Markovian Approximations of the\par Volterra Square-Root Process}\par\vspace{8pt}
{\large Akihiro Tanaka\footnotemark[1]}\par\vspace{8pt}
\end{center}
\footnotetext[1]{\raggedright Sumitomo Mitsui Banking Corporation, 1-1-2 Marunouchi, Chiyoda-ku, Tokyo 100-0005, Japan. Email: \texttt{tnkaki2000@gmail.com}.}
\setcounter{footnote}{1}
\begin{abstract}
How often must we observe the driving Brownian motion to estimate the variance at maturity $T$ in a rough volatility model? One might expect integrated variance to be easier to estimate because integration averages out short-term fluctuations. We show that the observation counts for the two tasks grow at the same exponential rate. We study a class of Markovian approximations of the Volterra square-root process in which positive sums of exponentials replace the singular kernel. We write $C_n$ for the value of the approximating kernel at zero. As $C_n$ grows to infinity and the target mean-square error $\epsilon_n$ tends to zero, the minimum number of observations $N_n$ for either quantity satisfies $\log N_n\sim c(T) C_n\log(1/\epsilon_n)$. We determine the constant $c(T)$ explicitly and show that it is independent of the mean reversion rate. Choosing each observation time adaptively from past observations does not improve this leading term, even under a bound on the expected number of observations. Two Euler schemes attain it on uniform grids. By contrast, two CIR schemes reproduce the limiting probability that terminal variance lies in an exponentially shrinking interval near zero using only polynomially many time steps in $C_n$. In the limiting model, even the entire Brownian path fails to determine either quantity at any fixed positive maturity.
\end{abstract}
\section{Introduction}
Exponential-sum approximations of singular Volterra kernels give finite-dimensional Markovian models for rough volatility \cite{ALP,AJEMulti,AK,BB}. We ask how many observations of the driving Brownian motion are needed to recover the variance at a fixed maturity. Averaging the variance over the life of the contract gives the same leading cost. In both cases this cost depends on the value of the approximating kernel at zero.

We study kernels $k_n$ approaching $t^{-\alpha}$, $0<\alpha<1/2$, with $C_n=k_n(0)$ tending to infinity. For an initial variance $x_0$, drift $b-\lambda x$ and diffusion coefficient $\nu\sqrt x$, the leading term in the logarithm of the observation count for mean-square error $\epsilon_n\to0$ is
\[
 \frac{\nu^2 C_n}{2b_\partial(T)}\log(1/\epsilon_n),\qquad
 b_\partial(T)=b+\frac{x_0T^{\alpha-1}}{\Gamma(\alpha)\Gamma(1-\alpha)} .
\]
The same asymptotic formula holds for integrated variance. Its response to the Brownian motion vanishes at maturity, but on each fixed interval ending strictly before maturity the martingale of conditional expectations of the integral determines the driving martingale by integration by parts. The separations used for the lower bound occur and persist within such an interval.

Mean reversion affects the distribution at maturity but drops out of this coefficient. The companion paper \cite{companion} identifies $b_\partial(T)$ as the smallest point in the support of the immigration measure governing the boundary law. The measure has no atom there. For the lower bound we use visits to arbitrarily small fixed neighbourhoods of this endpoint.

For a CIR process, the difficulty of strong approximation near zero depends on the dimension of the associated squared Bessel process. For fixed dimension $\delta\in(0,2)$, the lower bound of Hefter and Jentzen \cite{HJ} for the mean absolute error on an equidistant grid has exponent $\delta/2$. In our problem freezing the immigration at $y$ gives dimension $4y/(\nu^2 C_n)$. At the lower support endpoint, half this dimension is $2b_\partial(T)/(\nu^2 C_n)$. Related lower bounds for scalar equations appear in \cite{HHMG}, and strong approximation results for particular schemes in \cite{AlfonsiCIR,CR,DNA,HH}. Observation design matters in these questions \cite{HHadaptive,Yaroslavtseva}. Here each new time may depend on all previously observed times and values, and the observations are taken in chronological order. Each fixed neighbourhood of $b_\partial(T)$ carries positive limiting immigration mass on the boundary. Estimates at a fixed dimension give little information in this range unless one controls the constants as well as the exponents.

Two properties of the memory enter the proof. First, a visit to zero leaves the contribution of the past to the drift intact. We couple two paths by changing their Brownian bridges between observations, using auxiliary CIR processes to choose times at which both states vanish. The two immigration rates can differ even after such a visit. A function of the ratio of the two states gives a lower bound on the mass carried by pairs with a fixed relative separation. Second, part of this mass persists long after the short interval on which the bridges were changed. A first-kind resolvent converts the history of a process with zero external immigration into a nonnegative martingale. We stop this martingale before a new separation can be counted. The resulting time intervals are disjoint, so their contributions can be added.

For the limiting equation, Huber \cite{H} proves pathwise nonuniqueness for the rough CIR equation and joint uniqueness in law of the state and its Brownian motion. Neuman \cite{Neuman} gives an independent pathwise nonuniqueness result for rough Heston. For more general subcritical H\"older coefficients see \cite{Hkernel,XZ}. Each finite-kernel equation considered here has a unique strong solution. Our estimates concern the cost of recovering that solution before passing to the limit. In Section~\ref{sec:jointweak} the information lower bound yields a proof of pathwise nonuniqueness. At every prescribed maturity both the terminal and integrated variance retain randomness conditional on the entire Brownian path.

For pricing a European claim, an approximation to the terminal law may suffice \cite{BBweak,BBsim}. A common Brownian scenario also enters hedging comparisons and multilevel corrections, see \cite{ERhedge,Giles08,Giles15}. We compare the two tasks for the probabilities of intervals $[0,e^{-\theta C_n}]$. The discontinuity of each indicator approaches zero as the kernel varies. For instance, a final drift step in a splitting method can eliminate the entire premium of a variance put with strike $e^{-\theta C_n}$. We examine several terminal updates used in weak approximation \cite{AlfonsiVolterra,BBsim,Shinozaki}. Both CIR schemes considered below attain the boundary limit in polynomially many steps. For positive-part Euler with $x_0=\lambda=0$, the probability that the absolute terminal value lies in this window tends to zero on grids with $N_n\asymp e^{\theta C_n}$ steps. Increasing the exponent by any fixed positive amount recovers the boundary probability. On both grids the mean-square error of every estimator of the terminal state stays bounded away from zero.

Section~\ref{sec:setup} states the results. Section~\ref{sec:cir} treats a local CIR problem. Section~\ref{sec:transfer} proves the information lower bound and Section~\ref{sec:upper} gives the Euler upper bounds. Sections~\ref{sec:weak} and \ref{sec:mlmc} concern boundary probabilities and multilevel estimation, respectively. Appendices~\ref{app:regeneration} and \ref{app:equal} give additional estimates specific to equidistant observations.
\section{Setting and main results}\label{sec:setup}
\paragraph{Notation.}
For nonnegative quantities, $f\lesssim g$ means $f\le K g$ for a constant $K>0$ uniform over the indicated range. We write $f\gtrsim g$ if $g\lesssim f$, and $f\asymp g$ if both hold. Subscripts indicate allowed dependence of $K$. For positive $f,g$, $f\sim g$ means $f/g\to1$ in the stated limit.
For random variables, $Y\sim\mu$ means $Y$ has law $\mu$, and $\stackrel{d}{=}$ denotes equality in law. We use $\Rightarrow$ for weak convergence of finite measures or convergence in law. The normal law $\mathcal N(m,v)$ has mean $m$ and variance $v$.

We denote the gamma and beta functions by $\Gamma$ and $\mathrm B$, respectively. We write $\delta_0$ for the unit mass at zero and $*$ for convolution on $[0,\infty)$. In particular, $(f*\mu)(t)=\int_{[0,t]}f(t-s)\,\mu(ds)$, with $\mu(ds)=g(s)\,ds$ for $f*g$.

Fix $0<\alpha<1/2$, $H=1/2-\alpha$ and $k(t)=t^{-\alpha}$. Let
\[
 k_n(t)=\sum_{j=1}^{\mathsf J_n}w_{n,j}e^{-\lambda_{n,j}t},\qquad
 w_{n,j}>0,\quad \lambda_{n,j}>0,
\]
where repeated rates are combined. Write $C_n=k_n(0)$, $\eta_n=C_n^{-1/\alpha}$, $\Lambda_n=\max_j\lambda_{n,j}$. We assume that
\begin{equation}\label{eq:kernel}
 \begin{gathered}
 0<k_n(t)\le k(t),\qquad k_n(t)\to k(t)\quad(t>0),\qquad C_n\to\infty,\\
 d_n\asymp\eta_n^{-1},\qquad \Lambda_n\eta_n=O(1),\qquad
 k_n(t)\ge c_S t^{-\alpha}\quad(\eta_n\le t\le S)
 \end{gathered}
\end{equation}
for every fixed $S>0$, where the first-kind resolvent $L_n$ satisfies $k_n*L_n=1$. We write
\[
 L_n=C_n^{-1}\delta_0+\ell_n(t)dt,\quad d_n=C_n\ell_n(0),\quad m_n=-C_n\ell_n'\ge0.
\]
In particular $\int_0^t m_n=d_n-C_n\ell_n(t)$ and $g_n=k_n/C_n$ satisfies $g_n'=-d_ng_n+m_n*g_n$, $g_n(0)=1$. By expansion at infinity of the Laplace transform, $d_n=\sum_j w_{n,j}\lambda_{n,j}/C_n$ and $m_n(0)=\sum_j w_{n,j}\lambda_{n,j}^2/C_n-d_n^2\le\Lambda_n^2$. We use $L(t)=t^{\alpha-1}/(\Gamma(\alpha)\Gamma(1-\alpha))$ for the limiting resolvent density.

Examples based on positive exponential-sum quadrature are given in \cite{companion}. The estimates below use \eqref{eq:kernel} and the positivity of the finite exponential representation, independently of the placement of the nodes or the number of factors.

Let $B$ be a standard Brownian motion. For $x_0,b,\lambda\ge0$, $x_0+b>0$, $\nu>0$, the regularized process is the nonnegative strong solution of
\begin{equation}\label{eq:cont}
 dX_t^n=\{C_nb+C_nx_0\ell_n(t)-(d_n+\lambda C_n)X_t^n+(m_n*X^n)(t)\}dt+\nu C_n\sqrt{X_t^n}\,dB_t,
 \quad X_0^n=x_0.
\end{equation}
Equivalently, $X^n$ solves the Volterra equation with kernel $k_n$, drift $b-\lambda X^n$ and diffusion coefficient $\nu\sqrt{X^n}$. Fix $T>0$. We call $x_0=\lambda=0$, $b>0$ the basic model. Put
\[
 I_n(t)=b+x_0\ell_n(t)+C_n^{-1}(m_n*X^n)(t),\qquad
 b_\partial(t)=b+x_0L(t),\qquad \gamma_T=2b_\partial(T)/\nu^2.
\]
In particular $b_\partial(T)>0$ even when $b=0$.

\subsection{Observation rules}
A rule observes $B$ at $0=t_0<t_1<\cdots<t_J=T$. The next time is measurable with respect to the record $\mathcal H_j=\sigma(\mathcal U,(t_i,B_{t_i})_{i\le j})$, where $\mathcal U$ is uniform on $[0,1]$, independent of $B$ and shared by the observation rule and the estimator. We count the observation at $T$ and take $B_0=0$ as given. We repeat $T$ after termination. The full record is $\mathcal H=\bigvee_j\mathcal H_j$. This convention excludes returning to a past interval to insert observations and monitoring the path between samples. All rules may use the model parameters.

For $1\le p<\infty$, write
\begin{equation}\label{eq:info}
 \err_{p,n}^{\mathsf c}(N)=\inf_{\mathcal H,D}\E|X_T^n-D|^p,\qquad
 \NN_{p,n}^{\mathsf c}(\epsilon)=
 \min\{N\in\mathbb N:\err_{p,n}^{\mathsf c}(N)\le\epsilon\}.
\end{equation}
Here $D\in L^p(\mathcal H)$ and $\mathsf c$ specifies the records allowed. We consider the uniform grid with $N$ cells, deterministic partitions with $J\le N$, chronological rules with $J\le N$ almost surely, and chronological rules with $\E J\le N$. The last class contains the other three. On the uniform grid put $h=T/N$, $t_j=jh$, $\pi_h(t)=h\lfloor t/h\rfloor$ and $\G_j=\sigma(B_{ih}:0\le i\le j)$. We abbreviate its squared error by $\err_n(N)=\E\Var(X_T^n\mid\G_N)$ and its complexity by $\NN_n$. For each fixed $n$, dyadic conditional expectations converge in $L^p$, so the minimum exists for $\epsilon>0$.

We also consider integrated variance $A_T^n=\int_0^T X_s^n\,ds$. For this target we use \eqref{eq:info} with $A_T^n$ in place of $X_T^n$. Each optimization concerns a single target. The notation $\err_n$ without a moment index always refers to the terminal state.

\begin{thm}[Brownian information]\label{t:main}
Assume \eqref{eq:kernel} and \eqref{eq:cont}. For either target $X_T^n$ or $A_T^n$, each of the four observation classes and each fixed $1\le p<\infty$, put $z_n=(\log N_n)/C_n$.
\begin{enumerate}
\item If $(z_n)$ is bounded, then $\liminf_n\err_{p,n}^{\mathsf c}(N_n)>0$.
\item If $z_n\to\infty$, then
\begin{equation}\label{eq:main}
 \lim_n\frac{-\log\err_{p,n}^{\mathsf c}(N_n)}{z_n}=\gamma_T .
\end{equation}
Each Euler scheme in Section~\ref{sec:upper} attains this limit on the uniform grid, using its terminal value for $X_T^n$ and its left Riemann sum for $A_T^n$.
\end{enumerate}
Consequently for every $\epsilon_n>0$ tending to zero,
\begin{equation}\label{eq:cost}
 \log\NN_{p,n}^{\mathsf c}(\epsilon_n)
 \sim \frac{\nu^2}{2b_\partial(T)}C_n\log(1/\epsilon_n).
\end{equation}
\end{thm}
The target in \eqref{eq:cost} is the $p$th absolute moment of the error. For an $L^p$ norm target $\epsilon_n$, replace $\epsilon_n$ by $\epsilon_n^p$. In particular, along any sequence the minimum error tends to zero if and only if $\log N_n/C_n\to\infty$. The upper bound uses the uniform grid. A partition that concentrates observations on only part of the time interval can have a larger error.

\begin{cor}[Accuracy scales]\label{c:expmain}
Under the assumptions of Theorem~\ref{t:main}, fix $1\le p<\infty$ and $0<\zeta<\gamma_T$. For all sufficiently large $n$ and every integer $N\ge1$,
\begin{equation}\label{eq:allN}
 c_\zeta N^{-(\gamma_T+\zeta)/C_n}
 \le \err_{p,n}^{\mathsf c}(N)
 \le K_\zeta N^{-(\gamma_T-\zeta)/C_n}
\end{equation}
for both targets in each of the four classes. In particular, for the terminal state on the uniform grid and for each $r>0$,
\begin{equation}\label{eq:expmain}
 \lim_n\frac{\log\NN_n(C_n^{-r})}{C_n\log C_n}
 =\lim_n\frac{\log\NN_n(e^{-rC_n})}{C_n^2}
 =\frac{\nu^2 r}{2b_\partial(T)}.
\end{equation}
For every sufficiently small fixed $\epsilon>0$, $\log\NN_n(\epsilon)\asymp C_n$. Both conclusions hold for either target and all the classes and moments in \eqref{eq:info}.
\end{cor}
\begin{proof}
If either bound in \eqref{eq:allN} failed, we could choose $n_j\to\infty$ and $N_j$ so that the ratio of the error to the corresponding power of $N_j$ tends to zero for the lower bound or to infinity for the upper bound. Pass to a subsequence with $z_j=(\log N_j)/C_{n_j}$ bounded or tending to infinity. In the bounded case part 1 of Theorem~\ref{t:main} and the zero estimator, using the uniform moments proved in Section~\ref{sec:transfer}, rule out both possibilities. When $z_j\to\infty$ the logarithm of the ratio is $(\zeta+o(1))z_j$ for the lower bound and $(-\zeta+o(1))z_j$ for the upper bound by \eqref{eq:main}. This also gives a contradiction. The four classes admit common constants by taking the minimum and maximum, respectively.

Substitute the two shrinking targets in \eqref{eq:cost}. For fixed $\epsilon<c_\zeta$, the lower bound in \eqref{eq:allN} requires $\log N\ge C_n\log(c_\zeta/\epsilon)/(\gamma_T+\zeta)$, and the upper bound suffices as soon as $\log N\ge C_n\log(K_\zeta/\epsilon)/(\gamma_T-\zeta)$.
\end{proof}

\subsection{Boundary probabilities}
The companion paper \cite[Theorem 6.3 and Corollary 6.10]{companion} gives a nonzero finite measure $\mu_T$ with $\inf\operatorname{supp}\mu_T=b_\partial(T)$ and
\[
 p_\theta(T)=\lim_n\Pp(X_T^n\le e^{-\theta C_n})
 =\int e^{-2\theta y/\nu^2}\mu_T(dy),\qquad \theta>0 .
\]
Thus another expression for the constant in \eqref{eq:main} is
$\gamma_T=\lim_{\theta\to\infty}(-\log p_\theta(T))/\theta$.
Indeed, for each $a>b_\partial(T)$ the integral over $[b_\partial(T),a)$ is bounded below by $\mu_T([b_\partial(T),a))e^{-2\theta a/\nu^2}$, and the entire integral is at most $\mu_T(\R)e^{-\gamma_T\theta}$. For depth zero we write $p_0(T)=\mu_T(\R)$, the limit for shrinking windows of subexponential depth.
\begin{thm}[Separation of marginal boundary resolution and strong approximation]\label{t:separation}
Assume \eqref{eq:kernel} and fix $\theta>0$. In the basic model, preservation of $p_\theta(T)$ by the signed Euler scheme, using $|Y_N|$ in place of $X_T^n$, requires $N_n\gtrsim C_n^2e^{\theta C_n}$. For positive-part Euler in \eqref{eq:ppeuler}, let $N_n\asymp e^{\mathsf B C_n}$ with fixed $\mathsf B>0$ and $h=T/N_n$. In the same model,
\[
 \lim_{n\to\infty}\Pp\bigl(|Y_T^h|\le e^{-\theta C_n}\bigr)=
 \begin{cases}
 p_\theta(T),&\mathsf B>\theta,\\
 0,&0<\mathsf B\le\theta .
 \end{cases}
\]
A frozen-memory CIR scheme preserves the profile with $N_n=\lceil C_n^{2/\alpha-1+\gamma}\rceil$, for every fixed $\gamma>0$. A conditional-mean interpolation CIR scheme, defined by its ideal transitions and affine transform, preserves it with $N_n=\lceil C_n^{3/(2\alpha)+\gamma}\rceil$. The two CIR assertions extend to general parameters in \eqref{eq:cont} and to windows $a_n\to0$ with $\log(1/a_n)/C_n\to\theta\in[0,\infty)$, including fixed positive multiples of these windows.
\end{thm}
\begin{cor}[Obstruction to uniform power rates]\label{c:w66mlmc}
There are no fixed finite $a\ge0$, $\beta>0$, $P_0>0$, $K>0$ for which
\begin{equation}\label{eq:impossibility}
 \err_n(N)\le KC_n^ah^\beta
\end{equation}
holds for all sufficiently large $n$ and all equal grids $h\le C_n^{-P_0}$. For $Y_{n,l}$ measurable on the dyadic grid of $2^l$ cells with $h_l=T2^{-l}$ and $Y_{n,l}\to X_T^n$ in $L^2$ for each fixed $n$, the same impossibility applies to
\begin{equation}\label{eq:mlmcimpossibility}
 \Var(Y_{n,l+1}-Y_{n,l})\le KC_n^a h_l^\beta
\end{equation}
on all sufficiently fine levels $h_l\le C_n^{-P_0}$.
\end{cor}
Section~\ref{sec:mlmc} proves this corollary and gives quantitative work bounds. Table~\ref{tab:summary} compares Brownian observations with the number of steps needed for a marginal probability. In particular the positive-part Euler scheme of Theorem~\ref{t:separation} resolves a boundary window on grids for which Theorem~\ref{t:main} gives a strictly positive lower limit for the mean-square error.
\begin{table}[htbp]\centering
\small
\begin{tabular}{@{}p{.31\linewidth}p{.29\linewidth}p{.31\linewidth}@{}}\toprule
Method & Target & Observations or steps\\\midrule
All four observation classes & Mean-square error $C_n^{-r}$, $r>0$ & $\log N\sim r C_n\log C_n/\gamma_T$ \\
Signed Euler & Positive depth $\theta$ & necessary $\gtrsim C_n^2 e^{\theta C_n}$, sufficient $e^{a C_n^2}$ for $a>\theta/\gamma_T$\\
Positive-part Euler & $|Y_T^h|\le e^{-\theta C_n}$ & For $N_n\asymp e^{\mathsf B C_n}$, resolution if and only if $\mathsf B>\theta$\\
Drift-terminal splitting & Positive depth $\theta$ & necessary $\gtrsim C_n e^{\theta C_n}$\\
Exact pure-diffusion terminal & Two depths $\theta_1<\theta_2$ & necessary $\gtrsim C_n^2 e^{\theta_1 C_n}$\\
Frozen-memory CIR & Boundary profile & sufficient $C_n^{2/\alpha-1+\gamma}$\\
Conditional-mean CIR & Boundary profile & sufficient $C_n^{3/(2\alpha)+\gamma}$\\\bottomrule
\end{tabular}
\caption{Strong approximation and marginal boundary probabilities in the basic model. The first row gives the minimum observation budget for either terminal or integrated variance. The other rows count time steps, with ideal transitions for the CIR schemes. Here $\mathsf B,\gamma>0$ are fixed and the terminal splitting stages have length at least a fixed multiple of the mesh. See Theorems~\ref{t:main}, \ref{t:separation} and \ref{t:splitlimits} and Corollaries~\ref{c:emwindow} and \ref{c:ppwindow}.}\label{tab:summary}
\end{table}
\section{Dimension-uniform CIR information estimates}\label{sec:cir}
On a short interval the rescaled state has the form
\begin{equation}\label{eq:cir}
 dZ_t=(a(t)-\kappa Z_t)dt+2\sqrt{Z_t}\,dB_t,\qquad Z_0=0,
\end{equation}
with $0\le\kappa\le\bar\kappa$, and $0<\delta\le\bar\delta<1$. All constants are uniform in the indicated range. The rate $a(t)$ will lie between $(1-\varepsilon)\delta$ and $\delta$. The first two estimates concern $a(t)=\delta$. For $\kappa=0$ and $a(t)=\delta$, this is a squared Bessel process (BESQ) of dimension $\delta$.

We use $\operatorname{Gamma}(a,b)$ for the gamma law with shape $a>0$ and rate $b>0$, or equivalently scale $1/b$. Its Laplace transform at $w\ge0$ is $(1+w/b)^{-a}$.
\begin{lem}[Initial separation]\label{l:w30seed}
Use a common Brownian path of length $a_0\in[0,1]$, followed by a unit interval on which two paths have the same terminal increment and independent bridges. If $Z^1,Z^2$ denote the terminal values of the corresponding CIR solutions, then
\[
 c\delta\le\E|Z^1-Z^2|\le4\delta.
\]
\end{lem}
\begin{proof}
The upper bound follows from the first moments. For the lower bound, consider a single copy. Reveal the Brownian path up to $t=a_0+1-\tau$ for some sufficiently small fixed $\tau\in(0,1/2)$, together with the increment over the entire unit cell. This determines the last increment $B_{t+\tau}-B_t$ but leaves the bridge on $[t,t+\tau]$ independent of the revealed data. The law of $Z_t$ is gamma with shape $\delta/2$ and scale $2(1-e^{-\kappa t})/\kappa$ (interpreted as $2t$ for $\kappa=0$). The scale lies in a compact subset of $(0,\infty)$, so every fixed compact interval $[u,v]\subset(0,\infty)$ with positive length has probability at least $c_{u,v}\delta$.

On a positive state interval the square root $R=\sqrt Z$ has additive noise and drift $b_{\delta,\kappa}(R)=(\delta-1)/(2R)-\kappa R/2$. Choose $r_*>0$ so small that $(1-\bar\delta)/(18r_*^2)-\bar\kappa/2>0$. This gives a uniform lower bound $b'_{\delta,\kappa}\ge c_*>0$ on $[r_*/2,3r_*]$. The drift and its derivative are also uniformly bounded there. Start with $R_t\in[r_*,2r_*]$. Let $B_*$ and $L_*$ bound the absolute drift and its Lipschitz constant on that interval. Choose $0<\tau<1/2$ with $B_*\tau\le r_*/8$, set $e_*=r_*/8$, and fix a smooth bridge shape $\varphi$ vanishing at both endpoints, positive inside, with $\|\varphi\|_\infty\le r_*/8$. The paths driven by $w_1(v)=ev/\tau$ and $w_2=w_1+\varphi$ for $|e|\le e_*$ stay in the compact interval since before a first exit their displacement is at most $3r_*/8$. The choices are independent of $\delta,\kappa,a_0$. Their difference satisfies $D(v)=\varphi(v)+\int_0^v a_1(u)D(u)du$ with $a_1\ge c_*$. Hence $D(\tau)\ge c_*\int_0^\tau\varphi>0$. By Gronwall, changing either driving path by at most $\varepsilon$ in sup norm changes the square-root state by at most $\varepsilon e^{L_*\tau}$ up to the first exit. Choose $\varepsilon e^{L_*\tau}<\min(r_*/16,c_*\int_0^\tau\varphi/4)$. This precludes an exit and gives a uniform positive separation of the two terminal squared-state sets. Each neighborhood has strictly positive Brownian-bridge probability independent of the initial state and parameters. The terminal increment $e=B_{t+\tau}-B_t$ is independent of the history through $t$, so $\Pp(|e|\le e_*)=2\Phi(e_*/\sqrt{\tau})-1>0$ uniformly in $\delta,\kappa,a_0$, where $\Phi$ is the standard normal distribution function. The conditional $L^1$ information error is thus bounded below on an event of probability at least $c\delta$. Removing the additional observations cannot reduce this error. Finally, conditional on the full common prefix of length $a_0$ and the common cell increment, the two terminal states are independent with the same conditional law. Integrating the conditional absolute-error functional at a value drawn from this law gives at least its infimum over all constant predictions, and hence the copy distance dominates the optimal $L^1$ error for the original observations. This gives the stated lower bound.
\end{proof}
\begin{lem}[Survival after a positive time]\label{l:w30survival}
For $0<s<t\le1$ and $s/t\le4/5$, the constant-immigration process satisfies
\[
 \Pp(\inf_{s\le u\le t}Z_u>0)\asymp\delta(s/t)^{1-\delta/2}.
\]
For $\kappa=0$ the probability is the regularized incomplete beta function $I_{s/t}(1-\delta/2,\delta/2)$.
\end{lem}
\begin{proof}
First take $\kappa=0$. Put $a=\delta/2$ and let $G_a\sim\operatorname{Gamma}(a,1)$ and $G_{1-a}\sim\operatorname{Gamma}(1-a,1)$ be independent. The BESQ hitting time of zero from $z>0$ has the law of $z/(2G_{1-a})$. Since $Z_s\stackrel{d}{=}2sG_a$, the Markov property gives
\[
 \Pp\Bigl(\inf_{s\le u\le t}Z_u>0\Bigr)
 =\Pp\Bigl(\frac{sG_a}{G_{1-a}}>t-s\Bigr)
 =\Pp\Bigl(\frac{G_{1-a}}{G_{1-a}+G_a}<\frac st\Bigr).
\]
The ratio $G_{1-a}/(G_{1-a}+G_a)$ has density $x^{-a}(1-x)^{a-1}/\mathrm B(1-a,a)$ on $(0,1)$ by the change of variables to the ratio and the sum. Since $1/\mathrm B(1-a,a)\asymp a$ and $(1-x)^{a-1}\asymp1$ for $0<x\le4/5$, integration gives the bounds.

The hitting law also follows by substituting $\Pp(G_{1-a}<z/(2t))$ into the backward equation $\partial_t f=\delta\partial_z f+2z\partial_{zz} f$ with $f(0,z)=1$ for $z>0$ and $f(t,0)=0$. Stopping the bounded solution before zero and an upper level, then letting the level increase, identifies the survival probability at its continuity points and hence everywhere. The CIR time change $Z_t=e^{-\kappa t}R_{(e^{\kappa t}-1)/\kappa}$, with $R$ a BESQ, replaces $s/t$ by a ratio comparable to it and no larger. The bounds follow uniformly.
\end{proof}
\subsection{Separation under a common noise}
We allow the immigration in \eqref{eq:cir} to depend on the past. We use either deterministic continuous immigration or a continuous function of time and finitely many coordinates of the form $\int_0^t e^{-\rho(t-s)}Z_sds$, Lipschitz in these coordinates and bounded between $(1-\varepsilon)\delta$ and $\delta$. The constants in the estimates below are independent of the number of coordinates and the Lipschitz constant. Existence follows by adjoining the coordinates, extending the diffusion as $2\sqrt{x_+}$ and using weak existence for continuous coefficients of linear growth. The local time at zero of the difference of two solutions driven by the same Brownian motion vanishes, since its quadratic variation density is at most four times the absolute difference. Indeed the occupation formula with weight $1/|x|$ gives this assertion for the right and left local times. The same argument at zero for a single solution and Tanaka's formula give nonnegativity. Tanaka's formula for the difference and Gronwall's inequality, including the coordinate differences, give pathwise uniqueness and hence strong existence. Comparison with the constant upper immigration follows by applying the same argument to the positive part.

Fix $0<\vartheta\le1/8$. In this section put
\[
 q=1+\vartheta\delta,\qquad m_0=1+\vartheta/4,\qquad
 R=1-e,\qquad 0<e\le\vartheta/16.
\]
For $x>0$ set $F(x,y)=x^q(R-y/x)_+^{m_0}$ and set $F(0,y)=0$. A positive value of $F$ requires a separation of at least $ex$.
\begin{lem}\label{l:cone}
Suppose the two states have common noise, common damping $\kappa$, and respective immigration rates $u,v\in[(1-\varepsilon)\delta,\delta]$. If $\varepsilon\le\vartheta/16$ and $\delta\le\vartheta e/2048$, then in $x>0$, $0\le y<Rx$ the drift operator satisfies
\begin{equation}\label{eq:cone}
 (\mathcal L+q\kappa)F(x,y)\ge c_\vartheta\delta F(x,y)/x .
\end{equation}
The inequality holds up to the first exit, with zero value assigned at exit.
\end{lem}
\begin{proof}
For $r=y/x$, $f(r)=(R-r)^{m_0}$, the mixed derivative in $\mathcal L$ has coefficient $4\sqrt{xy}$. Differentiation gives
\begin{align*}
 x^{1-q}(\mathcal L+q\kappa)F
 &=q(u+2(q-1))f+[v-ru+4(q-1)(\sqrt r-r)]f'\\
 &\quad+2r(1-\sqrt r)^2f'' .
\end{align*}
The minimum occurs at $u=(1-\varepsilon)\delta$, $v=\delta$. Write $w=R-r$. After division by $f$ the minimum equals
\[
 \delta q(1-\varepsilon+2\vartheta)
 -\frac{m_0\delta}{w}\{1-r+\varepsilon r+4\vartheta(\sqrt r-r)\}
 +\frac{2m_0(m_0-1)r(1-\sqrt r)^2}{w^2}.
\]
For $r\le1/256$, $w>49/50$. Since $1-r=w+e$,
\[
 \frac{1-r+\varepsilon r+4\vartheta(\sqrt r-r)}{w}
 =1+\frac{e+\varepsilon r+4\vartheta(\sqrt r-r)}{w}
 \le 1+\frac{3\vartheta/8}{49/50},
\]
where $e,\varepsilon\le\vartheta/16$ and $\sqrt r\le1/16$. The absolute value of the middle term divided by $\delta$ is at most
$(1+\vartheta/4)(1+(3\vartheta/8)/(49/50))\le1+3\vartheta/4$,
whereas the first term divided by $\delta$ is at least $1+31\vartheta/16$.
For $r\ge1/256$, multiply the expression by $w/m_0$. The negative term has magnitude at most $2\delta$. The last term is at least
\[
 (m_0-1)r(w+e)^2/(2w)\ge2(m_0-1)re\ge\vartheta e/512.
\]
This proves \eqref{eq:cone}.

For the stopped It\^o formula first keep $x>1/k$, $x+y<k$ and $R-y/x>1/k$. The function extends smoothly across $y=0$ there. The contributions from the first and third boundaries are bounded by $k^{-q}$ and $k^{-m_0}\sup x^q$, respectively. Comparison with constant-immigration CIR processes gives finite moments of the suprema on bounded intervals, so the contribution from the second boundary tends to zero as well. Thus the submartingale inequality for $e^{q\kappa t}F$ holds with killing at exit. The argument also applies with an additional bounded stopping time and any deterministic exponential weight giving nonnegative drift in the stopped region.
\end{proof}

\subsection{Coupling at zeros of comparison processes}
For $0<r<1$ define
\[
 J_r(x,y)=(x\vee y)\ind_{\{x\wedge y\le r(x\vee y)\}},\quad
 a_0=1-\delta/2,\qquad \beta_\delta=\frac{q/a_0-1}{2-q}.
\]
In particular $\beta_\delta/\delta\to1/2+\vartheta$.
\begin{prop}\label{p:local}
For fixed $\vartheta$, take $\varepsilon$ and then $e$ sufficiently small, and let $\delta>0$ be sufficiently small. On $[0,1]$ consider any chronological rule with expected cell count at most $M\ge1$. There is a coupling with identical observation records and correct Brownian marginals such that
\begin{equation}\label{eq:separate}
 \E J_R(Z^1_1,Z^2_1)\ge c\delta M^{-\beta_\delta}.
\end{equation}
For any fixed $m>2$ there is a second coupling with the same record property. With $d_*=c_*\delta/(1+|\log\delta|+\beta_\delta\log(8M))$ it satisfies
\begin{equation}\label{eq:hit}
 \Pp\left(\sup_{t\le1}|Z^1_t-Z^2_t|\ge e d_*\right)
 \ge c_m(\delta M^{-\beta_\delta})^{m/(m-1)} .
\end{equation}
Here $c_*>0$ is a sufficiently small constant. All constants are uniform over the rules and the stated immigration functions.
\end{prop}
\begin{proof}
Insert the seven points $j/8$, leaving each scheduled time unchanged when an inserted point comes first. On each side run an upper CIR process with immigration $\delta$ on the same noise as the state. Start at $s=0$ and repeat the following construction at simultaneous zeros of the two upper processes up to time $1/2$. At such a time both states vanish. Their memory coordinates keep their current values.

At $s$ the next observation time $v>s$ has already been scheduled from the record through $s$. If $s$ is inside a cell, its left endpoint determines the pending time through the record available there. The rule receives no report of the zero at $s$. Write $l=v-s\le1/8$. Draw a common increment $G$ of law $N(0,l)$ and two independent standard bridges $\beta^i$, independent of $G$ and the starting histories. Use $(t/l)G+\sqrt l\,\beta^i(t/l)$ for the increments up to $l$. From $v$ onwards use a fresh common Brownian path until the next simultaneous zero of the upper processes, including $v$ itself if both upper states vanish there. If there is no such zero by $1/2$, continue with the common path to time one. On this extension the upper processes preserve their order at $v$ by pathwise uniqueness. For each trial keep a full common continuation from $v$ to time one, using its increments only up to a restart if one occurs. Call the trial successful if the larger upper process at $v$ stays positive through time one on this continuation.

First allow at most $k$ trials, using common noise after the last bridge. At a trial start the two Brownian positions coincide. This holds initially, at every bridge endpoint by the shared increment, and throughout each common segment. Conditional on the histories and the seed at $s$, $l$ is known and the displayed bridge construction gives each marginal the Wiener law up to $v$, with no intervening observation. Given both histories through $v$, the next simultaneous zero is a stopping time for the new common Brownian motion. Write $\xi$ for this zero time, taking $\xi=\infty$ if there is no such time. On $\{\xi\le1/2\}$ the histories used for the next trial include the common increments only through $\xi$. In particular they exclude the unused tail on which success of the hypothetical continuation is evaluated. By backward induction on the number of trials remaining, the continuation from a restart has Wiener law in each marginal conditional on both histories there. The strong Markov property of the common Brownian motion therefore gives the same marginal law as retaining its whole continuation. This proves the induction, starting with the case of no remaining trial. In particular the original seed and either path have the prescribed product law, and the two records agree.

Each trial consumes a distinct endpoint of the augmented record. The original rule has expected count at most $M$ by the marginal law just proved. Thus the expected number of augmented endpoints is at most $M+7$ in the truncated construction, so the probability of reaching trial $k$ is at most $(M+7)/k$. Couple all truncations using the same successive draws. The events of reaching trial $k$ decrease to a null event. Thus both paths eventually stabilize almost surely as the cutoff increases, and their marginal laws are unchanged. The resulting trial count has expectation at most $M+7$ by the same endpoint bound. All two-process It\^o calculations below are on the fresh common continuations.

Let $\E_s$ denote expectation conditional on the seed and both histories at $s$. Order the true states at $v$ as $x\ge y$. On rescaling time and state by $l$, the upper processes satisfy Lemma~\ref{l:w30seed} with zero prefix and damping $\kappa l$. On each side the conditional mean discrepancy from the upper process is at most $\varepsilon\delta l$ by comparison and the mean equation. The triangle inequality therefore costs at most $2\varepsilon\delta l$ in the lower bound for the mean gap. For the square-root moment of either upper state the gamma law gives a factor $\Gamma((1+\delta)/2)/\Gamma(\delta/2)=O(\delta)$ times a scale of order $\sqrt l$. We obtain
\[
 \E_s(x-y)\ge c_1\delta l,\qquad \E_s x\le2\delta l,\qquad
 \E_s\sqrt x\le K\delta\sqrt l ,
\]
where the first estimate holds for sufficiently small $\varepsilon$. The contribution to the first expectation from $y>(1-c_2)x$ or $x<c_3 l$ is at most $(2c_2+K\sqrt{c_3})\delta l$. Choose $c_2,c_3$ small and $e<c_2/2$. On the remaining event $F(x,y)\ge(c_3 l)^{q-1}(c_2/2)^{m_0}x$. Hence
\begin{equation}\label{eq:seed}
 \E_s F(x,y)\ge c\delta l^q .
\end{equation}

For trial $i$ write $v_i$ for the bridge endpoint and $x_i\ge y_i$ for the ordered states there. Retain these labels on the fresh common continuation $(X^i_t,Y^i_t)$ and let $\zeta_i$ be the first exit from $x>0$, $y<Rx$, taking $\zeta_i=v_i$ if the pair starts outside and $\zeta_i=\infty$ if it stays inside through time one. Conditional on the seed and both histories through $v_i$, Lemma~\ref{l:cone} gives, on reaching trial $i$,
\[
 \E_{v_i}\big[F(X^i_1,Y^i_1)\ind_{\{\zeta_i>1\}}\big]
 \ge e^{-q\kappa(1-v_i)}F(x_i,y_i).
\]
On $\{\zeta_i>1\}$ the upper process corresponding to $x_i$ stays positive throughout $[v_i,1]$. The larger upper process at $v_i$ dominates it under common noise, even if the two orderings at $v_i$ differ. Hence this trial succeeds, there is no restart, and the ordered terminal states are those on the continuation. A return to the region after exit contributes nothing to the displayed expectation.

Successes are disjoint. If the upper process of the first original copy is positive throughout $[1/2,1]$, some trial succeeds, for otherwise the larger upper process in the last trial would reach zero by time one. At that time both upper processes would vanish, necessarily after $1/2$ since an earlier zero would start another trial. This gives a lower bound $c_0\delta$ for the probability of a success by Lemma~\ref{l:w30survival}. Conversely, given a trial start, success requires one of the two upper processes to stay positive on the relative interval $[l,1/2]$. Its conditional probability is at most $K\delta l^{a_0}$ by the same lemma.

Sum over trials reached, with lengths $l_i$ and count $K_*$. Writing $S_i$ for the event that trial $i$ is reached and succeeds, we have
\[
 c_0\delta\le\sum_i\Pp(S_i)\le K\delta\,\E\sum_{i=1}^{K_*}l_i^{a_0}.
\]
Thus $\E\sum_i l_i^{a_0}\ge c$. H\"older's inequality on the product of probability and counting measure gives
\begin{equation}\label{eq:length}
 \E\sum_i l_i^q\ge(\E\sum_i l_i^{a_0})^{q/a_0}
 (\E K_*)^{1-q/a_0}\ge c(8M)^{1-q/a_0}.
\end{equation}
Here the event of reaching trial $i$ and its length $l_i$ are known at the start of that trial. The count $K_*$ enters only after summing the conditional inequalities. For the ordered terminal values $X\ge Y$, sum the killed expectations over the disjoint survival events and then use \eqref{eq:seed} at the trial starts. Tonelli's theorem gives
\[
 \E F(X,Y)\ge e^{-q\bar\kappa}\E\sum_{i=1}^{K_*}F(x_i,y_i)
 \ge c\delta\,\E\sum_{i=1}^{K_*}l_i^q
 \ge c'\delta (8M)^{1-q/a_0}.
\]
Since $F(X,Y)\le J_R(X,Y)^{2-q}(X^2)^{q-1}$ and $\E X^2\le K\delta$, the inequality
\[
 \E F(X,Y)\le(\E J_R(X,Y))^{2-q}(\E X^2)^{q-1}
\]
proves \eqref{eq:separate}.

For \eqref{eq:hit} add a stopping rule to the common continuation. In each trial consider the common extension inside the same region, beginning at $v$. If the first coordinate reaches or exceeds $d_*$ inside the region, use the common path for the rest of the unit interval and make no further trials. This includes immediate detection at $v$. Write $H_*$ for detection in any trial. If $\Pp(H_*)\ge c_0\delta/2$ the assertion follows. Otherwise, with probability at least $c_0\delta/2$, the first upper process stays positive on $[1/2,1]$ and no detection occurs. On this intersection the last trial must succeed by the preceding argument. The same conditional upper bound applies to each success without detection, and stopping can only reduce the number of trials. Equations \eqref{eq:seed} and \eqref{eq:length} thus give
$\E\sum_i F(x_i,y_i)\ge c\delta M^{-\beta_\delta}$ for the states at the bridge endpoints, since $q/a_0-1=(2-q)\beta_\delta\le\beta_\delta$.

Before detection or exit we have $0<x<d_*$. Hence \eqref{eq:cone} gives
\[
 (\mathcal L+q\kappa)F\ge \frac{c_\vartheta\delta}{d_*}F .
\]
Since $\kappa\le\bar\kappa$, the process $e^{-L_*(t-v)}F$ has nonnegative drift for $L_*=c_\vartheta\delta/d_*-q\bar\kappa$. Stop at detection, exit or time one. Exit contributes zero. As $s\le1/2$ and $l\le1/8$, we have $v=s+l\le5/8$. For $L_*>0$ a term surviving to time one without detection is therefore at most $d_*^q e^{-3L_*/8}$. Such terms occur only on disjoint successes, so the same bound holds for the sum of their expectations. For the constant $c$ in the preceding lower bound, choose $c_*$ so small that $d_*\le1$ and
\[
 \tfrac38 L_*\ge \log(2/c)+|\log\delta|+\beta_\delta\log M.
\]
This is possible uniformly in $M$ by the definition of $d_*$. These terms then account for at most half the lower bound. Detection occurs at most once. It is a stopping decision on the common continuation, so the argument for the two marginal laws applies with the same trial cutoff. At a bridge endpoint the state may overshoot $d_*$, but the sum of the detection terms is bounded by $\ind_{H_*}(1+U_1^*+U_2^*)^q$, where $U_i^*$ are the maxima of the two upper processes. Their fixed moments are uniformly bounded by the CIR equation and the martingale maximal inequality. H\"older's inequality yields $c\delta M^{-\beta_\delta}\le K_m\Pp(H_*)^{1-1/m}$. Detection gives a gap of at least $ed_*$, proving \eqref{eq:hit}.
\end{proof}

We will use \eqref{eq:separate} even when one path has a different initial history. For $R<r_1^2<1$ and nonnegative $x,y,z$,
\begin{equation}\label{eq:three}
 J_R(x,y)\le r_1^{-1}\{J_{r_1}(x,z)+J_{r_1}(y,z)\}.
\end{equation}
Indeed, if $x\ge y$ and $y\le Rx$, then either $z\le r_1 x$ or $y<r_1 z$. To apply this inequality, take $x,y$ to be the outputs of Proposition~\ref{p:local} in their original order. The two state histories under comparison may differ, but the rule starts from the same observation record, including the seed and any pending observation time. Given this initial record, the law of subsequent observations is the same for either history, since the rule uses only the seed and observed Brownian values. Condition now on the full original record, omitting the seven inserted points. Draw $z$ independently of $(x,y)$ given this record, using the conditional output law for the prescribed second history. Since $x$ and $y$ have the same conditional law, the two terms on the right have the same expectation. Thus a constant multiple of \eqref{eq:separate} holds for a pair sampled independently given the record, with the second output obtained from any prescribed history. Also, for $r_1<r_2<1$,
\begin{equation}\label{eq:perturb}
 J_{r_1}(x,z)\le K\{J_{r_2}(x',z)+|x-x'|\}.
\end{equation}
For $|x-x'|\le c\max(x,z)$ choose $c$ with $(r_1+c)/(1-c)<r_2$. On the complementary event the last term alone suffices.
\section{From local separation to terminal error}\label{sec:transfer}
We suppress the kernel index, writing $C,\eta,d,\ell,m$ for the finite-kernel quantities and $k_n$ for the kernel. Write $a=d+\lambda C$, $\sigma=\nu C$. Constants may depend on the fixed parameters and the bounds in \eqref{eq:kernel}, but are independent of the number of factors. The following memory representation will also be used in the numerical schemes.
\begin{lem}[Positive exponential representation of the memory]\label{l:w8factors}
For distinct rates ordered increasingly, $m_n$ is a sum of $\mathsf J_n-1$ positive exponentials with rates $\rho_l\in(\lambda_{n,l},\lambda_{n,l+1})$.
\end{lem}
\begin{proof}
The rational function $\widehat k_n(z)=\sum_iw_{n,i}/(z+\lambda_{n,i})$ decreases strictly between consecutive poles, with opposite infinite endpoint limits. Its $\mathsf J_n-1$ numerator roots are simple, real and interlacing. The response identity gives $\widehat m_n(z)=z+d_n-C_n/\widehat k_n(z)$. Its polynomial part vanishes, and the residue at $-\rho_l$ is $-C_n/\widehat k_n'(-\rho_l)>0$. Inverting the partial fractions gives $m_n(t)=\sum_l\omega_l e^{-\rho_l t}$ with these residues $\omega_l$. Also,
\[
 \ell_n(t)=\frac{1}{\widehat k_n(0)}+\sum_l\frac{\omega_l}{C_n\rho_l}e^{-\rho_l t}.
\]
Indeed $\ell_n'=-m_n/C_n$ and the constant is the residue of $1/(z\widehat k_n(z))$ at zero. For one factor both sums are empty.
\end{proof}
\subsection{A bound on the difference of two histories}
Let $k^\lambda_n+\lambda k_n*k^\lambda_n=k_n$ and $\widetilde L=L_n+\lambda\,dt$. Then $k^\lambda_n*\widetilde L=1$. With $v_i=\sqrt{w_{n,i}}$ and $D$ the diagonal matrix of rates, the resolvent formula for a rank-one perturbation gives
\[
 k^\lambda_n(t)=v^\top e^{-(D+\lambda vv^\top)t}v,\qquad
 \widehat k^\lambda_n(s)=\widehat k_n(s)/(1+\lambda\widehat k_n(s)).
\]
In particular $k^\lambda_n$ is decreasing, $0<k^\lambda_n\le k_n$, and $k^\lambda_n/C$ solves $g'=-ag+m*g$, $g(0)=1$.

We need a uniform lower bound for $k^\lambda_n(T)$. For $\lambda=0$ it follows from \eqref{eq:kernel}. For $\lambda>0$ the Laplace transform converges at each $s>0$ to $(\lambda+s^{1-\alpha}/\Gamma(1-\alpha))^{-1}$. Its limiting difference at $s/2$ and $s$ is of order $s^{1-\alpha}$ as $s\downarrow0$. The integral for the difference over $[0,T]$ is at most $K_Ts$, and the tail is at most $2k^\lambda_n(T)/s$. Fixing $s$ small gives $k^\lambda_n(T)\ge c_T>0$ for large $n$. For small times we will use
\begin{equation}\label{eq:Jshort}
 J(t):=\int_0^t k^\lambda_n(u)du\ge
 \begin{cases} cCt,&0<t\le\eta,\\ c t^{1-\alpha},&\eta\le t\le T.\end{cases}
\end{equation}
Indeed $\int_0^t k_n\le J(t)(1+\lambda\int_0^t k_n)$, and $k_n(t)\ge C e^{-\Lambda_n t}$.

Put $U_t=\nu\int_0^t\sqrt{X_s^n}\,dB_s$. Variation of constants gives
\[
 X_t^n-\E X_t^n=\int_0^t k^\lambda_n(t-s)dU_s.
\]
All fixed moments are bounded uniformly on $[0,T]$. The mean is at most $x_0+b\int_0^T k_n$ by the Volterra equation. For $p\ge2$, the Burkholder--Davis--Gundy inequality and Jensen's inequality with weight $(k^\lambda_n)^2$ give $M_p\le K_p(1+M_p^{1/2})$ for $M_p=\sup_{t\le T}\E|X_t^n|^p$, since $2\alpha<1$. Finiteness for each $n$ follows by localization in the finite-dimensional system with linear growth.

\begin{lem}\label{l:maximal}
Add a deterministic grid of $N_0$ equal cells to a chronological record $\mathcal H$, retaining the original decisions. Suppose two Brownian paths have the correct marginal laws jointly with the seed and agree on the enlarged record. Write $\Delta$ for the difference of their outputs. For any $p\ge2$ and $D_T\in L^p(\mathcal H)$,
\begin{equation}\label{eq:maximal}
 \E\|\Delta U\|_\infty^p\le K_p\{\E|X_T^n-D_T|^p+C^p N_0^{-(p-1)/2}\}.
\end{equation}
Almost surely, simultaneously for $0\le v<t\le T$,
\begin{align}
 \|\Delta X^n\|_\infty&\le2C\|\Delta U\|_\infty,\label{eq:crude}\\
 \left|\int_{[0,t-v]}\Delta X^n_{t-u}\widetilde L(du)\right|
 &\le3\|\Delta U\|_\infty .\label{eq:hist}
\end{align}
\end{lem}
\begin{proof}
In one marginal put $M_t=\int_0^t k^\lambda_n(T-u)dU_u$. Write $s_j$ for the enlarged observation times and $\mathcal H'_j$ for their records, repeating the endpoint after termination. In the Brownian filtration $\F$ enlarged at time zero by the seed,
\[
 \E[X_T^n\mid\F_{s_j}]=\E X_T^n+M_{s_j},\qquad
 \E[D_T\mid\F_{s_j}]=\E[D_T\mid\mathcal H'_j].
\]
Each $s_j$ is a stopping time since $s_{j+1}$ is measurable at $s_j$. For the second identity, the recorded past determines the next time, and the future record is generated recursively from it and a fresh Brownian motion. This also holds when the original rule has a pending observation beyond an inserted point. In particular this conditional mean has a version that is a Borel function of the enlarged record through $s_j$. The joint laws of seed and Brownian path agree in the two marginals, so the same function can be used on both sides. Subtracting and applying Doob's inequality in each marginal gives
$\E\sup_j|\Delta M_{s_j}|^p\le K_p\E|X_T^n-D_T|^p$. Indeed each term on the left is the difference of the two conditional expectations of $X_T^n-D_T$ at $s_j$. The maximal inequality applies first up to a fixed number of observations and then by monotone convergence.
On each deterministic cell the $2p$th moment of the maximum increment from the left endpoint is at most $K_p C^{2p}N_0^{-p}$ by the moment bound and the martingale maximal inequality. Sum over the cells and take the square root. This bounds the $p$th moment of the maximum oscillation by $K_p C^pN_0^{-(p-1)/2}$. Now $dU_t=dM_t/k^\lambda_n(T-t)$, and the multiplier is decreasing with uniformly bounded initial value. Integration by parts proves \eqref{eq:maximal}. The same calculation with the increasing integrand $s\mapsto k^\lambda_n(t-s)$, whose last value is $C$, gives \eqref{eq:crude}.

For \eqref{eq:hist}, insert the representation of $X^n-\E X^n$ in each marginal and apply stochastic Fubini. For $s\in[v,t]$ the coefficient of $dU_s$ is $(k_n^\lambda*\widetilde L)(t-s)=1$. For $s<v$ the integration stops at $t-v$. Subtracting the two formulas therefore expresses the integral as
\[
 \Delta U_t-\int_0^v A_{v,t}(s)d\Delta U_s,\qquad
 A_{v,t}(s)=1-\int_{[0,t-v]} k^\lambda_n(t-u-s)\widetilde L(du).
\]
For $s\le v$ this function decreases in $s$ and lies in $[0,1]$, since extending the integral to $t-s$ gives one. Integration by parts gives the bound. These identities first hold for deterministic endpoints in the two marginal filtrations. After integration by parts all expressions are continuous in $v<t$ for a fixed finite kernel, so a countable dense set suffices.
\end{proof}

\subsection{A zero with small immigration}
Fix $A>\gamma_T$. Choose $\vartheta>0$ small in Proposition~\ref{p:local}, then constants
\begin{equation}\label{eq:choice}
 b_\partial(T)<\iota_1<\iota_2<\iota_3<\iota_4,\qquad
 (1/2+\vartheta)4\iota_4/\nu^2<A .
\end{equation}
Take $\iota_4$ close enough to $b_\partial(T)$ that $b_{\partial,n}(T):=b+x_0\ell(T)\ge(1-\varepsilon)\iota_4$ for large $n$, using \cite[Lemma 3.1]{companion}. We use the local result with damping bounded by one and
$\delta=4\iota_4/(\nu^2 C)$, so $\beta_\delta\le A/C$ eventually. For $s+t\le T$ write
\[
 i_s(t)=b+x_0\ell(s+t)+C^{-1}\int_0^s m(s+t-u)X_u^n\,du .
\]
It is nonincreasing, starts at $I_n(s)$ and stays above $b_{\partial,n}(T)$. Below we use comparison for equations with the same nonnegative memory kernel. In Tanaka's formula for the positive part of the difference the memory term is bounded by the convolution of $m$ with that positive part. Gronwall's inequality then gives the order whenever the initial states and external inputs are ordered.

\begin{lem}\label{l:entrance}
There exist $t_*>0$, stopping times $\rho\le T-t_*$ and events
$G=\{X_\rho^n=0,\ I_n(\rho)\le \iota_2\}$ with $\Pp(G)\ge p_*>0$ for all large $n$.
\end{lem}
\begin{proof}
For $x_0=0$ take $\rho=0$ and $t_*=T/2$, since $I_n(0)=b<\iota_2$. Otherwise choose a fixed $s<T$ with $b_\partial(s)<\iota_1$. Use the first assertion of \cite[Corollary 6.4]{companion} at the constant sequence of times $s$. The limiting measure assigns positive mass to $[0,\iota_1)$ by \cite[Corollary 6.10]{companion}. The open-set inequality on $[0,\infty)$ therefore gives, for fixed $\theta>0$,
\[
 \liminf_n\Pp(X_s^n\le e^{-\theta C}, I_n(s)<\iota_1)
 \ge\int_{[b_\partial(s),\iota_1)}e^{-2\theta y/\nu^2}\mu_s(dy)>0 .
\]
Condition on the past on this event. Take $u_0=C^{-K}$ with $K>2/\alpha+2$. Until the state reaches one, the new contribution to immigration over $[s,s+u_0]$ is bounded by $m(0)u_0/C=o(1)$. Thus the state is bounded above, up to that exit, by the diffusion $V$ with initial value $X_s^n$, drift $C\iota_2$ and diffusion $\nu C\sqrt V$. Its probability of reaching one by $u_0$ is at most $X_s^n+C\iota_2u_0=o(1)$. The scaled process $4V/(\nu^2 C^2)$ is squared Bessel. By the hitting law used in Lemma~\ref{l:w30survival}, the probability of avoiding zero is at most
$\Pp(G_{1-2\iota_2/(\nu^2 C)}<2e^{-\theta C}/(\nu^2 C^2u_0))=o(1)$.
Take the first zero at or after $s$, capped at $s+u_0$, for $\rho$. Comparison proves the claim with $t_*=(T-s)/2$.
\end{proof}

The next estimate applies at each deterministic offset from $\rho$. Its lower bound exceeds $1/2$, which will allow us to impose the two conditions simultaneously on both copies.
\begin{lem}\label{l:many}
For every fixed $P>0$ there exists $t_0\in(0,t_*/4)$ such that on $G$, for every deterministic $0\le t\le t_0$,
\[
 \Pp(X^n_{\rho+t}\le C^{-P},\ I_n(\rho+t)\le \iota_3\mid\F_\rho)\ge3/4
\]
for all large $n$.
\end{lem}
\begin{proof}
Since $i_\rho\le \iota_2$ on $G$, compare with the zero-start process $Y$ with external immigration $\iota_2$, damping $d$ and the same internal memory. It dominates both the state and the new memory. Put $Q=C^{P+1}$ and $V(t)=\int_0^t u(s)ds$, where
\[
 u'=-du+m*u+m(t)-\nu^2 C u^2/2,\qquad u(0)=CQ .
\]
Then
\[
 \E\exp\{-QY_t-C^{-1}(m*Y)(t)\}=\exp(-\iota_2 V(t)).
\]
Indeed, for $m=\sum_l\omega_l e^{-\rho_l t}$ adjoin $P_l=e^{-\rho_l\cdot}*Y$. At residual time $r$ the coefficients of $Y,P_l$ in the negative exponent are $u(r)/C$ and $(\omega_l/C)(e^{-\rho_l r}+(e^{-\rho_l\cdot}*u)(r))$. The system preserves nonnegativity and is bounded above by the linear system obtained by dropping the quadratic term. With constant term $\iota_2V(r)$, It\^o's formula gives a bounded local martingale, proving the identity.

Up to the first time $V$ reaches one, $m*u+m\le2\Lambda_n^2$. Scalar comparison yields
\[
 u(t)\le\frac{CQ}{1+\nu^2 C^2 Qt/2}+\frac{2\Lambda_n}{\nu\sqrt C}.
\]
The integral of the first term up to $\eta$ is $2(\nu^2 C)^{-1}\log(1+\nu^2 C^2Q\eta/2)$. The integral of the upper bound over $[0,\eta]$ is $O(C^{-1}\log C+C^{-1/2})$. For large $n$ this bound is strictly below one, so continuity precludes a first hitting time of one before or at $\eta$. The estimate therefore holds up to $\eta$ and gives $V(\eta)=o(1)$. Put $J_0=L_n*u+\ell$. Since $(L_n*u)'=u'/C+du/C-(m*u)/C$ and $\ell'=-m/C$, we have $J_0'=-\nu^2u^2/2$. Also $L_n([0,t])\le1/k_n(t)$ by monotonicity. For $\eta\le t\le T/2$,
\[
 \int_t^{2t}u^2\le 2J_0(t)/\nu^2
 \le K t^{-1}\int_0^t J_0(s)ds\le K t^{\alpha-1}(1+V(t)).
\]
Cauchy--Schwarz bounds the increase of $\sqrt{1+V}$ from $t$ to $2t$ by $Kt^{\alpha/2}$. Summing from $\eta$ to the first dyadic point above $t_0$ gives $\sqrt{1+V(t_0)}\le\sqrt{1+V(\eta)}+Kt_0^{\alpha/2}$. In particular, for sufficiently small fixed $t_0$ and all large $n$, monotonicity gives $V(t)\le V(t_0)<1$ on $[0,t_0]$. On failure of the comparison bounds, either $QY_t>C$ or $(m*Y)(t)/C>\iota_3-\iota_2$. Applying the transform estimate to one minus the exponential shows that the failure probability is at most
$(1-e^{-\iota_2V(t_0)})/(1-e^{-\min(C,\iota_3-\iota_2)})$. Choose $t_0$ small.
\end{proof}
\subsection{Persistence of a separation}
In the coupling below, a trial changes the bridges on a short interval. A new trial will require both states to be small and both immigration rates to be bounded. We first estimate the amount of memory compatible with these conditions. For some $S_0>0$,
\begin{equation}\label{eq:kernelreturn}
 \ell(t)+\lambda\le K(\eta+t)m(t)/C,\qquad 0\le t\le S_0 .
\end{equation}
To see this, put $D(t)=L_n([0,t])$. For $\eta\le t\le1$,
$t/\int_0^t k_n\le D(t)\le1/k_n(t)$, by integrating $k_n*L_n=1$ and using monotonicity. Thus $D(t)\asymp t^\alpha$. Since $\ell$ decreases, $\ell(t)\le D(t)/t$. For a sufficiently large fixed $J_1$, $(J_1-1)t\ell(t)\ge D(J_1t)-D(t)\ge c t^\alpha$ for $\eta\le t\le1/J_1$. Increasing the dilation once more gives $\ell(t)-\ell(J_2t)\ge c t^{\alpha-1}$ on a smaller interval. This difference is at most $(J_2-1)t m(t)/C$, proving \eqref{eq:kernelreturn} there. For $t<\eta$ use $\ell(0)=d/C$ and $m(t)\ge m(\eta)$.

Consider a window $[u,v]$ at whose start both immigration rates are at most $\iota_3$. At its end order the states as $X_v^+=C h_+$ and $X_v^-=C h_-$. Keep these labels fixed. Suppose that for fixed $M_0>1/\alpha$, $P>M_0+2$ and $0<r_3<1$,
\begin{equation}\label{eq:goodseed}
 h_+\ge C^{-M_0},\qquad h_-+\int_u^v(\ell(v-s)+\lambda)X_s^-ds\le r_3 h_+ .
\end{equation}
Extend the paths with a fresh common Brownian motion, conditionally on their histories at $v$. For $t\ge0$ let
\[
 D_t=\int_{[0,t]}(X^+_{v+t-s}-X^-_{v+t-s})\widetilde L(ds).
\]
\begin{lem}\label{l:persistence}
There is a fixed $S\in(0,\min(S_0,t_*/4))$ and a stopping time $\sigma_*$ for this extension such that any $t\le S$ with $X^+_{v+t}\le C^{-P}$ and $I_n^+(v+t)\le \iota_3$ satisfies $\sigma_*\le t$. For every fixed $p\ge1$,
\begin{equation}\label{eq:persist}
 \E_v[|D_S|^p\ind_{\{\sigma_*>S\}}]\ge c_p h_+ .
\end{equation}
Here $\E_v$ fixes both histories, and the extension is taken for at least $S$ time units. If $h_+\le1$, some constant $a_*>0$ independent of $n$ and of the two histories satisfies
\[
 \Pp_v(\sigma_*>S,\ D_S\ge a_*)\asymp h_+ .
\]
\end{lem}
\begin{proof}
Run a process $V$ from $C h_+$ with zero previous history, zero external immigration, damping $a$ and internal memory $m*V$, driven by the new common noise. Then $V_t\le X^+_{v+t}$. Define
\[
 Q_t=(\widetilde L*V)(t),\qquad
 R_t=X^-_{v+t}/C+\int_u^{v+t}(\ell(v+t-s)+\lambda)X^-_sds .
\]
The atom of $\widetilde L$ is included in $Q$. Since $\ell(0)+\lambda=a/C$ and $\ell'=-m/C$,
\[
 dQ_t=\nu\sqrt{V_t}\,dB_t,\qquad
 dR_t=i_u^-(v+t-u)dt+\nu\sqrt{X^-_{v+t}}\,dB_t
\]
in relative time. In particular $R_0\le r_3h_+$, its drift is bounded by $\iota_3$, and $D_t\ge Q_t-R_t$. The relation $\E_v V_t=h_+k^\lambda_n(t)$ makes $Q$ a true nonnegative martingale. If the indicated two conditions hold at $t$, then by \eqref{eq:kernelreturn}
\begin{equation}\label{eq:canreturn}
 Q_t\le C^{-P-1}+K(\eta+t)I_n^+(v+t)\le K_0(\eta+t)
\end{equation}
for a fixed $K_0\ge1$.

We use a truncated first moment. For $b'>0$,
\begin{equation}\label{eq:truncate}
 \E_v(Q_t\wedge b')\le K h_+\min(1,\sqrt{b'/J(t)}).
\end{equation}
In fact $\E_v e^{-zQ_t}=\exp(-h_+\psi_z(t))$, where
$\psi_z=z-(\nu^2/2)k_n^\lambda*\psi_z^2$.
To derive this transform, adjoin the coordinates $e^{-\rho_l\cdot}*V$ and $\int_0^\cdot V$ to $V$. Let $M$ be the drift matrix of this vector. The coefficients of $Q$ are
$c=(1/C,(\omega_l/(C\rho_l))_l,\ell(\infty)+\lambda)^\top$,
so $M^\top c=0$. The exponential transform has coefficient vector
$\theta'=M^\top\theta-\nu^2C^2\theta_1^2 e_1/2$, $\theta(0)=zc$.
The off-diagonal entries of $M$ are nonnegative, so $0\le\theta\le zc$ by comparison. The bounded exponential martingale gives the transform as in Lemma~\ref{l:many}. Variation of constants, using $(e^{Mt})_{11}=k^\lambda_n(t)/C$, gives the displayed equation for $\psi_z=C\theta_1$. Since $Q$ is a martingale, $e^{-zQ}$ is a submartingale. The transform formula then makes $\psi_z$ nonincreasing in time. Thus $\psi_z(t)^2 J(t)\le2z/\nu^2$. Apply $x\wedge b'\le b'(1-e^{-x/b'})/(1-e^{-1})$ to obtain \eqref{eq:truncate}.

Choose a small fixed $\chi>0$. Before $\chi\eta$ stop when $V_t\le C^{-P}$ or $Q_t\le t$. From $\chi\eta$ through $S$ stop when $Q_t\le K_0(\eta+t)$, applying this latter condition at the switching time. Put $\sigma_*=\infty$ if no stop occurs. Comparison and \eqref{eq:canreturn} prove the assertion concerning a return. We claim
\begin{equation}\label{eq:stopcost}
 \E_v[Q_{\sigma_*}\ind_{\{\sigma_*\le S\}}]+\iota_3\E_v(\sigma_*\wedge S)
 \le h_+\{K\chi+K S^{\alpha/2}+o_\chi(1)\}.
\end{equation}
We set $Q_{\sigma_*}\ind_{\{\sigma_*\le S\}}=0$ when $\sigma_*=\infty$. For an early stop due to $V$, the contribution to the first term is at most
\[
 C^{-P-1}+(a/C)\E_v\int_0^{\chi\eta}V_sds
 \le C^{-P-1}+K\chi h_+ .
\]
For a stop in $[w,2w]$ with $Q_{\sigma_*}\le b'$, the expected stopped mass on this event is at most $\E_v(Q_w\wedge b')$. Indeed, conditionally at $w$ it is bounded by $b'$ and by $Q_w$ using optional stopping at $(\sigma_*\vee w)\wedge2w$. If survival at time $t\in[w,2w]$ requires $Q_t>w$, the survival integral on this interval is at most $\int_w^{2w}\E_v(Q_t\wedge w)dt/w$. With $b'=K'w$, both bounds are at most $K_{K'}h_+\sqrt{w/J(w)}$.

Up to $w_0=C^{-M_0-2-1/\alpha}$ the time cost and the mass from the boundary $Q_t\le t$ are $O(w_0)$. From $w_0$ to $\eta$ split at $\chi\eta$ and sum on dyadic intervals, truncating the last interval in each range. We may take $K'$ depending on $\chi$ here. Equation \eqref{eq:Jshort} gives a total of $O_\chi(h_+\log C/\sqrt C)$. From $\eta$ to $S$ the boundary is at most $2K_0t$, so the sum is bounded by $K h_+ S^{\alpha/2}$. This proves \eqref{eq:stopcost}.

Fix $\chi>0$ and then $S>0$ so that $K\chi+K S^{\alpha/2}<(1-r_3)/4$, and take $n$ large enough to bound the remainder by $(1-r_3)/4$. Put $E=\{\sigma_*>S\}$ and $c_*=(1-r_3)/2$. Optional stopping of $Q$ and $R$, with $R\ge0$, gives
\begin{align*}
 \E_v[(Q_S-R_S)\ind_E]
 &\ge h_+-R_0-\E_v[Q_{\sigma_*}\ind_{E^c}]-\iota_3\E_v(\sigma_*\wedge S)
 \ge c_*h_+ .
\end{align*}
Since $D_S\ge Q_S-R_S$ and $\Pp_v(E)\le h_+/(K_0 S)$ by the condition on $Q_S$, H\"older's inequality gives \eqref{eq:persist}.

For $h_+\le1$ take $a_*=c_*K_0S/2$. On $E\cap\{D_S<a_*\}$ the contribution to the last expectation is at most $a_*\Pp_v(E)\le c_*h_+/2$. On the complement in $E$ the integrand is bounded above by $Q_S$. By the isometry,
\[
 \E_v Q_S^2=h_+^2+\nu^2 h_+J(S)\le K h_+.
\]
Thus $c_*h_+/2\le (K h_+\Pp_v(E,\,D_S\ge a_*))^{1/2}$. The bound on $\Pp_v(E)$ gives the other inequality.
\end{proof}
\subsection{Repeated trials for polynomial accuracy}
\begin{prop}\label{p:poly}
For fixed $p\ge2$, $A>\gamma_T$ and $H_0>0$, all chronological estimators with $\E J\le N$ satisfy, for all large $n$,
\begin{equation}\label{eq:poly}
 \E|X_T^n-D_T|^p\ge c\exp(-Az),\qquad
 z=(\log N)/C\le H_0\log C .
\end{equation}
\end{prop}
\begin{proof}
Use \eqref{eq:choice} and refine as in Lemma~\ref{l:maximal} with $N_0=\max(N,\lceil C^{L_0}\rceil)$, choosing $L_0>1/\alpha+AH_0$ so that $C^pN_0^{-(p-1)/2}=o(C^{-AH_0})$. Put
\[
 D=\exp(-A\log N_0/C),\qquad \tau=c_0\eta D,\qquad
 M_0>1/\alpha+2AH_0+1,\qquad P>M_0+2 .
\]
Thus $D\ge C^{-AH_0}$ and $C^{-P-1}=o(\tau D)$. The constant $c_0\in(0,1)$ will be small but independent of $n$. Figure~\ref{fig:trials} depicts one of the intervals that will contribute to the estimate.

Use a common Brownian path up to the stopping time $\rho$ of Lemma~\ref{l:entrance}. On $G$ partition $[\rho,\rho+t_0]$ into consecutive windows of length $\tau$, ignoring a final remainder. We couple the paths successively on the full windows. Elsewhere use common noise. The start and end of a window are auxiliary points used in the construction. The record in Lemma~\ref{l:maximal} consists only of the original observations and the deterministic refinement. We do not add $\rho$ or the window boundaries to that record. Both paths have the same value of the Brownian motion at these points.

At the start $u$ of a window let $\mathcal D$ contain both histories and the seed. The next scheduled observation is known at $u$. Let $J_u^{\mathrm{win}}$ count the endpoints of the enlarged record in $(u,v]$, where $v=u+\tau$, adding $v$ if absent. Compute $M_u=\E_{\mathcal D}J_u^{\mathrm{win}}$ under fresh Wiener increments. Run a trial if both states are at most $C^{-P}$, both immigration rates are at most $\iota_3$ and $M_u\le K_*N_0$. This decision is $\mathcal D$-measurable since $M_u$ averages over the future increments.

In a trial draw the common observations successively, using a centered normal increment of variance equal to the next cell length. Given this record, complete the cells with independent Brownian bridges on the two sides. In any other window use a common Brownian path. The original decisions ignore all supplementary endpoints. Both constructions give each path the same conditional Wiener law given $\mathcal D$, so the choice between them preserves the marginals. To verify this for a trial, condition successively at the scheduled times. The next length is known before the increment is drawn. Given this increment, the bridge is independent of all later sampling decisions in the window, which depend only on observations and fresh increments. For each finite record length the conditional bridge law therefore factors over the cells. The event that the record has that length is determined by its endpoints and observed values. This proves the marginal assertion and preserves the joint law of each path and its seed. The two enlarged records agree.

For each fixed window index the marginal law just established gives $\E[\ind_G M_u]=\E[\ind_G J_u^{\mathrm{win}}]\le\E J+N_0+1\le 2N_0+1$, since the whole enlarged record contains at most $J+N_0$ endpoints. Iterating the conditional Wiener law at successive window starts shows that, given $\F_\rho$, each copy has the original marginal law after $\rho$, including the second copy after any earlier trials. Lemma~\ref{l:many} applies at the deterministic offset $u-\rho$ to each marginal. On $G$ the conditional probability that both state and immigration tests hold on both sides is at least $1-2(1-3/4)=1/2$. Taking $K_*$ sufficiently large gives an unconditional trial probability at least $p_*/4$ for every full window. In fact the probability lost to the count condition is at most $(2N_0+1)/(K_*N_0)$ by Markov's inequality.

Fix the starting histories of a trial. On the first side let $Z$ start at zero and use only the external immigration $Ci_u(t)$, with damping $a$ and the same noise as $X^1$. Comparison and the mean equation give on either side
\begin{align}
 \sup_{t\le\tau}\E_{\mathcal D}X^i_{u+t}&\le K C\tau,\nonumber\\
 0\le\E_{\mathcal D}(X^1_v-Z_\tau)&\le C^{-P}+KC\tau(\tau/\eta)^2 .\label{eq:comparison}
\end{align}
Indeed the supremum of the means is bounded by $C^{-P}+C\iota_3\tau$ plus $m(0)\tau^2/2$ times itself. Absorb this last term by choosing $c_0$ small. The mean difference is bounded by the initial discrepancy plus the same memory term.

In units of time $\tau$ and state $\nu^2 C^2\tau/4$, $Z$ has damping $a\tau\le1$ and immigration $4i_u(\tau t)/(\nu^2 C)$ in $[(1-\varepsilon)\delta,\delta]$. Indeed, $(1-\varepsilon)\iota_4\le b_{\partial,n}(T)\le i_u(\tau t)\le i_u(0)\le\iota_3$. Apply \eqref{eq:separate} to two auxiliary copies of $Z$ with the first history, writing $\widehat Z_\tau^1,\widehat Z_\tau^2$ for their terminal values in the original units. Given their common window record, draw $\widehat X_v^2$ from the conditional law of the second history's output independently of the two copies. Conditional on the starting histories, the seed and the window record,
\[
 (\widehat Z_\tau^i,\widehat X_v^2)\ \stackrel{d}{=}\ (Z_\tau,X_v^2),\qquad i=1,2 .
\]
Indeed, each auxiliary copy has the prescribed conditional marginal, and the two sides of the actual trial use independent bridges given the record. Fix $R<r_1^2<1$ and $r_1<r_2<1$. By \eqref{eq:three} and homogeneity of $J_{r_1}$, in the original units we have
\begin{align*}
 \frac{r_1}{2}\frac{\nu^2 C^2\tau}{4}\,c\delta(K_*N_0)^{-\beta_\delta}
 &\le \E_{\mathcal D}J_{r_1}(Z_\tau,X_v^2)\\
 &\le K\{\E_{\mathcal D}J_{r_2}(X_v^1,X_v^2)
       +\E_{\mathcal D}(X_v^1-Z_\tau)\}.
\end{align*}
The second inequality uses \eqref{eq:perturb} on the actual trial paths, where comparison gives $X_v^1\ge Z_\tau$. Order the endpoint states as $C h_+\ge C h_-$. Divide by $C$ and use \eqref{eq:comparison} to obtain
\[
 \E_{\mathcal D}[h_+\ind_{\{h_-\le r_2h_+\}}]
 \ge c\tau D-K\{C^{-P-1}+\tau(\tau/\eta)^2\}.
\]
Here $\beta_\delta\le A/C$ gives $(K_*N_0)^{-\beta_\delta}\ge K_*^{-\beta_\delta}D$. After division by $C$ the scale factor satisfies $(\nu^2 C\tau/4)\delta=\iota_4\tau$. The lower constant is uniform as $c_0$ decreases, since the only damping restriction in Proposition~\ref{p:local} is $a\tau\le1$.

Let $H_-$ be the integral in \eqref{eq:goodseed} on the smaller side. Bound $H_-$ by the sum of the two memory integrals. Since $\ell$ decreases and $\ell(0)+\lambda=a/C$, \eqref{eq:comparison} gives
\[
 \E_{\mathcal D}H_-\le KC\tau\int_0^\tau(\ell(s)+\lambda)\,ds
 \le K\tau^2 a\le Kc_0\tau D,
\]
where $\tau=c_0\eta D<\eta$ and $a\eta=O(1)$. Choose $r_2<r_3<1$. Within a trial retain the event
\[
 E_v=\{h_-\le r_2h_+,\ H_-\le(r_3-r_2)h_+,\ h_+\ge c_4\tau D\}.
\]
The last two restrictions lose at most
$\E_{\mathcal D}H_-/(r_3-r_2)+c_4\tau D$ in expected mass. Since $\tau(\tau/\eta)^2=c_0^2\tau D^2\le c_0^2\tau D$, we may first fix $c_0,c_4$ small and then take $n$ large enough to absorb $C^{-P-1}$. At the window end we thus have
\[
 \E_{\mathcal D}[h_+\ind_{E_v}]\ge c\tau D,\qquad
 h_+\ge c_4 c_0\eta D^2\ge C^{-M_0}\quad\text{on }E_v .
\]
Thus \eqref{eq:goodseed} holds on $E_v$.

\begin{figure}[htbp]
\centering
\begin{tikzpicture}[x=1cm,y=1cm,>=stealth,font=\small]
\fill[teal!11] (2.2,.05) rectangle (4,1.85);
\fill[blue!6] (4,.05) rectangle (10.4,1.85);
\draw[->] (.2,0)--(13.1,0);
\foreach \pos/\lab in {.6/\rho,2.2/u,4/v,10.4/{v+S}}{\draw (\pos,.05)--(\pos,-.09) node[below] {$\lab$};}
\foreach \pos in {2.2,4,10.4}{\draw[gray,densely dashed] (\pos,.1)--(\pos,1.88);}
\draw[thick] (.6,.95)--(2.2,.95);
\draw[teal!80!black,thick] (2.2,.95) .. controls (2.45,1.55) and (2.8,1.52) .. (3.1,.95) .. controls (3.4,1.48) and (3.7,1.35) .. (4,.95);
\draw[orange!75!black,thick] (2.2,.95) .. controls (2.5,.42) and (2.8,.42) .. (3.1,.95) .. controls (3.35,.6) and (3.6,.35) .. (4,.95);
\draw[blue!65!black,thick] (4,.95)--(11.3,.95);
\foreach \pos in {2.2,3.1,4,5.3,6.9,8.1,9.6,11.3}{\fill (\pos,.95) circle (1.6pt);}
\node at (3.1,2.12){Independent bridges};
\node at (7.2,1.49){Common noise until the next trial};
\node at (7.2,.44){$\sigma_*>S$ precludes a new trial here};
\draw[->] (11.3,1.75)--(11.3,1.07);
\node[above] at (11.3,1.75){Later trial};
\end{tikzpicture}
\caption{A trial contributing to the lower bound. The curves depict the coupling of Brownian increments. The two states may differ throughout the common continuation. Dots include the auxiliary window endpoints.}\label{fig:trials}
\end{figure}
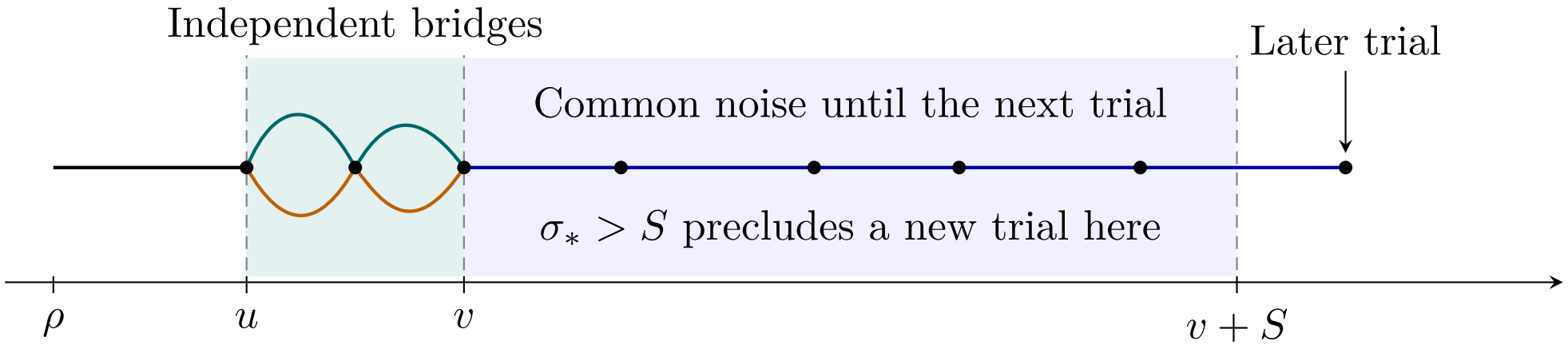

To relate Lemma~\ref{l:persistence} to the actual paths, prepare an independent common Brownian segment for each future window and a separate source for trial increments and bridges. Use the common segments for the hypothetical extension after $v$, including any portions that will be discarded in actual trials. The unused common segments are independent of the histories at $v$. Concatenating them from $v$ onwards gives the Wiener continuation of Lemma~\ref{l:persistence}, also when $v+S$ lies beyond the last full window. The actual paths use these same increments up to the first subsequent trial start. On $E_v$ a new trial at $v$ is impossible since $Ch_+\ge C^{1-M_0}>C^{-P}$. If the next trial started at or before $v+S$ on $\{\sigma_*>S\}$, the state and immigration there would force a stop by Lemma~\ref{l:persistence}. Consequently all intervals $[v,v+S]$ counted on $E_v\cap\{\sigma_*>S\}$ are disjoint and the actual paths agree there with their extensions.

Index the full windows by their endpoints $v$ and write $D_S^{(v)}$ and $\sigma_*^{(v)}$ for the quantities on their respective continuations. Set $E_v=\varnothing$ in the absence of a trial, including on $G^c$. By disjointness and \eqref{eq:hist}, pathwise,
\[
 \sum_v\ind_{E_v}\ind_{\{\sigma_*^{(v)}>S\}}|D_S^{(v)}|^p
 \le (T/S)\,3^p\|\Delta U\|_\infty^p ,
\]
where terms outside $E_v$ are taken to be zero. For each window separately, conditioning at $v$ and using \eqref{eq:persist} bounds the expectation of its summand below by $c_p\E[h_+\ind_{E_v}]$. Conditioning in turn at $u$ gives $\E[h_+\ind_{E_v}]\ge c\tau D\,p_*/4$. Linearity of expectation suffices even though different continuations may use the same future increments. Thus
\[
 K_p\E\|\Delta U\|_\infty^p\ge c\lfloor t_0/\tau\rfloor\,\tau D\ge c'D.
\]
By our choice of $L_0$, the deterministic-grid remainder in \eqref{eq:maximal} is $o(D)$. If $N_0=N$, then $D=e^{-Az}$. Otherwise $\log(N_0/N)/C=O(\log C/C)$, so $D/e^{-Az}\to1$ in this case as well. This proves \eqref{eq:poly}.
\end{proof}

The number of windows $M_{\rm win}=\lfloor t_0/\tau\rfloor$ is $O(C^{1/\alpha+AH_0})=o(N_0)$. Thus replacing $N_0/M_{\rm win}$ by $N_0$ in the budget factor costs only $M_{\rm win}^{-\beta_\delta}=1+o(1)$ since $\beta_\delta=O(C^{-1})$. For $h_+\le1$, Lemma~\ref{l:persistence} gives $D_S\ge a_*$ on a survival event of conditional probability comparable to $h_+$, so every fixed $p$ yields the same power of $h_+$ in the moment lower bound.

\subsection{Larger observation budgets}
\begin{prop}\label{p:large}
Let $z=(\log N)/C$ satisfy $z/\log C\to\infty$. For $p\ge2$ and the class with expected count at most $N$,
\[
 \limsup_n\frac{-\log\err_{p,n}^{\mathsf c}(N)}{z}\le\gamma_T .
\]
\end{prop}
\begin{proof}
Here a loss with logarithm $O(\log C+\log(1+z))$ is negligible. It suffices to use one interval immediately after the zero of Lemma~\ref{l:entrance}. Retain the constants in \eqref{eq:choice}. Add $N$ equal cells as in Lemma~\ref{l:maximal} and denote the resulting count by $J'$. Restrict $G$ to the event $G'$ on which $\E[J'+2\mid\F_\rho]\le K_*N$. Since $\E J'\le2N$, we have $\Pp(G')\ge p_*/2$ for $K_*$ large.

Fix the common history at $\rho$ on $G'$. Put $\tau=\eta/(C(1+z))$ and $Z_s=4X^n_{\rho+\tau s}/(\nu^2 C^2\tau)$, $0\le s\le1$. This process starts at zero, has damping $a\tau$, and has immigration
\[
 f(s)=\frac{4 i_\rho(\tau s)}{\nu^2 C}
       +\tau^2\int_0^s m(\tau(s-u))Z_u\,du .
\]
Cap the immigration at $\delta$ in the equation for a process $\bar Z$, using its own memory. The first term is between $(1-\varepsilon)\delta$ and $4\iota_2/(\nu^2 C)$. The cap is Lipschitz in the memory coordinates. The gap between $\delta$ and the external rate is at least $4(\iota_4-\iota_2)/(\nu^2 C)$. Since $m(0)\tau^2\le K/[C^2(1+z)^2]$, the cap can act only if $\sup\bar Z\ge c C(1+z)^2$. The process $\bar Z$ is bounded above by a zero-start squared Bessel process of dimension $\delta$. For $0<l<1/2$ the exponential of $l$ times this process is a submartingale with terminal expectation $(1-2l)^{-\delta/2}$. The probability of activating the cap is therefore at most $K\exp(-c'C(1+z)^2)$. Until activation $Z=\bar Z$ by pathwise uniqueness.

The future observation times are computed from the common record up to $\rho$ and the subsequent Brownian increments. In the scaled interval the rule uses the inverse time and Brownian scaling to compute each such increment. If $\rho$ falls inside a cell, its pending endpoint is fixed by the history at $\rho$. Truncate the cell at $\rho+\tau$ if necessary, retaining the original appointment for the subsequent simulation. The rule sees only the scheduled observations. The count on the scaled interval is bounded by $J'+2$, so its conditional expectation on $G'$ is at most $K_*N$. Capping changes no observation decision for a given Brownian path. Use the coupling \eqref{eq:hit} on this interval with $M=K_*N$, adding its endpoints as before. After the interval use common increments, and on $(G')^c$ keep the whole path common. For measurability one can construct the capped solutions on the product of the initial history law and Wiener measure. The history enters through finitely many initial memory coordinates. Weak existence and pathwise uniqueness for these random initial data give a measurable strong solution map, valid for almost every history. The successive sampling operations and hitting times of the continuous comparison processes are measurable. A countable sequence of draws suffices by the trial cutoff argument in Proposition~\ref{p:local}. For any fixed $m'>2$, the probability in \eqref{eq:hit} is at least $c_{m'}(\delta e^{-Az})^{m'/(m'-1)}$. Subtracting the two cap probabilities leaves at least half this lower bound. Restoring the state scale and applying \eqref{eq:crude} and \eqref{eq:maximal} gives
\[
 K_p\{\E|X_T^n-D_T|^p+C^p N^{-(p-1)/2}\}
 \ge c_{m'}(C\tau e d_*)^p(\delta e^{-Az})^{m'/(m'-1)}.
\]
The grid term has logarithm $p\log C-(p-1)Cz/2$, which divided by $z$ tends to $-\infty$. Since $|\log(C\tau d_*)|=O(\log C+\log(1+z))=o(z)$, the upper limit in the statement is at most $Am'/(m'-1)$. Let $m'\to\infty$ and $A\downarrow\gamma_T$.
\end{proof}

For $1\le p<2$ write $P_T=\E[X_T^n\mid\mathcal H]$. Conditional Jensen gives $\|X_T^n-P_T\|_p\le2\|X_T^n-D_T\|_p$, and for fixed $m'>2$,
\[
 \E|X_T^n-P_T|^2\le K_{m'}(\E|X_T^n-P_T|^p)^{(m'-2)/(m'-p)} .
\]
Thus the lower bounds for squared error give the same limiting exponent for the lower bound at order $p$ by taking $m'\to\infty$ last. They also give a positive lower bound when $z$ remains bounded.
\section{Euler approximation and the complexity constant}\label{sec:upper}
\subsection{Euler schemes and their moments}
For $\sigma_0(y)=\sqrt{|y|}$ or $\sqrt{y_+}$ let $Y_0=x_0$ and
\begin{equation}\label{eq:eulerboth}
 dY_t=\{C(b+x_0\ell(t))-aY_{\pi_h(t)}+(m*Y_{\pi_h})(t)\}dt+
 \nu C\sigma_0(Y_{\pi_h(t)})dB_t .
\end{equation}
We call these the signed and positive-part schemes, respectively. Each uses the signed state in the drift and integrates the deterministic input exactly. Write $Y_j=Y_{jh}$ when the subscript is a grid index. In the basic model the signed recursion reads
\begin{equation}\label{eq:grid}
 Y_{j+1}=(1-dh)Y_j+\sum_{i=0}^jw_{j-i}^{(h)}Y_i+Cbh+\nu C\sqrt{|Y_j|}\Delta B_j ,
\end{equation}
where $w_{j-i}^{(h)}=\int_{jh}^{(j+1)h}\int_{ih}^{(i+1)h\wedge s}m(s-u)du\,ds\ge0$ and $\sum_{i=0}^jw_{j-i}^{(h)}\le hd$. Here $\Delta B_j=B_{(j+1)h}-B_{jh}$.
\begin{lem}[Discrete response kernel]\label{l:response}
When $ah\le1$, define $G_0^\lambda=1$, $G_{j+1}^\lambda=(1-ah)G_j^\lambda+\sum_{i=0}^jw_{j-i}^{(h)}G_i^\lambda$. Then $0\le G_j^\lambda\le G_j^0\le1$ and $\max_{j\le N}|G_j^0-k_n(jh)/C_n|\le2d_nh$.
\end{lem}
\begin{proof}
Positivity and sum of coefficients at most one give the first assertion. Substitute the monotone function $g=k_n/C_n$ satisfying $g'=-dg+m*g$ into the grid recursion. The sum of absolute one-step residuals is bounded by $2d\int_0^T|g(s)-g(\pi_h(s))|ds\le2dh$, by Fubini and monotonicity. Each propagated error is bounded by the past maximum error plus the current absolute residual.
\end{proof}
\begin{prop}[Uniform moments]\label{p:mom}
For $hCd\le K_0$ and $ha\le1$, both schemes have bounded moments of every fixed order, uniformly in $n,h$ and $t\le T$. For $D_t=Y_t-Y_{\pi_h(t)}$ and $p\ge2$,
\[
 \|D_t\|_p\le K_p(dh+C\sqrt h),\qquad
 \E|\sigma_0(Y_t)-\sigma_0(Y_{\pi_h(t)})|^2\le K(d+C^2)h .
\]
\end{prop}
\begin{proof}
Put $K_j=CG_j^\lambda$. Lemma~\ref{l:response} gives
$h\sum_{j<N}K_j^2\le2hC^2+2\int_0^T t^{-2\alpha}dt+8T(Cdh)^2\le K$
since $C^2\lesssim d$. The deterministic part due to $x_0$ lies between zero and $x_0$. Indeed the coefficients of past states are nonnegative and the constant input state $x_0$ is a supersolution by $C\ell(t)+\int_0^t m=d$. The input $b$ contributes $bh\sum_{i<j}K_{j-1-i}\le K$. The stochastic part is
$\nu\sum_{i<j}K_{j-1-i}\sigma_0(Y_i)\Delta B_i$ by induction in the recursion. The martingale moment inequality and weighted Jensen give $M_p\le K_p(1+M_p^{1/2})$ for $M_p=\max_{j\le N}\E|Y_j|^p$ because $\sigma_0^2(y)\le |y|$.

Inside a cell write $y=Y_{\pi_h(t)}$ and $D_t=A_t+\nu C\sigma_0(y)(B_t-B_{\pi_h(t)})$, where the drift integral satisfies $\|A_t\|_p\le K_pdh$. This proves the first increment bound and the moment bound between grid points. For either coefficient,
\[
 |\sigma_0(y+z)-\sigma_0(y)|^2\le |z|,\qquad
 |\sigma_0(y+z)-\sigma_0(y)|\le |z|/\sigma_0(y)\quad(\sigma_0(y)>0).
\]
First add the noise using the second inequality. When $\sigma_0(y)=0$ the noise vanishes. Then add $A_t$ using the first inequality. The expected squared difference is at most $2\nu^2 C^2 h+2\E|A_t|$.
\end{proof}

\subsection{The terminal state}
\begin{thm}[Strong error]\label{t:log}
Let $\xi=2b_{\partial,n}(T)/(\nu^2 C)$. For all sufficiently large $n$ and $h\le e^{-4C}$, both interpolations in \eqref{eq:eulerboth} satisfy
\begin{equation}\label{eq:log}
 E_{n,h}+\E|X_T^n-Y_T|^2\le K h^{\xi/(1+\xi)},\qquad
 E_{n,h}=\sup_{t\le T}\E|X_t^n-Y_t|.
\end{equation}
\end{thm}
\begin{proof}
Comparison bounds $X_t^n$ below by a zero-start CIR process with constant drift input $Cb_{\partial,n}(T)$, damping $a$ and diffusion $\nu C\sqrt x$. Its law at time $t$ is gamma with shape $\xi$ and scale $s_t=\nu^2 C^2(1-e^{-at})/(2a)$. For $0<\xi\le1/2$ and $\mu>0$,
\[
 \E\min(1,\mu/X_t^n)\le
 \frac{\xi^{-1}+(1-\xi)^{-1}}{\Gamma(\xi)}(\mu/s_t)^\xi
 \le K\mu^\xi(1+t^{-1/2}).
\]
The first bound follows by splitting the density integral at $\mu$ and omitting its exponential factor. The second uses $s_t^{-1}\le K(a+t^{-1})/C^2$ and $a^\xi=O(1)$.

Set $\mathcal R=e^C$, $\mu=e^{2C}h^{1/(1+\xi)}$, $w=h^{\xi/(1+\xi)}$. Use an even convex $C^2$ function $\varphi$ with $\varphi(0)=0$, $|\varphi'|\le1$, $|x|-\mu\le\varphi(x)\le |x|$ and
\[
 0\le\varphi''(x)\le\frac{2}{C|x|}\ind_{\{\mu/\mathcal R\le|x|\le\mu\}} .
\]
For example, take $\varphi''(x)=g(\log x)/x$ for $x>0$, where $g$ is the triangular probability density on $[\log\mu-C,\log\mu]$ with its peak at the midpoint. Write $E_t=X_t^n-Y_t$, $F(t)=\E\varphi(E_t)$. The drift of $E_t$ is $-aE_t+(m*E)(t)+aD_t-(m*D)(t)$. Since $x\varphi'(x)\ge\varphi(x)$, the contribution to $F'+aF-m*F$ is at most $P(C)(\sqrt h+\mu)$, where $P$ denotes a polynomial bound. Here we used $|E_t|\le\varphi(E_t)+\mu$ in the memory term.

For the diffusion term split the difference at $\sigma_0(Y_t)$. For $x>0$,
$|\sqrt x-\sigma_0(y)|^2\le |x-y|\min(1,|x-y|/x)$.
On the support of the curvature this bounds the first squared difference, after multiplication by $\varphi''(E_t)$, by $2\min(1,\mu/X_t^n)/C$. Use the second estimate of Proposition~\ref{p:mom} for the remaining difference and $\varphi''\le2\mathcal R/(C\mu)$. It\^o's formula gives
\[
 F'+aF-m*F\le P(C)(\sqrt h+\mu)
 +KC\{\mu^\xi(1+t^{-1/2})+P(C)h\mathcal R/\mu\}.
\]
Convolve with the nonnegative response $g_n^\lambda=k_n^\lambda/C$. Indeed $g_n^\lambda*(F'+aF-m*F)=F$ since $F(0)=0$ and $(g_n^\lambda)'=-ag_n^\lambda+m*g_n^\lambda$. We have $\mu^\xi=e^{2C\xi}w$, $h\mathcal R/\mu=e^{-C}w$ and $P(C)(\mu+\sqrt h)=o(w)$ uniformly in the stated range. Indeed, $\xi\to0$, so eventually $\xi\le1/4$ and
\[
 \mu/w=e^{2C}h^{(1-\xi)/(1+\xi)}\le e^{2C}h^{3/5}\le e^{-2C/5},
 \qquad \sqrt h/w\le h^{3/10}.
\]
The convolution of $t^{-\alpha}$ with $1+t^{-1/2}$ is bounded on $[0,T]$. As $F(0)=0$, this proves the bound on $E_{n,h}$.

Finally variation of constants yields
\[
 E_T=(g_n^\lambda*(aD-m*D))(T)+
 \nu\int_0^T k_n^\lambda(T-s)(\sqrt{X_s^n}-\sigma_0(Y_{\pi_h(s)}))dB_s .
\]
The first term has second moment at most $P(C)h$. In the isometry for the second term use $\E|\sqrt{X_s^n}-\sigma_0(Y_{\pi_h(s)})|^2\le E_{n,h}+\E|D_s|$ and $\int_0^T(k_n^\lambda)^2\le K$. This proves \eqref{eq:log}.
\end{proof}

\begin{proof}[Proof of Theorem~\ref{t:main} for $X_T^n$]
The bounded case follows from Proposition~\ref{p:poly} and the interpolation following Proposition~\ref{p:large}. If $z_n\to\infty$, every subsequence contains a further subsequence on which $z_n/\log C_n$ is bounded or tends to infinity. The two propositions and $A\downarrow\gamma_T$ give $\limsup_n(-\log\err_{p,n}^{\mathsf c}(N_n))/z_n\le\gamma_T$ for the expected-count class, hence for each of the smaller classes.

On the uniform grid $h=T/N_n$ is eventually below $e^{-4C_n}$. For fixed $m'>p$, interpolation of \eqref{eq:log} with Proposition~\ref{p:mom} gives
$\E|X_T^n-Y_T|^p\le K_{m'}(h^{\xi/(1+\xi)})^{(m'-p)/(m'-1)}$.
Since $C_n\xi/(1+\xi)\to\gamma_T$, taking $m'\to\infty$ after the lower limit in $n$ proves the reverse bound.

Put $u_n=\log(1/\epsilon_n)$. For any fixed $\zeta>0$ the integer ceiling of $\exp((1+\zeta)C_n u_n/\gamma_T)$ suffices eventually. At the minimum budget $N_n^*$, part 1 requires $(\log N_n^*)/C_n\to\infty$, and \eqref{eq:main} gives $u_n\le(\gamma_T+o(1))(\log N_n^*)/C_n$. Letting $\zeta\downarrow0$ proves \eqref{eq:cost}, without assuming that uniform grids are nested at successive integers.
\end{proof}
\subsection{Integrated variance}\label{sec:integral}
\begin{proof}[Proof of Theorem~\ref{t:main} for $A_T^n$]
By stochastic Fubini and the uniform first moment bound,
\[
 A_T^n-\E A_T^n=\int_0^T J(T-s)dU_s,\qquad
 J(r)=\int_0^r k_n^\lambda(v)dv.
\]
Indeed $\int_0^T(\int_0^t k_n^\lambda(t-s)^2\E X_s^n\,ds)^{1/2}dt$ is uniformly bounded. Fix $0<\epsilon<T$. The response $J(T-s)$ is bounded above by $\int_0^T k$ and bounded below on $[0,T-\epsilon]$ by $\epsilon k_n^\lambda(T)\ge c_T\epsilon$.

For any coupling and enlarged record as in Lemma~\ref{l:maximal}, any $D_T\in L^p(\mathcal H)$ and $p\ge2$, we claim
\begin{equation}\label{eq:averageprojection}
 \E\sup_{t\le T-\epsilon}|\Delta U_t|^p
 \le K_{p,\epsilon}\{\E|A_T^n-D_T|^p+N_0^{-(p-1)/2}\}.
\end{equation}
In each marginal let $M^A_t=\int_0^t J(T-s)dU_s$. At every enlarged observation time $s_j$,
\[
 M^A_{s_j}=\E[A_T^n-D_T\mid\F_{s_j}]+\E[D_T\mid\mathcal H'_j]-\E A_T^n.
\]
The last two terms cancel on subtraction. Doob's inequality bounds the expected $p$th power of the maximum difference at the observations by $K_p\E|A_T^n-D_T|^p$. On each deterministic cell the maximum increment of $M^A$ has $2p$th moment at most $K_pN_0^{-p}$, since $J$ is bounded. Summing over cells and taking the square root gives the remainder in \eqref{eq:averageprojection}. Set $b_0(s)=1/J(T-s)$ for $s\le T-\epsilon$. In each marginal, integration by parts gives $U_t=b_0(t)M^A_t-\int_0^t M^A_s\,db_0(s)$. The variation of $b_0$ up to $t$ equals $b_0(t)-b_0(0)$. Subtracting these pathwise identities gives
\[
 \sup_{t\le T-\epsilon}|\Delta U_t|
 \le \frac{2}{J(\epsilon)}\sup_{t\le T}|\Delta M^A_t|.
\]
This proves the claim. The estimator may still use observations through $T$.

Fix $A>\gamma_T$ and choose the immigration bounds in \eqref{eq:choice} and $t_*$ in Lemma~\ref{l:entrance} before taking $\epsilon=t_*/2$. In Proposition~\ref{p:poly} every counted endpoint satisfies
$v+S\le\rho+t_0+S\le T-\epsilon$. The bound \eqref{eq:hist} uses only $\Delta U$ up to that endpoint, as is seen from its integral representation. Summing \eqref{eq:persist} therefore gives
\[
 \E\sup_{t\le T-\epsilon}|\Delta U_t|^p\ge cD.
\]
With the same $N_0$ as in Proposition~\ref{p:poly}, \eqref{eq:averageprojection} gives \eqref{eq:poly} for the integral. In Proposition~\ref{p:large} the detection interval ends at $\rho+\tau\le T-\epsilon$ for large $n$. Applying \eqref{eq:crude} on this shorter interval and then \eqref{eq:averageprojection} gives the same lower bound with $A_T^n$ in place of $X_T^n$. Constants may depend on $A$ through $\epsilon$. We first take the limit in $n$ and only then let $A\downarrow\gamma_T$. Uniform moments of the integral follow from Jensen's inequality, so the conditional-mean argument for $1\le p<2$ applies as well.

For the upper bound use the observable sum $\widehat A_{n,h}=h\sum_{j=0}^{N-1}Y_{jh}$ for either Euler scheme. Proposition~\ref{p:mom} and Theorem~\ref{t:log} give, for $h\le e^{-4C}$,
\[
 \E|A_T^n-\widehat A_{n,h}|
 \le T E_{n,h}+K T(dh+C\sqrt h)\le K' h^{\xi/(1+\xi)} .
\]
For $m>p$, Jensen gives $\E|\widehat A_{n,h}|^m\le T^{m-1}h\sum_{j<N}\E|Y_{jh}|^m\le K_m$. Interpolating with the first moment raises $h^{\xi/(1+\xi)}$ to the power $(m-p)/(m-1)$. Taking $m\to\infty$ after $n\to\infty$ and inverting as for the terminal state gives \eqref{eq:main} and \eqref{eq:cost} for integrated variance.
\end{proof}

\section{Separation of weak boundary resolution and strong approximation}\label{sec:weak}
\subsection{Gaussian anti-concentration}
Consider the signed scheme \eqref{eq:grid} in the basic model, now without a mesh restriction. Write $r_h=\nu^2 C_n^2h$. Its step has the form $Y_{j+1}=A_j+\sqrt{r_h|Y_j|}\,G_{j+1}$ with $A_j$ past measurable and $G_{j+1}$ independent standard normal. Since $Y_1=C_nbh>0$, subsequent grid states have absolutely continuous laws.
\begin{lem}[Negative moments and small-ball probabilities]\label{l:inv}
For $0<p<1$, put $K_p=2^{-p/2}\Gamma((1-p)/2)/\sqrt\pi$. Then
\[
 M_j(p):=\E(r_h/|Y_j|)^p\le K_p^{2(1-2^{-(j-1)})}(\nu^2C_n/b)^{p2^{-(j-1)}}.
\]
If $a_n\to0$ and $\liminf_n\Pp(|Y_{N_n}|\le a_n)>0$, then $N_n\gtrsim C_n^2/a_n$.
\end{lem}
\begin{proof}
Symmetric unimodality of the normal gives $\E|a+sG|^{-p}\le K_ps^{-p}$. Apply this conditionally at a grid point to obtain $M_{j+1}(p)\le K_p M_j(p/2)\le K_p M_j(p)^{1/2}$. Iterate from the deterministic first state. The final conditional Gaussian density bound gives
\[
 \Pp(|Y_N|\le a_n)\le \sqrt{2/\pi}\,(a_n/r_h)M_{N-1}(1/2),\qquad N\ge2.
\]
The negative-moment bound first gives $M_{N-1}(1/2)\le K C_n^{1/2}$ uniformly in $N\ge2$. The assumed positive lower probability therefore requires $N_n\gtrsim C_n^{3/2}/a_n$ (the case $N=1$ is impossible eventually). Consequently $2^{-N_n}\log C_n\to0$. Apply the sharper bound on $M_{N-1}$ to obtain $N_n\gtrsim C_n^2/a_n$.
\end{proof}
For $a_n=e^{-\theta C_n}$ this proves the Gaussian necessary resolution in Theorem~\ref{t:separation}.
\begin{cor}[Sufficient resolution for signed Euler and a Wasserstein obstruction]\label{c:emwindow}
 In the basic model let $a_n=e^{-\omega_n}\downarrow0$, $\omega_n/C_n\to\theta\in[0,\infty)$ and $z_n=\log(1/h_n)$. Fix $\epsilon_*>0$. If
 \[
 z_n\ge (1+\epsilon_*)\frac{\nu^2}{2b} C_n\omega_n,
 \]
 then $E_{n,h_n}=o(a_n)$ and $\Pp(|Y_{N_n}|\le a_n)\to p_\theta(T)$. Conversely, positive limiting window mass requires $N_n\gtrsim C_n^2/a_n$. In addition, put $r_n=\nu^2 C_n^2h_n$. If $r_n\to0$ and $z_n/C_n\to\zeta\in[0,\infty)$, then for every fixed $p\ge1$ there is a constant $K>0$ such that
 \begin{equation}\label{eq:wassprofile}
 \liminf_n \frac{W_p(\operatorname{Law}(X_T^n),\operatorname{Law}(Y_{N_n}))^p}{r_n^p}
 \ge \frac{p_\zeta(T)^{p+1}}{(p+1)K^p}>0.
 \end{equation}
 Here $W_p$ denotes the Wasserstein distance on $\R$.
\end{cor}
\begin{proof}
Since $\omega_n\to\infty$, the sufficient condition implies $h_n\le e^{-4C_n}$ eventually. In the basic model $\xi=2b/(\nu^2 C_n)$, so \eqref{eq:log} gives $E_{n,h_n}\le K\exp(-(1+\epsilon_*)\omega_n/(1+\xi))=o(a_n)$. Markov's inequality yields
 \[
 \Pp(X_T^n\le a_n/2)-2E_{n,h_n}/a_n
 \le\Pp(|Y_{N_n}|\le a_n)
 \le\Pp(X_T^n\le2a_n)+2E_{n,h_n}/a_n.
 \]
 Both continuous-time windows have the same limiting mass by \cite[Lemma 5.3]{companion}. Necessity follows from Lemma~\ref{l:inv}.
 For \eqref{eq:wassprofile}, $r_n\to0$ implies $N_n/C_n^2\to\infty$, so the negative-moment estimate in Lemma~\ref{l:inv} gives $\Pp(|Y_{N_n}|\le ar_n)\le Ka$ uniformly for $a>0$. For any coupling $(X,Y)$ of the two terminal laws and $a,\delta>0$,
 \[
 \Pp(|X-Y|>ar_n)\ge \Pp(X\le\delta r_n)-\Pp(|Y|\le(a+\delta)r_n).
 \]
 The first probability converges to $p_\zeta(T)$ since $\log(1/(\delta r_n))/C_n\to\zeta$. Sending $\delta\downarrow0$ gives a lower limit of at least $(p_\zeta(T)-Ka)_+$. Apply this to optimal couplings and integrate their tail probabilities, using Fatou's lemma. The integral $\int_0^{p_\zeta(T)/K}pa^{p-1}(p_\zeta(T)-Ka)\,da$ equals the right side of \eqref{eq:wassprofile}.
\end{proof}
\subsection{Positive-part Euler and exponential boundary resolution}\label{sec:positiveeuler}
In the basic model the positive-part scheme in \eqref{eq:eulerboth} takes the following form, with $\sigma=\nu C$,
\begin{equation}\label{eq:ppeuler}
 dY_t^h=[Cb-dY_{\pi_h(t)}^h+(m*Y_{\pi_h})(t)]dt
       +\sigma\sqrt{(Y_{\pi_h(t)}^h)_+}\,dB_t,
 \qquad Y_0^h=0.
\end{equation}
Here $Y_{\pi_h}$ denotes the function $v\mapsto Y^h_{\pi_h(v)}$. Integrating the drift and using Proposition~\ref{p:mom} and the martingale moment inequality give
\begin{equation}\label{eq:ppincrements}
 \|Y_t^h-Y_s^h\|_p\le K_p(d|t-s|+C|t-s|^{1/2}),\qquad 0\le s\le t\le T,
\end{equation}
for each fixed $p\ge2$.
Use the exponential representation of $m$ from Lemma~\ref{l:w8factors}, with positive weights $\omega_l$ and rates $0<\rho_l\le\Lambda_n$. Set
\[
 U_l^h(t)=\frac{\omega_l}{C}\int_0^t e^{-\rho_l(t-v)}Y_{\pi_h(v)}^h\,dv,
 \qquad I^h(t)=b+\sum_l U_l^h(t).
\]
The continuous counterparts $U_l^X,I_n$ use $X_v^n$ instead of $Y_{\pi_h(v)}^h$. We have $\sum_l\omega_l/\rho_l\le d$ and $m(0)\le\Lambda_n^2$. All constants below are independent of the number of factors.
\begin{lem}[Control of the negative region]\label{l:ppnegative}
Let $h\asymp e^{-\mathsf B C}$ with fixed $\mathsf B>0$. For any fixed $P>0$ there is $K_P$ such that, with $R=K_PC^2h\log(1/h)$,
\[
 \Pp(\inf_{t\le T}Y_t^h<-R)\le K_Ph^P.
\]
On $\mathcal A_j=\{\min_{i\le j}Y_{ih}^h\ge-R\}$, throughout the cell beginning at $jh$, $\sum_l(U_l^h)^-\le Rd/C$.
\end{lem}
\begin{proof}
By the reflection principle and a union bound, with probability at least $1-K_Ph^P$ all cells satisfy $\sup_{v\le h}|B_{jh+v}-B_{jh}|\le L_h\sqrt h$, where $L_h^2=K(P+2)\log(N+1)$ for a sufficiently large constant. If all preceding grid states, including $y=Y_{jh}^h$, are at least $-R$, positivity of $m$ yields
\[
 Y_{jh+v}^h\ge (1-dv)y+(Cb-dR)v+\sigma\sqrt{y_+}(B_{jh+v}-B_{jh}).
\]
For large $n$, $dh\le1/2$ and $dR\le Cb$. If $y<0$, this bound is at least $y$. If $y\ge0$, completing the square bounds it below by $-\sigma^2L_h^2h/[4(1-dh)]\ge-R$, for an appropriate $K_P$. Induction over cells proves the first assertion. On $\mathcal A_j$ the integrand defining $U_l^h$ is bounded below by $-R$ throughout the history up to any point of the cell. Integrating its exponential weight and summing proves the second assertion.
\end{proof}
\begin{thm}[Uniform joint transform approximation]\label{t:pptransform}
Under the basic model and \eqref{eq:kernel}, let $h\asymp e^{-\mathsf B C_n}$, $\mathsf B>0$. For each fixed $0<\theta_*<\mathsf B$ and $u\ge0$,
\begin{equation}\label{eq:pptransform}
 \sup_{\substack{0\le s\le T\\0\le q\le e^{\theta_*C_n}}}
 \left|\E e^{-q(Y_s^h)_+-u(I^h(s))_+}-\E e^{-qX_s^n-uI_n(s)}\right|\longrightarrow0.
\end{equation}
\end{thm}
\begin{proof}
For a terminal time $s\le T$, define the backward coefficients on residual times $v\in[0,s]$ by
\begin{align*}
 p'&=-dp+\sum_l(\omega_l/C)z_l-\sigma^2p^2/2, &p(0)&=q,\\
 z_l'&=Cp-\rho_lz_l, &z_l(0)&=u,\\
 c'&=Cbp, &c(0)&=ub.
\end{align*}
The nonnegative orthant is invariant. Eliminating $z_l$ gives $p'=-dp+m*p+um/C-\sigma^2p^2/2$. The response kernel $g=k_n/C$ is nonnegative and at most one. Variation of constants gives $0\le p\le q+ud/C$ on the maximal existence interval. This bound and $z_l\le u+CT\sup p$ give global existence. Integrating the equations for $z_l$ shows that $\int_0^s\sum_l(\omega_l/C)z_l\le ud/C+d\int_0^sp$. Integrating the equation for $p$ then yields
\begin{equation}\label{eq:ppdissipation}
 \frac{\sigma^2}{2}\int_0^sp^2\le q+ud/C,
 \qquad \int_0^s|p'|\le K C^M(1+q).
\end{equation}
Throughout this proof $M$ denotes a finite exponent that may increase from line to line. Indeed the second bound follows by summing the integrals of the absolute values of the three terms in $p'$, using $d=O(C^{1/\alpha})$. With all coefficients evaluated at $s-t$, the exponential $\exp(-c-pX_t^n-\sum_l z_l U_l^X(t))$ has zero drift and lies in $[0,1]$. Its martingale identity gives the true transform $e^{-c(s)}$.

For the numerical process put $F_t=\exp(-c-pY_t^h-\sum_lz_lU_l^h(t))$, again with coefficients evaluated at $s-t$. In a cell, write $y=Y_{jh}^h$ and $v=t-jh$, so that
\[
 Y_t^h=y+\mu_j(v)+\sigma\sqrt{y_+}(B_t-B_{jh}).
\]
Both $\mu_j(v)$ and the memory coordinates at $t$ are measurable at $jh$. From the moment bound, $\E|\mu_j(v)|\le Kdh$. On $\mathcal A_j$ of Lemma~\ref{l:ppnegative}, the conditional Gaussian mean satisfies $y+\mu_j(v)\ge(1-dh)y_+-R$. Also
\[
 \sum_l z_l(U_l^h(t))^-\le (Rd/C)(u+CT\sup p).
\]
Uniformly for the stated $q$, both $p\sigma^2h$ and $pR+\sum_l z_l(U_l^h(t))^-$ tend to zero. Conditional Gaussian integration consequently gives, for $k=1,2$,
\begin{equation}\label{eq:ppFbound}
 \E[F_t^k\mid\F_{jh}]\le K e^{-kp y_+/2}\quad\text{on }\mathcal A_j.
\end{equation}
Here $\F$ is the completed Brownian filtration. In particular, differentiating the Gaussian exponential moment (or completing the square) gives the exact identity
\[
 \E[(Y_t^h-y)F_t\mid\F_{jh}]
 = (\mu_j(v)-p\sigma^2y_+v)\E[F_t\mid\F_{jh}].
\]
It\^o's formula and the backward equations give the drift of $F_t$ as
\[
 \mathcal R_t=[p'(Y_t^h-y)+\tfrac12\sigma^2 p^2 y_-]F_t.
\]
In this expression $p'$ is the derivative in residual time. The term $y_-$ comes from $y_+-y$. Using $p y_+e^{-p y_+/2}\le2/e$ and \eqref{eq:ppFbound} in the Gaussian identity gives $|\E[\ind_{\mathcal A_j}(Y_t^h-y)F_t]|\le KC^Mh$. Since $y_-\le R$ on $\mathcal A_j$, \eqref{eq:ppdissipation} implies
\begin{equation}\label{eq:ppresidual}
 \sum_j\int_{jh}^{(j+1)h\wedge s}|\E[\ind_{\mathcal A_j}\mathcal R_t]|\,dt
 \le KC^M(h+R)(1+q)=o(1),
\end{equation}
where the sum is over cells starting before $s$. The stochastic integral in the It\^o identity multiplied by $\ind_{\mathcal A_j}$ is square integrable. For fixed $n,q$, the coefficients are bounded and \eqref{eq:ppFbound} bounds the integral of its second moment using the first moment of $y_+$. Its expectation therefore vanishes on each cell.

Telescope these cellwise expectation identities with the indicators $\ind_{\mathcal A_j}$. At cell endpoints the difference of successive indicators removes paths that enter the bad region. By Cauchy--Schwarz, \eqref{eq:ppFbound} and Lemma~\ref{l:ppnegative}, the sum of removed expectations of $F$ is at most $K(N+1)h^{P/2}=o(1)$ if $P>2$. If $s$ is inside a cell, perform the same terminal removal on $\{Y_s^h<-R\}$. On the remaining good event, $I^h(s)\ge b-Rd/C>0$ and $Y_s^h\ge-R$. Replacing $F_s=e^{-qY_s^h-uI^h(s)}$ by the positive-part terminal transform changes its value by at most $e^{qR}-1=o(1)$. The latter transform is bounded by one, so dropping the good-event indicator costs at most $K_Ph^P$. Together with \eqref{eq:ppresidual} this proves \eqref{eq:pptransform}, uniformly in the indicated times and arguments.
\end{proof}
\begin{cor}[Boundary resolution by positive-part Euler]\label{c:ppwindow}
In the basic model let $h\asymp e^{-\mathsf B C_n}$ with fixed $\mathsf B>0$. If $s_n\to s\in(0,T]$, $s_n\le T$, and $a_n\to0$ with $\log(1/a_n)/C_n\to\theta\in[0,\mathsf B)$, then
\begin{equation}\label{eq:ppjoint}
 \Pp\bigl(|Y_{s_n}^h|\le a_n,\ (I^h(s_n))_+\in dz\bigr)
 \Rightarrow e^{-2\theta z/\nu^2}\mu_s(dz)
\end{equation}
as finite measures.

At maturity, for every fixed $P>0$ there is a constant $K_P$ such that for all sufficiently large $n$,
\[
 \Pp(|Y_T^h|\le w)\le K_P\left(h^P+\frac{w\log C_n}{C_n h}\right),
 \qquad 0<w\le bC_n h/8 .
\]
In particular, for $w=e^{-\theta C_n}$ and $0<\mathsf B\le\theta$ the probability tends to zero.
\end{cor}
\begin{proof}
For each fixed $u\ge0$, Corollary 6.4 of \cite{companion} gives the true weighted window limit $L_u=\int e^{-(2\theta/\nu^2+u)z}\mu_s(dz)$. Put $D_n=\min(\sqrt{C_n},\tfrac12\log(1/a_n))$, so that $D_n\to\infty$ and $D_n/C_n\to0$. For any positive argument $q_n\to\infty$ of depth $\theta$, the true weighted transform at $q_n$ has limit $L_u$. To see this, use windows $q_n^{-1}\exp(\pm\min(\sqrt{C_n},\tfrac12\log q_n))$, whose depths remain $\theta$, and bound the exponential outside the larger window by a quantity tending to zero. Apply this observation to $q_n^\pm=a_n^{-1}e^{\pm D_n}$. Both arguments are within \eqref{eq:pptransform} for any $\theta_*\in(\theta,\mathsf B)$ eventually, so the corresponding numerical weighted transforms converge to $L_u$. For any nonnegative state $V$ and weight $0\le G\le1$,
\[
 \E[G e^{-q_n^+ V}]-e^{-q_n^+a_n}\le\E[G\ind_{\{V\le a_n\}}]
 \le e^{q_n^-a_n}\E[G e^{-q_n^- V}].
\]
Use $V=(Y_{s_n}^h)_+$ and $G=e^{-u(I^h(s_n))_+}$. Lemma~\ref{l:ppnegative} and $R=o(a_n)$ allow replacement by the absolute-value window. Taking $u=0$ gives convergence of masses. For all $u\ge0$ the convergence of the Laplace transforms of these finite measures gives \eqref{eq:ppjoint} by the continuity theorem.

For the bound at maturity, write $Y_j=Y_{jh}^h$, $N=T/h$, $C=C_n$ and $d=d_n$. The recursion is \eqref{eq:grid} with $\sqrt{(Y_j)_+}$ in the diffusion coefficient. Choose $R=K_PC^2h\log(1/h)$ as in Lemma~\ref{l:ppnegative}, so $\Pp(\mathcal A_N^c)\le K_Ph^P$. For large $n$, $dR\le Cb/2$ and $dh\le1/2$. On $\mathcal A_N$, each update from $Y_j\le0$ satisfies
\[
 Y_{j+1}-Y_j\ge Cbh-dhR\ge Cbh/2,
\]
since the noise vanishes and the memory weights sum to at most $dh$. Put
\[
 M=\left\lceil\frac{2(R+w)}{Cbh}\right\rceil+2 .
\]
Uniformly in the stated range of $w$, $M=O(C^2)$, $M<N$ and $Mdh\to0$. If $Y_{N-M},\ldots,Y_{N-1}$ were all nonpositive on $\mathcal A_N$, then $Y_N\ge -R+MCbh/2>w$.

Since $Y_1=Cbh>0$, the last positive index $j_*=\max\{i<N:Y_i>0\}$ is well defined. Write $E_j=\{j_*=j\}$. The preceding estimate gives
\[
 \{|Y_N|\le w\}\cap\mathcal A_N\subseteq\bigcup_{k=1}^M E_{N-k},
 \qquad
 \Pp(|Y_N|\le w,\,\mathcal A_N)
 =\sum_{k=1}^M\Pp(|Y_N|\le w,\,\mathcal A_N,\,E_{N-k}),
\]
where the equality follows from disjointness.

Fix $1\le k\le M$ and set $j=N-k$. Starting from the history through $jh$, keep the increment $\Delta B_j$ and set all later noise terms to zero. Denote the continued state at $(j+i)h$ by $V_i$, $0\le i\le k$, with $V_0=Y_j$. On $E_j$ we have $Y_{j+i}\le0$ for $1\le i<k$, so the deleted coefficients vanish and $Y_N=V_k$. Since $\mathcal A_N\cap E_j\subseteq\mathcal A_j\cap\{Y_j>0\}$ and the latter event is $\mathcal F_{jh}$-measurable,
\[
 \Pp(|Y_N|\le w,\,\mathcal A_N,\,E_j)
 \le \E\left[\ind_{\mathcal A_j\cap\{Y_j>0\}}
           \Pp(|V_k|\le w\mid\mathcal F_{jh})\right].
\]
The event $E_j$ can depend on increments after $jh$. After the inclusion above, we condition only on $\mathcal F_{jh}$, which is independent of $\Delta B_j\sim\mathcal N(0,h)$.

On $\mathcal A_j\cap\{Y_j>0\}$, linearity of the drift and memory gives
\[
 V_i=\mu_i+\nu C\sqrt{Y_j}\,G_{i-1}^0\Delta B_j,\qquad
 \mu_i=\E[V_i\mid\mathcal F_{jh}],\qquad 1\le i\le k .
\]
Here $\mu_i$ is the value of the continued recursion at $\Delta B_j=0$. Since $\lambda=0$, we have $a=d$ and $ah=dh\le1/2$, so Lemma~\ref{l:response} applies. The response satisfies $G_{i-1}^0\ge(1-dh)^{i-1}>0$ by its recursion, so $V_k$ has positive conditional variance.

Starting from $\mu_0=Y_j>0$, suppose $\mu_0,\ldots,\mu_i$ are nonnegative, with $i<k$. The memory terms with indices $i'<j$ contribute at least $-dhR$ since $Y_{i'}\ge-R$ on $\mathcal A_j$. Those with $j\le i'\le j+i$ contribute nonnegative multiples of $\mu_{i'-j}$. Thus $\mu_{i+1}\ge(1-dh)\mu_i+Cbh-dhR>0$, and iteration gives
\[
 \mu_k\ge(Cbh-dhR)\sum_{i=0}^{k-1}(1-dh)^i
 \ge k Cbh/4\ge 2w ,
\]
using $(1-dh)^M\to1$ and $w\le Cbh/8$. For $|x|\le w$ we have $|x-\mu_k|\ge\mu_k-w\ge kCbh/8$. Maximizing the Gaussian density over its standard deviation gives
\[
 \sup_{s>0}\frac{1}{s\sqrt{2\pi}}\exp\left(-\frac{(x-\mu_k)^2}{2s^2}\right)
 =\frac{1}{\sqrt{2\pi e}\,|x-\mu_k|}.
\]
Integrating over $[-w,w]$ yields
\[
 \Pp(|V_k|\le w\mid\mathcal F_{jh})\le\frac{16w}{\sqrt{2\pi e}\,kCbh}.
\]
Summing over $k$ and adding $\Pp(\mathcal A_N^c)$ proves the bound since $\sum_{k=1}^M k^{-1}\le1+\log M=O(\log C)$. For $w=e^{-\theta C}$ and $\mathsf B\le\theta$, $w/(Ch)=O(C^{-1})$, so the bound tends to zero even at equality.
\end{proof}
Only the diffusion coefficient uses the positive part in \eqref{eq:ppeuler}. The drift and memory retain the signed values, unlike full truncation Euler for fixed CIR parameters \cite{CR}. The window in Corollary~\ref{c:ppwindow} uses the absolute terminal value. Replacing the terminal value by its positive part would also count every negative state. Lemma~\ref{l:inv} concerns the different coefficient $\sqrt{|y|}$.
\subsection{A criterion for terminal CIR repair}\label{sec:terminalrepair}
Recall the measure $\mu_T$ of Section~\ref{sec:setup}. It has no atom at its lower endpoint $b_\partial(T)$ and has infinite first moment \cite[Corollary 6.10]{companion}.
\begin{thm}[Terminal repair criterion]\label{t:terminalrepair}
 Under the general parameters of \eqref{eq:cont}, set $a=d_n+\lambda C_n$, $\sigma=\nu C_n$ and let the last update be an exact CIR transition of length $\tau_n>0$, starting from an arbitrary nonnegative input $(V_n^-,\widehat I_n)$ with frozen immigration $C_n\widehat I_n$, damping $a$ and diffusion $\sigma\sqrt{V}$. The Brownian motion of this update is independent of the input. Write
 \[
 S_n=\frac{\sigma^2}{2a}(1-e^{-a\tau_n}),\qquad Q_n=\frac{e^{-a\tau_n}}{S_n},\qquad
 \widehat\mu_n(dz)=\E[e^{-Q_nV_n^-};\widehat I_n\in dz].
 \]
 Assume $\log S_n=o(C_n)$. Then the terminal value $V_n$ satisfies $\Pp(V_n\le e^{-\theta C_n})\to p_\theta(T)$ for every $\theta>0$ if and only if $\widehat\mu_n\to\mu_T$ vaguely on $[0,\infty)$. If also $\E e^{-Q_nV_n^-}\to p_0(T)$, the measure convergence is weak convergence of finite measures. Deterministic immigration $\widehat I_n$ cannot preserve the entire profile.
\end{thm}
\begin{proof}
 The conditional Laplace transform is
 \[
 \exp\left[-\frac{Q_n S_nq}{1+S_nq}V_n^-
 -\frac{2\log(1+S_nq)}{\nu^2C_n}\widehat I_n\right].
 \]
 For $\log q_n/C_n\to\theta>0$, the two positive coefficients are asymptotic to $Q_n$ and $2\theta/\nu^2$, respectively. The bound $\sup_{x\ge0}|e^{-cx}-e^{-c'x}|\le |c-c'|/(e\min(c,c'))$ proves uniform replacement in the input variables (also after multiplication by any bounded input-measurable weight). Thus $\E e^{-q_nV_n}-\int e^{-2\theta z/\nu^2}\widehat\mu_n(dz)\to0$. The measures have mass at most one. Their vague convergence implies convergence against the decaying exponential tests. Conversely these tests uniquely determine any finite part of a subsequential limit on the one-point compactification, so convergence of the transforms gives vague convergence. Convergence of total masses excludes escape to infinity.
 The equivalence of the transform and window limits follows by sandwiching the transform between window tests of depths $\theta\pm\delta$ and sending $\delta\downarrow0$, using continuity of $p_\theta(T)$. If $\widehat I_n$ is deterministic, each weighted input measure is supported on one point. Any vague limit is zero or a single point mass, contradicting the properties of $\mu_T$.
\end{proof}
\subsection{Nonnegative transitions with frozen memory}
Return to general parameters in \eqref{eq:cont}, suppress $n$ and put $a=d+\lambda C$, $\sigma=\nu C$, $f(t)=Cb+Cx_0\ell(t)$. With $\widehat Y_0=x_0$ define on each cell
\begin{equation}\label{eq:frozen}
 A_j=f(t_j)+\int_0^{t_j}m(t_j-s)\widehat Y_{\pi_h(s)}ds,\qquad
 d\widehat Y_t=(A_j-a\widehat Y_t)dt+\sigma\sqrt{\widehat Y_t}\,dB_t.
\end{equation}
Since $A_j\ge0$, this defines nonnegative transitions. The conditional endpoint law is $c_h\chi'^2_{\delta^{(j)}}(\ell_j^*)$, where $c_h=\sigma^2(1-e^{-ah})/(4a)$, $\delta^{(j)}=4A_j/\sigma^2$, $\ell_j^*=e^{-ah}\widehat Y_{t_j}/c_h$. If $a_w(q)$ solves $a_w'=-aa_w-\sigma^2 a_w^2/2$, $a_0(q)=q$, the conditional Laplace transform is
\[
 \exp\left(-a_h(q)\widehat Y_{t_j}-A_j\int_0^h a_w(q)dw\right).
\]
Since the immigration is affine with nonnegative coefficients in the past states, the terminal transform can be evaluated by backward substitution. Marginal noncentral chi-square sampling must be distinguished from a coupling with the exact Brownian path inside each cell.
\begin{lem}[Frozen-memory response and mean bounds]\label{l:w3res}
In the region $hC_nd_n\le K_0$, the interpolation in \eqref{eq:frozen} satisfies
\begin{align*}
 \sup_{t\le T}\E\widehat Y_t&\le K,\\
 \sup_{t\le T}\E|\widehat Y_t-\widehat Y_{\pi_h(t)}|&\le K(d_nh+C_n\sqrt h),\\
 \sup_{t<T}\E|R(t)|&\le K(d_n^2h+C_nd_n\sqrt h),
\end{align*}
where $R(t)=A_{\lfloor t/h\rfloor}-f(t)-(m*\widehat Y)(t)$.
\end{lem}
\begin{proof}
Let $\tau_a=(1-e^{-ah})/a$, $w_l^F=\int_{(l-1)h}^{lh}m(u)du$, $l\ge1$. The response $G_0^\lambda=1$, $G_{j+1}^\lambda=e^{-ah}G_j^\lambda+\tau_a\sum_{i<j}w_{j-i}^F G_i^\lambda$ obeys $0\le G_j^\lambda\le G_j^0\le1$ by coefficient positivity and $e^{-ah}+\tau_a d\le1$. In addition, $\max_j|G_j^0-k_n(jh)/C_n|\le3dh$. To see this, set $g=k_n/C_n$, extend $g$ and $g_h=g\circ\pi_h$ by zero at negative times, and use $\|g-g_h\|_{L^1[0,T]}\le h$. Extend $g_h$ constantly beyond $T$ and truncate $m$ to $[0,T]$. The total variation of $m*g_h$ is at most $2d$. Substituting the exact response into one step gives a sum of absolute residuals bounded by $\|m*(g-g_h)\|_{L^1[0,T]}+h\operatorname{TV}(m*g_h)\le3dh$. Positivity and the row-sum bound propagate at most the sum of the residuals.

Subtracting $x_0$ from the grid means $\mu_j$ and using $C\ell(t_j)+\int_0^{t_j}m=d$ yields $\mu_j=x_0+C(b-\lambda x_0)\tau_a\sum_{i<j}G_i^\lambda$. The response bound and $hCd\le K_0$ imply uniform grid means, and $\E A_j=O(d)$. The exact cell mean formula gives uniform interpolation means. The drift's expected absolute value is $O(d)$ and the stochastic increment is $O(C\sqrt h)$ in $L^2$, proving the increment estimate. Split the memory discrepancy into $m*(\widehat Y-\widehat Y\circ\pi_h)$ and the difference in the evaluation time of $m*(\widehat Y\circ\pi_h)$. The first has norm bounded by $d$ times the increment bound, and the latter by $2hm(0)\sup_j\mu_j$. The deterministic forcing discrepancy is bounded by $x_0hm(0)$. Since $m(0)\le\Lambda_n^2\lesssim d_n^2$, the residual estimate follows.
\end{proof}
\begin{thm}[Laplace and full-path residual stability]\label{t:w3weak}
Suppose $Z\ge0$ starts from $x_0$ and satisfies \eqref{eq:cont} plus an adapted drift residual $R_Z$, where $R_Z$ is progressively measurable and $\sup_{t\le T}\E Z_t+\sup_{t<T}\E|R_Z(t)|<\infty$. For each fixed $M_*>0$ and all sufficiently large $n$,
\begin{align}
 \sup_{0\le q\le e^{M_*C_n}}|\E e^{-qZ_T}-\E e^{-qX_T^n}|&\le \frac{K_{M_*}}{C_n}\sup_{t<T}\E|R_Z(t)|,\label{eq:lapres}\\
 \sup_{t\le T}\E|X_t^n-Z_t|&\le \frac K{C_n}\sup_{t<T}\E|R_Z(t)|,\label{eq:fullres}
\end{align}
where \eqref{eq:fullres} uses a coupling with the same complete Brownian path.
\end{thm}
\begin{proof}
Let $v'=-av+m*v-\sigma^2v^2/2$, $v(0)=q$. Writing $v=\phi_{n,\nu^2q}^{\lambda}/(\nu^2C_n)$ converts the normalized equation of \cite[Corollary 3.6]{companion} to this equation, including $v(0)=q$. The normalized arguments satisfy $\nu^2q\le e^{(M_*+1)C_n}$ for large $n$. In particular $v\ge0$ and the same corollary gives $\sup_{q\le e^{M_*C_n}}\int_0^T v(s)ds\le K_{M_*}/C_n$. Define $H(t,s)=\int_t^T v(T-u)m(u-s)du$ and
\[
 F_t=\exp\left(-v(T-t)Z_t-\int_0^t H(t,s)Z_sds-\int_t^T v(T-u)f(u)du\right).
\]
All quantities in the exponent are nonnegative before the minus sign, so $0<F_t\le1$. Here $F_0$ is the same for $X^n$ and $Z$, and $F_T=e^{-qZ_T}$. Since $\partial_tH(t,s)=-v(T-t)m(t-s)$ and $H(t,t)=(m*v)(T-t)$, It\^o's formula yields $dF_t=-F_tv(T-t)R_Z(t)dt-F_tv(T-t)\sigma\sqrt{Z_t}dB_t$. For fixed $n,q$, $v$ is bounded and the first moment makes the stochastic integral a true martingale. Take expectations and use the mass bound to obtain \eqref{eq:lapres}. For the same-path comparison the state difference is a continuous semimartingale with drift $-a(X^n-Z)+m*(X^n-Z)-R_Z$ and diffusion $\sigma(\sqrt{X^n}-\sqrt Z)$. Its local time at zero vanishes by the square-root modulus (or the usual Tanaka smoothing argument), and $\operatorname{sgn}(X_t^n-Z_t)(m*(X^n-Z))(t)\le (m*|X^n-Z|)(t)$ by positivity of $m$. Taking expectations gives $D'\le-aD+m*D+\E|R_Z|$, $D(0)=0$, for $D(t)=\E|X_t^n-Z_t|$. The positive response kernel $g^\lambda$ with initial value one satisfies $(g^\lambda)'=-ag^\lambda+m*g^\lambda$ and $0\le g^\lambda\le k_n/C_n$ by comparison. Thus $D\le g^\lambda*\E|R_Z|$, proving \eqref{eq:fullres}.
\end{proof}
\begin{prop}[Cancellation of cell noise in the memory residual]\label{p:w4res}
Under the conditions of Lemma~\ref{l:w3res}, the frozen-memory scheme satisfies
\[
 \sup_{t<T}\E|R(t)|\le K(d_n^2h+C_nd_n^{3/2}h).
\]
\end{prop}
\begin{proof}
The time-freezing terms are $O(d^2h)$ as above. Write the remaining memory increment as $\int_0^t m(t-s)(\widehat Y_s-\widehat Y_{\pi_h(s)})ds$. The drift increment contributes at most $Kd^2h$ by Fubini and $\int m\le d$. Stochastic Fubini rewrites the noise term as
\[
 \sigma\int_0^t\sqrt{\widehat Y_u}\left(\int_u^{(\pi_h(u)+h)\wedge t}m(t-s)ds\right)dB_u.
\]
For fixed $n$, boundedness of the kernel and the first moment justify the interchange. Cauchy--Schwarz and Fubini bound the squared deterministic weight integral by $h^2\int_0^t m(s)^2ds$. Since $\int m^2\le m(0)d\lesssim d^3$, It\^o isometry and the mean bound give a norm at most $KC h d^{3/2}$.
\end{proof}
Consequently \eqref{eq:lapres} and \eqref{eq:fullres} are bounded by $K_{M_*}h(d_n^2/C_n+d_n^{3/2})$ for frozen memory. To check the mesh restriction and the second error term, write
\[
 h_n C_nd_n=\frac{h_nd_n^2}{C_n}\frac{C_n^2}{d_n},\qquad
 h_n d_n^{3/2}=\frac{h_nd_n^2}{C_n}\frac{C_n}{\sqrt{d_n}}.
\]
Both extra factors tend to zero since $d_n\asymp C_n^{1/\alpha}$ and $\alpha<1/2$. Hence $h_nd_n^2/C_n\to0$ suffices. This condition holds for $N_n=\lceil C_n^{2/\alpha-1+\gamma}\rceil$. We explain the implication for shrinking windows after the next scheme.
\begin{cor}[Joint boundary law under frozen-memory CIR]\label{c:jointfreeze}
 Assume general parameters in \eqref{eq:cont}, $h_nd_n^2/C_n\to0$ and $\log(1/h_n)=o(C_n)$. Let $s_n=T-h_n$, $\widehat I_n=A_{N_n-1}/C_n$ and use $S_n,Q_n$ of Theorem~\ref{t:terminalrepair} with $\tau_n=h_n$. Then
 \[
 \E[e^{-Q_n\widehat Y_{s_n}};\widehat I_n\in dz]\Rightarrow\mu_T(dz).
 \]
 For $\varepsilon_n\downarrow0$ with $\log(1/\varepsilon_n)/C_n\to\theta\ge0$,
 \[
 \Pp(\widehat Y_T\le\varepsilon_n,\widehat I_n\in dz)
 \Rightarrow e^{-2\theta z/\nu^2}\mu_T(dz).
 \]
 At positive depth $\theta>0$, conditional moments of every fixed order $p>0$ converge to $p_\theta(T)^{-1}\int z^p e^{-2\theta z/\nu^2}\mu_T(dz)$. The joint measure limit also holds if $\widehat I_n$ is replaced by $b+x_0\ell_n(T)+(m_n*\widehat Y)(T)/C_n$, or by $b+x_0\ell_n(T)+(m_n*(\widehat Y\circ\pi_{h_n}))(T)/C_n$. The first conditional moments at positive depths have the same limits for these two alternatives.
\end{cor}
\begin{proof}
 The mesh conditions imply $ah_n\to0$, $C_n^2h_n\to0$, $h_nC_nd_n\to0$, $S_n\sim\nu^2 C_n^2h_n/2$, $Q_n\to\infty$ and $\log Q_n=o(C_n)$. The Laplace residual bound of Theorem~\ref{t:w3weak} with Proposition~\ref{p:w4res} shows preservation of every positive depth by the frozen-memory scheme, so Theorem~\ref{t:terminalrepair} gives vague convergence. Apply the same residual estimate with horizon $s_n$ and argument $Q_n$. Its constant can be taken uniformly by the Riccati mass bound on $[0,T]$. The difference of the two transforms is $O(h_n(d_n^2/C_n+d_n^{3/2}))=o(1)$. The moving-time zero-depth transform limit in the proof of \cite[Lemma 5.3]{companion} gives $\E e^{-Q_nX_{s_n}^n}\to p_0(T)$. Hence total mass converges as required.
 For any bounded nonnegative continuous input test function, the conditional transform formula and its uniform replacement give the tilted transform limit. The same window sandwich with bounded weights yields the joint measure limit for $\theta>0$. For $\theta=0$ the windows contain each fixed positive-depth window eventually. The difference of their masses tends to $p_0(T)-p_\delta(T)$ at depth $\delta>0$. Send $\delta\downarrow0$ to obtain the zero-depth result. To pass to moments at positive depth, use $q_n=e^{\theta C_n/2}$ and $q_n\varepsilon_n\to0$. Conditional on the input, the probability of the window is at most $e^{q_n\varepsilon_n}$ times the terminal transform. The immigration factor bounds the moment tails by $e^{q_n\varepsilon_n}\sup_{z>K}z^p e^{-\theta z/(2\nu^2)}$, for all large $n$. This tends uniformly to zero as $K\to\infty$, proving the conditional moment assertion. For the two alternative inflows the expected absolute differences from $\widehat I_n$ are of order $O(h_n(d_n^2/C_n+d_n^{3/2}))$. The first follows from Proposition~\ref{p:w4res} at the left limit $T-$, and the second from the time-freezing part of its proof using $m_n(0)\lesssim d_n^2$. This $L^1$ bound, also after multiplication by the window indicator, transfers the finite-measure convergence by bounded Lipschitz tests and transfers the first conditional moments when the window probability tends to a positive limit.
\end{proof}
\subsection{Conditional-mean interpolation}
For $Z_0=x_0$, recursively on each cell let the nonnegative deterministic conditional mean $M(t)$ be defined by its past values and $Z_{t_j}$ via
\begin{align}
 M(t)&=e^{-a(t-t_j)}Z_{t_j}+\int_{t_j}^t e^{-a(t-u)}[f(u)+(m*M)(u)]du,\label{eq:cm_scheme}\\
 dZ_t&=(A(t)-aZ_t)dt+\sigma\sqrt{Z_t}\,dB_t,\qquad A(t)=f(t)+(m*M)(t).\label{eq:cm_sde}
\end{align}
The mean is restarted at each grid point while its past is retained in the memory term. The nonnegative Volterra kernel gives a unique nonnegative $M$ by successive approximation on each cell (the iterated bounded kernel has the factorial bound). All its inputs are known at the cell start. The CIR equation with deterministic conditional immigration therefore gives a nonnegative strong solution cell by cell. Its conditional mean is $M(t)$. By the tower property $\mu(t)=\E Z_t=\E M(t)$ solves $\mu'=f-a\mu+m*\mu$ with initial value $x_0$, exactly the equation for $\E X_t^n$. Hence $\mu(t)=x_0+C(b-\lambda x_0)\int_0^t g^\lambda(s)ds\le x_0+b\int_0^T k$. This bound does not require $hCd$ to be bounded.
\begin{thm}[Conditional-mean weak and full-path estimates]\label{t:cmweak}
For all sufficiently large $n$, each fixed $M_*>0$ and every equal mesh,
\begin{align*}
 \sup_{0\le q\le e^{M_*C_n}}|\E e^{-qZ_T}-\E e^{-qX_T^n}|&\le K_{M_*} h d_n^{3/2},\\
 \sup_{t\le T}\E|X_t^n-Z_t|&\le K h d_n^{3/2}\quad\text{under the complete-path coupling}.
\end{align*}
\end{thm}
\begin{proof}
Subtract the cell mean to get $Z_s-M(s)=\sigma\int_{\pi_h(s)}^s e^{-a(s-u)}\sqrt{Z_u}dB_u$. The only residual is $R_Z=m*(M-Z)$. By stochastic Fubini it equals
\[
 -\sigma\int_0^t\sqrt{Z_u}\int_u^{(\pi_h(u)+h)\wedge t}m(t-s)e^{-a(s-u)}ds\,dB_u.
\]
The inner exponential weight is bounded by one. The weight calculation of Proposition~\ref{p:w4res} and the uniform mean give $\sup_t\E|R_Z(t)|\le KC_n h\|m_n\|_2\le KC_nh d_n^{3/2}$. Fixed-kernel boundedness and the first moment justify stochastic Fubini. Apply Theorem~\ref{t:w3weak}.
\end{proof}
Conditionally on the past the one-step transform is $\exp[-a_h(q)Z_{t_j}-\int_0^h a_{h-u}(q)A(t_j+u)du]$. Iteration of the linear integral equation for $M$ shows that $A$ is affine with nonnegative coefficients in the grid states. Thus backward substitution evaluates the terminal transform. The endpoint law of an inhomogeneous CIR process need not be noncentral chi-square. The step count does not certify efficient sampling or quadrature of its ideal transition.

The memory representation in Lemma~\ref{l:w8factors} also makes the deterministic updates finite dimensional. For frozen memory, each factor $P_{j,l}=\int_0^{t_j}e^{-\rho_l(t_j-s)}\widehat Y_{\pi_h(s)}ds$ is updated by $P_{j+1,l}=e^{-\rho_l h}P_{j,l}+(1-e^{-\rho_l h})\widehat Y_{t_j}/\rho_l$. This is $O(\mathsf J_n)$ real operations per step after preprocessing. For conditional-mean interpolation, the vector of memory coordinates $P_l(t)=\int_0^te^{-\rho_l(t-s)}M(s)ds$ satisfies $P_l'=M-\rho_lP_l$ jointly with $M'=f(t)+\sum_l\omega_lP_l-aM$. Adding a constant and the exponentials in $f$ gives a constant-coefficient linear system of dimension $2\mathsf J_n$, reset only in the $M$ component. A precomputed matrix exponential yields an $O(\mathsf J_n^2)$ deterministic update. Neither estimate accounts for the cost of transition sampling, preprocessing or numerical precision.
\begin{proof}[Completion of the proof of Theorem~\ref{t:separation}]
Let $V_n$ be either nonnegative approximation. For a shrinking window $a_n$ with depth $\theta\ge0$, choose $q_n=a_n^{-1}$ times a fixed positive factor. The transform limit $\E e^{-q_n X_T^n}\to p_\theta(T)$ follows from the proof of \cite[Theorem 4.6]{companion} for $\theta>0$ and \cite[Lemma 3.9]{companion} for $\theta=0$, with the normalization for general $\nu$ in the companion paper. It also holds at every fixed positive multiple of $q_n$. The corresponding small-ball limit is stated in \cite[Lemma 5.3]{companion}. For fixed $M_*>\theta$, all these arguments eventually lie in $[0,e^{M_*C_n}]$. The established Laplace error bounds vanish under the respective mesh conditions, so $\E e^{-u V_n/a_n}\to p_\theta(T)$ for all fixed $u>0$. For any $c>0$, $\Pp(V_n\le ca_n)\le e^{uc}\E e^{-u V_n/a_n}$, while $\Pp(V_n\le ca_n)\ge\E e^{-u V_n/a_n}-e^{-uc}$. Send $n\to\infty$, then $u\downarrow0$ in the upper bound and $u\uparrow\infty$ in the lower bound. For frozen memory, $N_n=\lceil C_n^{2/\alpha-1+\gamma}\rceil$ gives $h_nd_n^2/C_n\to0$. For conditional-mean interpolation $N_n=\lceil C_n^{3/(2\alpha)+\gamma}\rceil$ gives $h_nd_n^{3/2}\to0$. Together with Lemma~\ref{l:inv} and Corollary~\ref{c:ppwindow}, this proves the separation.
\end{proof}
\subsection{Terminal splitting updates and financial consequences}\label{sec:splitting}
 Work in the basic model. Write $J=\mathsf J_n$ for the number of factors and suppress $n$ temporarily. By Lemma~\ref{l:w8factors}, $m(t)=\sum_l\omega_l e^{-\rho_l t}$. In the finite-factor representation $X=\sum_i w_i U_i$ with $dU_i=(-\lambda_i U_i+b)dt+\nu\sqrt X\,dB$, define $P_l=-\sum_i w_iU_i/(\lambda_i-\rho_l)$. Then
 \[
 dX=(Cb-dX+\textstyle\sum_l\omega_lP_l)dt+\nu C\sqrt X\,dB,
 \qquad P_l'=X-\rho_lP_l.
 \]
 Indeed $\sum_iw_i/(\lambda_i-\rho_l)=0$. The memory identity at $-\lambda_i$ gives $\sum_l\omega_l/(\rho_l-\lambda_i)=d-\lambda_i$. To verify invertibility, suppose all coordinates vanish. Then the numerator of $\sum_iw_iU_i/(z+\lambda_i)$ has degree at most $J-2$ and vanishes at $J-1$ distinct points $-\rho_l$, hence all residues vanish. The case $J=1$ is immediate. These coordinates turn the drift into a linear system with nonnegative off-diagonal entries and nonnegative forcing. A common factor increment changes $X$ and leaves every $P_l$ unchanged. Nonnegative diffusion updates thus preserve this orthant. The map $QU=(P_1,\ldots,P_{J-1},X)^\top$ thus gives an admissible matrix in the sense of \cite[Definition 1]{AJBBstate}. Its last row is $w^\top$, $Q\mathbf{1}=Ce_J$, and $Q\operatorname{diag}(\lambda_i)Q^{-1}$ has nonpositive off-diagonal entries. In the notation of \cite[Theorem 2]{AJBBstate}, our factor dynamics have $y_0=0$ and hence $\mu=0$. That theorem gives a weak solution taking values in $Q^{-1}\R_+^J$ for each initial vector in this cone. The Bayer--Breneis Strang scheme preserves the cone by \cite[Theorem 3]{AJBBstate}. The equations for the memory coordinates also appear, up to rescaling, in the proof of Lemma~5.3 of \cite{H}. The last stage of the splitting determines the following bounds.
\begin{thm}[Obstructions from drift and pure-diffusion terminal stages]\label{t:splitlimits}
 Let $h_n=T/N_n$ and $\tau_n\ge c h_n$ for fixed $c>0$.
 \begin{enumerate}
 \item If a nonnegative splitting scheme in the above coordinates ends with the full drift flow of length $\tau_n$, its terminal value satisfies
 \[
 V_n\ge (C_nb/d_n)(1-e^{-d_n\tau_n})\gtrsim C_n\min(h_n,d_n^{-1})\quad\text{a.s.}
 \]
 For each fixed $\theta>0$, positive mass in $[0,e^{-\theta C_n}]$ eventually requires $N_n\gtrsim C_ne^{\theta C_n}$.
 \item If the last stage is an exact independent pure diffusion transition $dV=\nu C_n\sqrt V\,dB$ from any nonnegative input, then
 \[
 0\le\Pp(V_n\le a)-\Pp(V_n=0)\le\frac{2a}{\nu^2 C_n^2\tau_n},\qquad a>0.
 \]
 Preservation of two fixed depths $0<\theta_1<\theta_2$ requires $N_n\gtrsim C_n^2e^{\theta_1 C_n}$.
 \end{enumerate}
 In particular, subexponential step counts $\log N_n=o(C_n)$ cannot preserve two positive depths by either terminal stage, even if the choice between the two stages is made using the input information.
\end{thm}
\begin{proof}
 During the full drift flow $X'\ge C_nb-d_nX$. Comparison with the zero-start scalar linear equation yields the asserted lower bound. Since $C_n/d_n$ is polynomially small, it exceeds every fixed positive exponential window eventually, so $h_n\lesssim e^{-\theta C_n}/C_n$ is necessary.
 For a pure diffusion step of length $\tau_n$, put $s=\nu^2 C_n^2\tau_n/2$. Conditional on the input $x$, the transform is $\exp[-xq/(1+sq)]$. The mixing index is Poisson with mean $x/s$. The zero index gives an atom at zero and positive integer indices give gamma variables with scale $s$. For each positive index $j$, the gamma density is $s^{-1}e^{-y/s}(y/s)^{j-1}/(j-1)!\le1/s$. The same bound holds after mixing and averaging over the input. The difference between the two window probabilities is thus at most $e^{-\theta_1 C_n}/s$. Their limiting difference $p_{\theta_1}(T)-p_{\theta_2}(T)$ is strictly positive by \cite[Theorem 4.6]{companion}, giving necessity. Both estimates are uniform in the input, so they also cover the input-dependent choice of final stage.
\end{proof}
The drift--diffusion--drift Strang composition in \cite[Eq. (11)]{BBsim} has precisely the first terminal stage, with $\tau_n=h_n/2$, for its nonnegative variance update in the basic model. The pure-diffusion result concerns the exact transition. In particular, any fixed finite linear combination of expectations from drift-terminal schemes with subexponential step counts also evaluates the shrinking-strike put in Proposition~\ref{p:varianceput} to zero eventually, irrespective of its extrapolation weights.

The drift-split Ninomiya--Victoir method of Shinozaki~\cite[Proposition 3.1 and Eq.~(15)]{Shinozaki} separates a different drift. In our normalization its nonnegativity condition $4\theta-G^{(N)}(0)\nu^2>0$ reads $4b>\nu^2 C_n$. The method separates the factor decay (AR) and the Stratonovich-corrected stochastic-component drift (SC). Its last AR half-step is not the full drift stage of Theorem~\ref{t:splitlimits}. In the zero-initial-state basic model with all factor initial values zero, the initial AR half-step leaves the initial factors unchanged, and the first SC half-step takes the aggregate state to $(C_n h_n/2)(b-\nu^2 C_n/4)$. For all sufficiently large $n$ this is negative, so the ensuing square-root flow $\exp(\sqrt{h_n}\,\eta_1V_1)$ of \cite[Eq.~(14)]{Shinozaki} is not defined at this state. The same sign holds with positive mean reversion, since the factor $(1-e^{-t\lambda C_n})/\lambda$ in that flow is positive. The sign is independent of the positive step size. Here $C_n$ diverges with the model parameters held fixed. The nonnegativity result and tests in \cite{Shinozaki} concern a finite-factor parameter range. The alternative moment-matching updates mentioned in \cite[Remark 8]{Shinozaki} are distinct algorithms.
\begin{prop}[Shrinking-strike terminal variance puts]\label{p:varianceput}
 Let $K_n=e^{-\theta C_n}$ with $\theta>0$. For the nonnegative continuous-time terminal state,
 \[
 K_n^{-1}\E(K_n-X_T^n)^+\to p_\theta(T).
 \]
 Any nonnegative approximation preserving the profile at all positive depths has the same normalized price limit. A scheme with a terminal lower bound strictly exceeding $K_n$ has zero put price and relative price error one whenever the true price is positive. In particular this holds eventually for the drift-terminal splitting of Theorem~\ref{t:splitlimits} with $\log N_n=o(C_n)$.
\end{prop}
\begin{proof}
 For $0<\varepsilon<1$ the normalized put is between $(1-\varepsilon)\Pp(X_T^n\le\varepsilon K_n)$ and $\Pp(X_T^n\le K_n)$. The two window masses have the same limit by continuity of the profile (or by squeezing between fixed depths). Send $\varepsilon\downarrow0$. The argument applies to any profile-preserving nonnegative approximation. The lower bound on terminal values makes the put identically zero, while $p_\theta(T)>0$ implies a positive true price eventually.
\end{proof}
This shrinking-strike variance put illustrates sensitivity to boundary probabilities in a stylized setting. The relative error can equal one while the absolute error is at most $K_n$. For a fixed strike $K$, the put price integrates the distribution function over $[0,K]$. A discrepancy confined to $[0,a]$ thus changes the price by at most $a$. For a fixed smooth payoff $f$, integration by parts gives the bound $a\sup_{[0,a]}|f'|$ for the same discrepancy.
\subsection{Joint weak approximation and bounded Brownian information}\label{sec:jointweak}
We return to the general parameters of \eqref{eq:cont}. Let $(X,W)$ denote a nonnegative continuous weak solution of the limiting equation and its Brownian motion.
\begin{prop}[Joint approximation by CIR updates]\label{p:jointweak}
 We have $(X^n,B)\Rightarrow(X,W)$ in the locally uniform topology. For either CIR scheme of Theorem~\ref{t:separation}, solved on the complete Brownian path within each cell, the stated polynomial meshes give $(Z_T,B)\Rightarrow(X_T,W)$. Joint endpoint-increment sampling using an independent auxiliary random variable in each cell has the same joint terminal limit with the piecewise linear interpolation of the simulated Brownian grid.
\end{prop}
\begin{proof}
 We first prove joint convergence of the exact regularizations and their drivers. By \cite[Lemmas 3.1 and 3.3]{companion}, the state paths are tight on compact time intervals, their moments of every fixed order are uniformly bounded, and the first-kind resolvents converge locally weakly with locally bounded masses. Hence $(X^n,B)$ is tight on the product of continuous path spaces (with the locally uniform topology). In any subsequential limit $(X,W)$, the martingales
 \[
 M_t^n=(L_n*(X^n-x_0))(t)-\int_0^t(b-\lambda X_s^n)ds=\nu\int_0^t\sqrt{X_s^n}\,dB_s
 \]
 converge jointly with the two paths to the corresponding resolvent expression $M_t=(L*(X-x_0))(t)-\int_0^t(b-\lambda X_s)ds$, where $L$ is the limiting resolvent density. Indeed the convolution converges locally uniformly under a Skorokhod representation, as in the proof of \cite[Lemma 3.3]{companion}. In addition to the martingale identities for $B$, $B^2-t$, $M^n$ and $(M^n)^2-\nu^2\int_0^\cdot X_s^n ds$, pass the identity for
 \[
 M_t^n B_t-\nu\int_0^t\sqrt{X_s^n}\,ds
 \]
 to the limit, testing against bounded continuous functions of the two past paths. Uniform moments and BDG give uniform integrability of all these terms. A monotone-class argument extends the identities to bounded measurable functions of the past. The resulting continuous martingales are also martingales in the usual augmentation of the joint natural filtration. Thus $W$ is Brownian, $\langle M\rangle_t=\nu^2\int_0^t X_s ds$ and $\langle M,W\rangle_t=\nu\int_0^t\sqrt{X_s}\,ds$. The martingale $M-\nu\int\sqrt{X}\,dW$ has zero bracket and starts at zero. Convolution with $k$ recovers the limiting Volterra equation on this same Brownian space. The stochastic Fubini argument is that of \cite[Lemma 3.3]{companion}. 

To identify the joint law, we use an orthogonal change of Brownian motions. Huber \cite[Lemma 8.15]{H} proves joint uniqueness for a larger class of inputs. For the constant initial state considered here we adapt the argument of Cherny \cite{Cherny} for SDEs. The law of $X$ is unique by \cite[Theorem 6.1(i)]{ALP}, with the hypotheses verified in \cite[Lemma 3.3]{companion}. In any weak solution, the first-kind resolvent recovers $M$ from $X$. Adjoin an independent Brownian motion $W'$ and put $P_s=\ind_{\{X_s>0\}}$. Define
\[
 dW^1=P\,dW+(1-P)dW',\qquad
 dW^2=(1-P)dW+P\,dW',
 \qquad W^1_0=W^2_0=0.
\]
The pair is Brownian in the enlarged filtration by L\'evy's characterization, and $W^1$ drives the same solution $X$. Moreover $W^1$ remains Brownian if the entire path of $W^2$ is revealed initially. Indeed the two future increment processes are independent of each other and jointly independent of the past. Hence reweighting by any bounded strictly positive density depending only on $W^2$ leaves $W^1$ Brownian. Under the equivalent measure the stochastic integrals agree by approximation with predictable sums. In particular, for any bounded measurable $g$ of $W^2$ with mean zero, use the density $1+\epsilon g(W^2)$ with $\epsilon>0$ small. Uniqueness in law for the state gives $\E[f(X)g(W^2)]=0$ for every bounded measurable $f$. Thus $X$ and $W^2$ are independent.

For $\epsilon>0$, consider the process
\[
 W^{(\epsilon)}_t=
 \int_0^t\frac{dM_s}{\nu\sqrt{X_s+\epsilon}}
 +\int_0^t\frac{\epsilon}{X_s+\epsilon}\,dW^2_s .
\]
Its joint law with $X$ is determined by that of $(X,W^2)$, since for fixed $\epsilon$ both continuous integrands admit left-endpoint approximations. In the first integral the coefficient of $dW$ tends to $P$ and in the second the coefficient of $dW^2$ tends to $1-P$. Bounded convergence and Doob's inequality give convergence in $L^2$ of the uniform norm on compact intervals to $\int P\,dW+\int(1-P)dW^2=W$. This proves joint uniqueness and hence $(X^n,B)\Rightarrow(X,W)$.

 The full-path estimates \eqref{eq:fullres} and Theorem~\ref{t:cmweak} give $\E|Z_T-X_T^n|\to0$. Joint weak convergence follows by Slutsky's theorem. Since the Brownian marginal law is fixed, bounded measurable functions of the Brownian path can be approximated in $L^1$ by bounded continuous functions. This yields stable convergence of the terminal samples relative to the Brownian sigma-field, with the limit realized on an extension by disintegration given $W$. For the second assertion, use regular conditional endpoint laws given the cell input and Brownian increment, realized by independent uniforms. Recursion preserves the joint law of the endpoint sequence and Brownian increments because each cell's coefficients are determined by the previous grid states. The interpolation error tends to zero in probability in the uniform path norm. The statement concerns ideal transition sampling and its joint law.
\end{proof}
\begin{thm}[Information from a bounded number of observations]\label{t:boundedinfo}
Under the assumptions of Theorem~\ref{t:main}, let $(F_n,F)$ be either $(X_T^n,X_T)$ or $(A_T^n,A_T)$, where $A_T=\int_0^T X_s\,ds$. For each $T>0$,
\begin{equation}\label{eq:fullnoise}
 V_T(F):=\E\Var(F\mid W_{[0,T]})>0.
\end{equation}
Let $m$ be fixed and $0=t_{n,0}<\cdots<t_{n,m}=T$ with $t_{n,j}\to t_j$. Put $\mathcal G_n=\sigma(B_{t_{n,j}}:0\le j\le m)$ and $\mathcal G_*^W=\sigma(W_{t_j}:0\le j\le m)$, deleting repeated times. Then
\[
 \lim_n\inf_{D\in L^2(\mathcal G_n)}\E|F_n-D|^2
 =\E\Var(F\mid\mathcal G_*^W)\ge V_T(F).
\]
The lower bound for the limit inferior is uniform over deterministic partitions with at most $m$ cells, including estimators using independent auxiliary randomness.
\end{thm}
\begin{proof}
We first prove \eqref{eq:fullnoise}. By Theorem~\ref{t:main} with expected budget $\lceil e^{C_n}\rceil$ there is $c>0$ such that for every bounded continuous function $g$ of finitely many Brownian observations at fixed times in $[0,T]$,
\[
 \E|F-g(W)|^2=\lim_n\E|F_n-g(B)|^2\ge c .
\]
The equality follows from the joint path convergence in Proposition~\ref{p:jointweak}, continuity of the two functionals and uniform moments above order two. The constant is independent of $g$ and of the number of observations, since any fixed count is eventually within the same budget. Such functions on dyadic grids are dense in $L^2(\sigma(W_s:s\le T))$ by martingale convergence and continuous approximation on each grid. Taking the infimum gives \eqref{eq:fullnoise}.

We next identify the error for varying partitions. On canonical Wiener space write $X^n=\Psi_n(B)$. Given deterministic $u\in L^2[0,T]$ with $\|u\|_2\le R$, set $Z=\Psi_n(B+\int_0^\cdot u(s)ds)$. The Cameron--Martin formula and uniform moments give $\sup_{n,t\le T}\E\sqrt{Z_t}\le K_R$. By equivalence of the shifted law the equation for $Z$ acquires the drift $\nu C_n\sqrt{Z_t}u(t)$. Put $e(t)=\E|Z_t-X_t^n|$. The local time of the difference at zero vanishes as in Section~\ref{sec:cir}. Tanaka's formula and positivity of $m_n$ give, almost everywhere,
\[
 e'(t)+(d_n+\lambda C_n)e(t)-(m_n*e)(t)
 \le \nu C_n K_R |u(t)|.
\]
Here the deterministic input, including $x_0\ell_n$, cancels. Convolution with $k_n^\lambda/C_n$ gives $e(t)\le K_R'\int_0^t(t-s)^{-\alpha}|u(s)|ds$. For the integral, integrate this bound in $t$ and use $(T-s)^{1-\alpha}\le T(T-s)^{-\alpha}$. Thus either functional satisfies
\begin{equation}\label{eq:cmshift}
 \E|F_n(B+\textstyle\int_0^\cdot u(s)ds)-F_n(B)|
 \le K_{R,T}\int_0^T(T-s)^{-\alpha}|u(s)|ds\le K'_{R,T}\|u\|_2 .
\end{equation}

Let $I_{n,j}=(t_{n,j-1},t_{n,j}]$, $e_{n,j}=\ind_{I_{n,j}}/\sqrt{|I_{n,j}|}$ and $Z_{n,j}=\int e_{n,j}dB$. The vector $Z_n$ has standard Gaussian law $\gamma_m$ and is independent of the bridge remainders. For bounded Lipschitz $f$, put $g_n(z)=\E[f(F_n)\mid Z_n=z]$. Translating $Z_n$ by $z'$ corresponds to using $u=\sum_jz'_je_{n,j}$ without changing the bridges. For a common version of $g_n$, integrate over the independent bridge coordinates, using the path with normalized increments $z$ or $z+z'$ and the same bridges. Translations preserve Gaussian null sets in finite dimensions. Conditional Jensen and \eqref{eq:cmshift} give
\[
 \int |g_n(z+z')-g_n(z)|\,\gamma_m(dz)\le K_{f,R,T}|z'|,\qquad |z'|\le R .
\]
On compact sets the Gaussian density is bounded below. Applying the Fr\'echet--Kolmogorov criterion after a smooth compact cutoff gives relative compactness in local $L^1$. Uniform boundedness and Gaussian tails then give relative compactness in $L^2(\gamma_m)$.

If $|I_{n,j}|\to0$, the shift $u=a_0 e_{n,j}$ has discrepancy at most $K_{f,|a_0|,T}|a_0||I_{n,j}|^{1/2-\alpha}/(1-\alpha)$ by \eqref{eq:cmshift}. Every subsequential limit is therefore invariant in local $L^1$ under rational translations of that coordinate, hence under all translations by continuity. It is independent of that coordinate almost everywhere. For the remaining coordinates, test $g_n$ against bounded continuous functions of the corresponding normalized increments. The intervals have positive limiting lengths, so joint path convergence identifies the limit as $\E[f(F)\mid\mathcal G_*^W]$ expressed in the surviving independent normals. Uniqueness gives convergence in $L^2(\gamma_m)$ along the entire sequence.

Take $f(x)=(x\vee0)\wedge L$ and let $L\to\infty$ using conditional Jensen and the uniform moments above order two. Subtracting the squared norm of the conditional mean from the second moment gives the asserted equality. The variance bound follows by inclusion of sigma-fields. For partitions with at most $m$ cells, first take a subsequence with fixed cell count and then convergent times. Independent randomization leaves the conditional mean unchanged.
\end{proof}

\begin{rem}[Two solutions with the same Brownian motion]\label{r:two}
Equation \eqref{eq:fullnoise} rules out a strong solution for every $x_0+b>0$, including positive initial states with $b=0$. By joint uniqueness in law (Proposition~\ref{p:jointweak} and its proof), \eqref{eq:fullnoise} holds for every weak solution $(X,W)$. Neither $X_T$ nor $A_T$ can be the limit in probability of a sequence of $\sigma(W_{[0,T]})$-measurable random variables. Indeed, an almost surely convergent subsequence would make the limit measurable with respect to the completed Brownian sigma-field, contradicting \eqref{eq:fullnoise}.

We can also construct two solutions driven by the same Brownian motion. Given $W$, draw two independent paths $X^1,X^2$ from the conditional law of $X$. For each $t$, the conditional law of $X_{[0,t]}$ given $W$ depends only on $W_{[0,t]}$, since future Brownian increments are independent of the past of the original pair. For bounded functions $f_1,f_2$ of the respective histories through $t$, the conditional expectation of their product given $W$ is the product of their conditional means. It is therefore measurable with respect to $W_{[0,t]}$. By a monotone class argument, future increments are independent of the joint past. Thus $W$ remains Brownian in the common filtration. Each pair retains the equation, since the stochastic convolution at fixed times is a limit in probability of sums formed from that pair, and continuity extends the identity from rational times. In particular
\[
 \E|X_T^1-X_T^2|^2=2V_T(X_T)>0,\qquad
 \E\left|\int_0^T(X_s^1-X_s^2)ds\right|^2=2V_T(A_T)>0.
\]
This recovers the failure of pathwise uniqueness proved in \cite[Theorem 8.1]{H} from the finite-kernel observation bounds. See also \cite[Theorem 1.1]{Neuman} for rough Heston.
\end{rem}

\section{Consequences for multilevel Monte Carlo}\label{sec:mlmc}
We consider the identity payoff and coupled corrections on the same Brownian motion. For multilevel cost estimates see \cite{Giles08,Giles15} and, for stochastic Volterra equations, \cite{RTY}. Put $\mathcal D_l=\sigma(B_{jT2^{-l}}:0\le j\le 2^l)$ and let $Y_l\in L^2(\mathcal D_l)$, suppressing $n$. Write $v_l=\Var(Y_l-Y_{l-1})$ for $l\ge1$, and $\Pi_l=\E[\,\cdot\mid\mathcal D_l]$.

\begin{proof}[Proof of Corollary~\ref{c:w66mlmc}]
Choose $P>\max(P_0,a/\beta)$ and a dyadic grid with $h_l\asymp C_n^{-P}$. The right side of \eqref{eq:impossibility} tends to zero, contrary to Theorem~\ref{t:main}. For \eqref{eq:mlmcimpossibility}, fixed-$n$ convergence and the triangle inequality for centered differences give
\[
 \sqrt{\err_n(2^l)}\le\sqrt{\Var(X_T^n-Y_l)}
 \le\sum_{j>l}\sqrt{v_j}\le
 \frac{\sqrt K C_n^{a/2}h_l^{\beta/2}}{1-2^{-\beta/2}}.
\]
The first inequality uses the grid estimator $Y_l+\E(X_T^n-Y_l)$. The same grids give a contradiction.
\end{proof}

A single implemented correction can recover less variance than the increment of the optimal projections. For example, if $\Pi_{l-1}F=0$, $\Pi_lF=F$, $\E F^2=1$, $Y_l=qF$ and $Y_{l-1}=0$, where $0<q<1$, the two variances are $q^2$ and one. For $a<l\le L$, telescoping gives
\begin{equation}\label{eq:bandproof}
 \sum_{l=a+1}^L\sqrt{v_l}\ge\sqrt{\Var(Y_L-Y_a)}
 \ge\norm{(I-\Pi_a)Y_L}\ge\sqrt{\err_n(2^a)}-\norm{Y_L-X_T^n}.
\end{equation}
The last inequality follows by applying $I-\Pi_a$ to $X_T^n$ and $Y_L-X_T^n$ separately and using contractivity. If independent sample means on these levels have sample counts $M_l$, costs $c_l\ge c_*2^l$ per sample and total sampling variance at most $\varepsilon^2$, Cauchy--Schwarz gives
\begin{equation}\label{eq:work}
 \operatorname{Work}_{(a,L]}=\sum_{l=a+1}^LM_lc_l
 \ge \varepsilon^{-2}\left(\sum_{l=a+1}^L\sqrt{c_lv_l}\right)^2 .
\end{equation}

\begin{cor}[Strong terminal accuracy]\label{c:mlmcwork}
Assume \eqref{eq:kernel} and \eqref{eq:cont}. If $\E|Y_{L_n}-X_T^n|^2=o(1)$, then for each fixed $\mathsf A>0$ and $l_A=\lfloor\mathsf A C_n/\log 2\rfloor$ we have $L_n>l_A$ eventually and
\[
 \operatorname{Work}_{(l_A,L_n]}\gtrsim_{\mathsf A}
 \varepsilon_n^{-2}e^{\mathsf A C_n}.
\]
More precisely, if $\E|Y_{L_n}-X_T^n|^2\le e^{-u_n}$ with $u_n\to\infty$, then the work of the full hierarchy with total sampling variance at most $\varepsilon_n^2$ satisfies
\[
 \liminf_n\frac{\log(\varepsilon_n^2\operatorname{Work}_n)}{C_n u_n}
 \ge\frac{\nu^2}{2b_\partial(T)}.
\]
\end{cor}
\begin{proof}
Theorem~\ref{t:main} bounds $\err_n(2^{l_A})$ below by a positive constant. Grid inclusion forces $L_n>l_A$. Apply \eqref{eq:bandproof} and \eqref{eq:work}. For the second assertion let $a_n=\lfloor(1-\zeta)C_nu_n/(\gamma_T\log2)\rfloor$ with $0<\zeta<1$. By \eqref{eq:main}, $\err_n(2^{a_n})=\exp(-(1-\zeta+o(1))u_n)$, so again $L_n>a_n$. The right side of \eqref{eq:bandproof} is at least half the square root of this error eventually. Thus $\varepsilon_n^2\operatorname{Work}_n\gtrsim 2^{a_n}\exp(-(1-\zeta+o(1))u_n)$. Take logarithms and let $\zeta\downarrow0$.
\end{proof}

\begin{thm}[Euler corrections on exponential grids]\label{t:ppband}
For each fixed $\mathsf A>0$ there is a fixed $\mathsf B>\mathsf A$ such that the following holds for both schemes \eqref{eq:eulerboth}. Consider nested uniform grids of widths $h_A\asymp e^{-\mathsf A C_n}$ and $h_B\asymp e^{-\mathsf B C_n}$. With $\mathcal G_A$ the coarse record and $Y^{h_B}$ the fine approximation,
\[
 \inf_{D_A\in L^2(\mathcal G_A)}\Var(Y_T^{h_B}-D_A)
 =\E\Var(Y_T^{h_B}\mid\mathcal G_A)\ge c_{\mathsf A}>0
\]
for all sufficiently large $n$.
\end{thm}
\begin{proof}
Let $\Pi_A$ denote the coarse projection. Part 1 of Theorem~\ref{t:main} gives $\norm{(I-\Pi_A)X_T^n}\ge d_A>0$ for all large $n$, uniformly for counts at most $\exp((\mathsf A+1)C_n)$. For $\mathsf B>4$, \eqref{eq:log} gives $\limsup_n\norm{Y_T^{h_B}-X_T^n}^2\le K e^{-\gamma_T\mathsf B}$ with $K$ independent of $\mathsf B$. Choose $\mathsf B$ so that the fine $L^2$ error is eventually at most $d_A/2$. The reverse triangle inequality gives $\norm{(I-\Pi_A)Y_T^{h_B}}\ge d_A/2$. The equality follows by conditioning.
\end{proof}

\begin{cor}\label{c:ppmlmc}
Take $\mathsf A,\mathsf B$ as in Theorem~\ref{t:ppband} and set $l_A=\lfloor\mathsf A C_n/\log 2\rfloor$, $l_B=\lfloor\mathsf B C_n/\log 2\rfloor$. For either dyadic Euler hierarchy,
\[
 \sum_{l_A<l\le l_B}\sqrt{v_l}\gtrsim1,\qquad
 \max_{l_A<l\le l_B}v_l\gtrsim C_n^{-2},\qquad
 \operatorname{Work}_{(l_A,l_B]}\gtrsim\varepsilon_n^{-2}e^{\mathsf A C_n}.
\]
The constants may depend on the two exponents. The work bound assumes the sampling conditions of \eqref{eq:work} on this range of levels.
\end{cor}
\begin{proof}
Take $D_A=Y_{l_A}$ in Theorem~\ref{t:ppband}. Centered telescoping gives the first bound. There are $O(C_n)$ terms, giving the second. Apply \eqref{eq:work} to obtain the third.
\end{proof}
The factor $C_n^{-2}$ is sharp for the inference from the final residual alone. On $m\asymp C_n$ levels let $\xi$ have variance one, be measurable on the first fine grid and conditionally centered given the coarse grid. Set $Y_{l_A+k}=(k/m)\xi$ for $0\le k\le m$. Then the final residual has variance one and each adjacent variance equals $m^{-2}$.

\section{Discussion}
The boundary decay rate $\gamma_T$ is the reciprocal of the leading coefficient in the logarithmic cost of strong approximation. For both targets the asymptotics concern $C_n\to\infty$. Accuracy at a fixed factor count requires separate estimates. A limit for the information error when $\log N_n/C_n\to a\in(0,\infty)$ would require finer control of the contributions from different histories. Such a limit could determine the leading constant at a prescribed fixed accuracy.

Chronological sampling leaves a fresh Brownian increment after every decision. An algorithm that revisits a previously sampled interval can use both endpoint values in choosing its next point. The proof of Proposition~\ref{p:local} uses the former information structure. The complexity of the latter problem remains open.

For positive-part Euler in the basic model, Corollary~\ref{c:ppwindow} gives the upper bound $\Pp(|Y_T^h|\le e^{-\theta C_n})\le K(\log C_n)/C_n$ when $N_n\asymp e^{\theta C_n}$. It remains to determine which polynomial factors in $N_n\asymp C_n^\rho e^{\theta C_n}$ suffice to recover $p_\theta(T)$.

For multilevel estimation, the lower bounds concern strongly accurate terminal levels or a specified range of common-noise corrections. The cost of estimating a particular expectation can be much smaller. For example, the expectation of the terminal variance is available from a deterministic linear equation. Determining adjacent correction variances for individual schemes and payoffs requires further estimates.

Joint weak convergence alone can lose information even at a single observation time. Let $U=\Phi(B_T/\sqrt T)$, with $\Phi$ the standard normal distribution function, and let $Y_n=\{nU\}$ be the fractional part. Then $Y_n$ is recovered exactly from $B_T$. Nevertheless $(B,Y_n)$ converges weakly to $(B,V)$, where $V$ is uniform on $[0,1]$ and independent of $B$. Indeed, for a bounded continuous path functional $f$ and a continuous function $g$ on $[0,1]$, conditioning on $U$ reduces $\E[f(B)g(Y_n)]$ to an integral of $g(\{n u\})$ against an $L^1[0,1]$ function. Approximation by step functions gives convergence to $\E f(B)\int_0^1g(v)\,dv$. Tightness and product tests identify the joint limit. The conditional variance given the path thus jumps from zero to $1/12$ in the limit.
\appendix
\section{Uniform grids for a deterministic immigration rate}\label{app:regeneration}
For comparison with Proposition~\ref{p:local}, we give two estimates for the uniform grid in \eqref{eq:cir}. When the two immigration rates coincide, order is preserved after each bridge. This gives the exponent $\delta/2$ for the lower bound on the mean absolute error, and permits a fixed relative variation of the immigration in the square-root estimate. In this appendix $\G_M$ is generated by $B_{j/M}$, $0\le j\le M$.
\begin{lem}[Regenerative coupling for time-dependent immigration]\label{l:w67inhom}
There is $\epsilon_0>0$ such that, for deterministic continuous $a(t)\in[(1-\epsilon)\delta,\delta]$, $0\le\epsilon\le\epsilon_0$, a coupling of two copies of \eqref{eq:cir} with identical values of the driving Brownian motions on the grid $j/M$ has the following properties. For $M\ge5$, put $h_*=1/M$. Each trial starts at a common zero $r$, shares the Brownian path up to $u=\lceil Mr\rceil/M$, regenerates independent bridges on $[u,u+h_*]$ conditional on their common increment, and shares the Brownian path thereafter until the upper state hits zero. For each trial starting at $r\le1/2$, write $v=u+h_*$ and let $S_r$ be the event that the upper state in the common-noise continuation is strictly positive on $[v,1]$. A trial is successful precisely on $S_r$. Conditional on the generated information at the trial start,
\begin{equation}\label{eq:trials}
 \E_r|Z_v^1-Z_v^2|\ge c\delta h_*,\qquad
 \Pp_r(S_r)\le K\delta h_*^{1-\delta/2}.
\end{equation}
The successful trials starting at $r\le1/2$ are disjoint and their union has probability at least $c\delta$. In particular
\[
 \inf_{D\in L^1(\G_M)}\E|Z_1-D|\ge c\delta M^{-\delta/2}.
\]
\end{lem}
\begin{proof}
We adapt the regeneration construction of \cite{HJ} to deterministic time-dependent immigration. For $M\ge5$ write $h=h_*$ and initialize the first trial at $r_0=0$. All trials start at a common zero of the two states. Let $\mathcal H_j$ be the history generated up to the start $r_j$ of trial $j$, including both stopped paths and the trial times. Conditional on $\mathcal H_j$, the time $r_j$ is fixed. Put $u_j=h\lceil r_j/h\rceil$ and $v_j=u_j+h$. If $v_j>1$, use a fresh shared Brownian path until time one and terminate. Otherwise perform the following steps.

First use a fresh shared Brownian motion on $[r_j,u_j]$. Independently of this prefix and $\mathcal H_j$, generate $G_j\sim\mathcal N(0,h)$ and independent standard bridges $\beta_j^1,\beta_j^2$ on $[0,1]$. The increments within the cell are
\[
 W_j^i(s)=\frac{s}{h}G_j+\sqrt h\,\beta_j^i(s/h),\qquad 0\le s\le h,\quad i=1,2.
\]
 Each is a centered Gaussian process with covariance $\min(s,t)$ and common endpoint $G_j$. Solve the two CIR equations on the respective paths, using their strong solution maps and the deterministic immigration shifted by the trial time. At $v_j$ order the two states. Generate a fresh common Wiener path independent of the histories through $v_j$. In the hypothetical continuation with this path to time one, write $\widehat X^j\ge\widehat Y^j$ for the ordered solutions on $[v_j,1]$. Order is preserved by continuity and pathwise uniqueness at a meeting time. Define
\[
 \sigma_j=\inf\{t\in[v_j,1]:\widehat X_t^j=0\},\qquad
 S_j=\{\sigma_j=\infty\},
\]
 where the infimum of the empty set is infinity. Follow this continuation until $\sigma_j\wedge1$. If $\sigma_j<1$, the states coincide at zero and the next trial starts at $r_{j+1}=\sigma_j$. Otherwise terminate. If $\sigma_j=1$, the terminal states both vanish and the trial is not counted as successful. Every completed trial uses at least one full cell, so there are at most $M$ full trials.

The stopping time $\sigma_j\wedge1$ belongs to the filtration of the fresh common Wiener path enlarged by the histories through $v_j$. This enlargement is independent of the new path. At a restart the strong Markov property therefore permits replacing the unused future by a fresh Wiener path. The common prefix has Wiener law conditional on the start history. Each marginal bridge cell has conditional Wiener law given the histories through $u_j$, and the following shared segment has Wiener law given the histories through $v_j$. Concatenation at these grid points and stopping times shows inductively that each marginal path is Brownian in its own natural filtration. Equal increments on shared segments and equal cell endpoints imply identical observations at every grid point. We use It\^o's formula within the bridge cell only for a single marginal, never in a filtration revealing the two full bridges in advance.

For $r_j\le1/2$, the full cell fits and $v_j-r_j\le2h$. In the following estimates $\E_j$ and $\Pp_j$ denote conditional expectation and probability given $\mathcal H_j$. Rescale time and state by $h$, and compare each marginal on the rescaled prefix and cell to the constant-immigration $\delta$ CIR on the same marginal Brownian path. Tanaka's formula (zero local time for the difference) bounds the scaled terminal mean absolute discrepancy by $2\epsilon\delta$ per marginal. The rescaled decay is $\kappa h$, and the prefix length belongs to $[0,1]$. Lemma~\ref{l:w30seed} then gives $\E_j|Z^1_{v_j}-Z^2_{v_j}|\ge c\delta h$, provided $\epsilon_0$ is sufficiently small. The estimates are uniform in the realized start time and the allowed immigration functions.

In the hypothetical continuation, $a(t)\le\delta$ by the one-sided immigration assumption in Lemma~\ref{l:w67inhom}. Thus the two marginal processes from $r_j$ are bounded above by constant-immigration $\delta$ CIR comparators, each started at zero and driven by the respective marginal Brownian motion. In particular, the survival exponent uses the same dimension $\delta$. Survival of the upper state implies that at least one comparator stays positive on $[r_j+2h,r_j+1/2]\subset[v_j,1]$. Conditional on $\mathcal H_j$, Lemma~\ref{l:w30survival} and a union bound yield $\Pp_j(S_j)\le K\delta h^{1-\delta/2}$, since $4h\le4/5$.

On the actual path define $A_j$ as the event that trial $j$ is reached with $r_j\le1/2$ (and set subsequent contributions to zero after termination). The events $A_j\cap S_j$ are disjoint. Their union contains the event that the first marginal stays strictly positive on $[1/2,1]$ since any restart in that interval would give a common zero, and the final trial starting before $1/2$ has room for a full cell. Lower comparison with the constant-immigration $(1-\epsilon)\delta$ CIR and Lemma~\ref{l:w30survival} at $s=1/2,t=1$ give
\[
 \sum_j\E[\ind_{A_j}\Pp_j(S_j)]\ge c\delta.
\]
 The uniform constant here uses $\epsilon_0<1$.

In the hypothetical continuation the expected terminal difference is $e^{-\kappa(1-v_j)}\E_j|Z^1_{v_j}-Z^2_{v_j}|$. The difference vanishes when $\sigma_j\le1$, since the two solutions coalesce. On $S_j$ the hypothetical continuation agrees with the actual pair until time one. Thus, on $A_j$,
\[
 \E_j[\ind_{S_j}|\widehat X^j_1-\widehat Y^j_1|]
 \ge c\delta h\ge c' h^{\delta/2}\Pp_j(S_j).
\]
 Summing these conditional contributions gives $\E|Z_1^1-Z_1^2|\ge c\delta h^{\delta/2}$. The same grid estimator applied to either path has the same marginal error. The triangle inequality gives the lower bound in the lemma. For $M<5$, refine to $5M$ equidistant cells, use inclusion of the observation sigma-fields, and absorb $5^{-\delta/2}$ into the uniform constant.
\end{proof}
\begin{lem}[Homogeneous subsolution for ordered CIR pairs]\label{l:w68sub}
Fix $0<\vartheta\le1/8$, $e=\vartheta/16$, $p=1+\vartheta\delta$, and set
\[
 f(r)=\frac{(1-r)^2}{1-r+e},\qquad F(x,y)=x^pf(y/x)\quad(0\le y\le x,\ x>0),\quad F(0,0)=0.
\]
For sufficiently small $\delta>0$, any common-noise ordered pair of CIR solutions with $0\le a(t)\le\delta$ and $0\le\kappa\le\bar\kappa$ has $e^{p\kappa t}F(X_t,Y_t)$ a submartingale (with initial moments of order strictly larger than $p$). Moreover
\begin{equation}\label{eq:Fequiv}
 \frac{x^{p-2}(x-y)^2}{1+e}\le F(x,y)\le\frac4e x^{p-1}(\sqrt x-\sqrt y)^2.
\end{equation}
\end{lem}
\begin{proof}
Write $r=y/x$, $z=1-r$, $s=e/(z+e)$. The ratio has diffusion $2(\sqrt r-r)/\sqrt x$ and drift $[a(t)(1-r)+4(r-\sqrt r)]/x$. The product rule gives
\begin{align*}
 (\mathcal L_t+p\kappa)F=x^{p-1}\{&p(a+2(p-1))f(r)\\
 &+[a(1-r)+4(p-1)(\sqrt r-r)]f'(r)\\
 &+2r(1-\sqrt r)^2f''(r)\}.
\end{align*}
For $r<1$, divide the braces by $f(r)$, using $f'/f=-(1+s)/z$ and $f''/f=2e^2/(z^2(z+e)^2)$. The result is
\begin{equation*}
 a(p-1-s)+2p(p-1)-4(p-1)\frac{\sqrt r}{1+\sqrt r}(1+s)
 +\frac{4re^2}{(1+\sqrt r)^2(z+e)^2}.
\end{equation*}
For $0\le r\le1/16$, $s\le2e$, $\sqrt r/(1+\sqrt r)\le1/5$, so even dropping the last term gives the positive lower bound $-2e\delta+2\vartheta\delta-(4/5)\vartheta\delta(1+2e)$. For $1/16\le r<1$, the last term is at least $e^2/[16(1+e)^2]$, while negative terms are bounded in absolute value by $(1+4\vartheta)\delta$. Choose $\delta$ small enough. At $r=1$ the generator is zero. On $x>0$ the function extends smoothly across $y=0$. If the upper state hits zero, the two paths coalesce by pathwise uniqueness. Stop the upper state away from zero and infinity and apply It\^o's formula. The lower stopping value vanishes as $O(x^p)$, and the upper stopping is removed by CIR maximal moment bounds and uniform integrability. This proves the conditional submartingale inequality. The bounds \eqref{eq:Fequiv} follow from $z=(1-\sqrt r)(1+\sqrt r)$.
\end{proof}
\begin{thm}[Square-root information bound at small dimension]\label{t:w68root}
Under the assumptions of Lemma~\ref{l:w67inhom}, for each fixed $\zeta>0$ there exist $c_\zeta,\delta_\zeta>0$ such that for $0<\delta\le\delta_\zeta$ and every $M\ge1$,
\begin{equation}\label{eq:w68root}
 \inf_{D\in L^2(\G_M)}\E|\sqrt{Z_1}-D|^2\ge c_\zeta\delta M^{-(1/2+\zeta)\delta}.
\end{equation}
The constants depend only on $\zeta,\bar\kappa,\bar\delta$ and the fixed $\epsilon_0$, uniformly for $Z_0=0$, $0<\delta\le\min(\bar\delta,\delta_\zeta)$, $0\le\kappa\le\bar\kappa$, every deterministic continuous $a:[0,1]\to[(1-\epsilon)\delta,\delta]$ with $0\le\epsilon\le\epsilon_0$, and all integers $M\ge1$.
\end{thm}
\begin{proof}
Use the coupling of Lemma~\ref{l:w67inhom}. For a trial starting at $r\le1/2$, order the terminal bridge states $X_v\ge Y_v$. The initial separation estimate gives $\E_r(X_v-Y_v)\ge c\delta h_*$. Upper comparison with the constant-immigration $\delta$ CIR from zero at $r$ yields $\E_r X_v^{2-p}\le K\delta h_*^{2-p}$. Indeed the gamma moment ratio $\Gamma(\delta/2+q)/\Gamma(\delta/2)$ is $O(\delta)$ uniformly in $q\in[1/2,1]$, and a maximum is bounded in moment by the sum of the two marginal moments. Cauchy--Schwarz in \eqref{eq:Fequiv} now gives
\[
 \E_r F(X_v,Y_v)\ge\frac{(\E_r(X_v-Y_v))^2}{(1+e)\E_r X_v^{2-p}}\ge c\delta h_*^p.
\]
Extend hypothetically by the common Brownian path until time one. The submartingale lemma gives $\E_r F(X_1,Y_1)\ge c\delta h_*^p$. This expectation is supported on $S_r$ since after a common zero the hypothetical pair coalesces and $F$ vanishes. On $S_r$ the hypothetical and actual continuations agree. With the trial notation of Appendix~\ref{app:regeneration}, \eqref{eq:trials} therefore gives
\[
 \E_j[\ind_{S_j}F(\widehat X_1^j,\widehat Y_1^j)]\ge c h_*^{p-1+\delta/2}\Pp_j(S_j)\quad\text{on }A_j.
\]
 Summing the expectations multiplied by $\ind_{A_j}$ over the disjoint successful trials, using $\sum_j\E[\ind_{A_j}\Pp_j(S_j)]\ge c\delta$, and ordering the actual terminal pair $X\ge Y$, gives
\[
 \E F(X,Y)\ge c_\vartheta\delta h_*^{(1/2+\vartheta)\delta}.
\]
Let $A=(\sqrt X-\sqrt Y)^2\le X$. Upper comparison gives $\E X^2\le K\delta$. H\"older's inequality and \eqref{eq:Fequiv} yield
\[
 \E F\le(4/e)\E[X^{p-1}A]\le(4/e)(\E A)^{2-p}(\E X^2)^{p-1}.
\]
Thus $\E A\ge c_\vartheta\delta h_*^{(1/2+\vartheta)\delta/(1-\vartheta\delta)}$. Choose $\vartheta$ sufficiently small, then $\delta_\zeta$ sufficiently small, so that $(1/2+\vartheta)/(1-\vartheta\delta)\le1/2+\zeta$. The common-grid triangle inequality gives $\E A\le4\E|\sqrt{Z_1}-D|^2$. Integer-multiple refinement deals with $M<5$. The coupling need not be conditionally independent.
\end{proof}
\section{Two estimates for equidistant observations}\label{app:equal}
Throughout this appendix we work in the basic model on the uniform grid. The stochastic convolution gives a representation of the grid error in terms of the uncertainty of the square root at earlier times. Projection onto the first Wiener chaos also gives a bound at each mesh width, including widths comparable to the reciprocal of the largest kernel rate.
\begin{thm}[Predictable-state information representation]\label{t:w4info}
Put $v_{n,j}=\E\Var(\sqrt{X_{t_j}^n}\mid\G_j)$. For $h\le1$,
\begin{equation}\label{eq:w4info}
 \left|\sqrt{\err_n(N)}-\nu\left(\sum_{j<N}v_{n,j}\int_{t_j}^{t_{j+1}}k_n(T-s)^2ds\right)^{1/2}\right|\le K h^{H/2}.
\end{equation}
The estimate holds uniformly for grid terminal times up to $T$.
\end{thm}
\begin{proof}
Monotonicity of $k_n$ implies for $\Delta>0$
\[
 \int_0^s(k_n(u+\Delta)-k_n(u))^2du\le\int_0^\Delta k_n(u)^2du\le K\Delta^{2H}.
\]
Use the Volterra representation, It\^o isometry and the uniform first moment to obtain $\E|X_t^n-X_s^n|^2\le K|t-s|^{2H}$. The deterministic input has increments $O(|t-s|^{1-\alpha})$. Write $\bar k_j=h^{-1}\int_{t_j}^{t_{j+1}}k_n(T-s)ds$. The squared error of projection of the kernel on cell constants is $O(h^{2H})$. The final cell contributes at most $\int_0^h k^2$, and other cells together at most $h\sum_{l\ge1}(k_n(lh)-k_n((l+1)h))^2\le h k_n(h)^2$. Define
\[
 Q_n=b\int_0^T k_n+\nu\sum_{j<N}\bar k_j\sqrt{X_{t_j}^n}\Delta B_j.
\]
The square-root H\"older inequality, the increment estimate, and the kernel projection bound give
\begin{align*}
 \norm{X_T^n-Q_n}^2
 &\le2\nu^2\int_0^T k_n(T-s)^2\E|X_s^n-X_{\pi_h(s)}^n|ds\\
 &\quad+2\nu^2\sum_{j<N}\int_{t_j}^{t_{j+1}}|k_n(T-s)-\bar k_j|^2\E X_{t_j}^n ds
 \le K(h^H+h^{2H}).
\end{align*}
Future grid increments are independent of the full past at $t_j$, hence $\E[\sqrt{X_{t_j}^n}\mid\G_N]=\E[\sqrt{X_{t_j}^n}\mid\G_j]$. The residual $Q_n-\E[Q_n\mid\G_N]$ is a predictable stochastic sum whose squared norm is $\nu^2\sum_j h\bar k_j^2v_{n,j}$. Projection contraction compares its norm to $\sqrt{\err_n(N)}$ within $\norm{X_T^n-Q_n}$. Replacing $h\bar k_j^2$ by the cell integral of $k_n^2$ changes the square root by $O(h^H)$, using $v_{n,j}\le\E X_{t_j}^n\le K$ and the kernel projection estimate. This proves \eqref{eq:w4info}. 
\end{proof}
\begin{thm}[Kernel-resolution lower bound]\label{t:lower}
For admissible kernels \eqref{eq:kernel} in the basic model, all sufficiently large $n$ and $0<h\le T/2$ satisfy
\[
 \err_n(N)\ge c\frac{h^2}{(h\vee\eta_n)^{1+2\alpha}}.
\]
\end{thm}
\begin{proof}
Set $a_n(t)=\E\sqrt{X_t^n}$ and $f_n(s)=k_n(T-s)a_n(s)$. In the basic model the affine Laplace transform is nonincreasing in $t$ (the logarithm is minus the time integral of a nonnegative Riccati solution times $b$). The identity $\sqrt{x}=(2\sqrt\pi)^{-1}\int_0^\infty(1-e^{-qx})q^{-3/2}dq$ implies that $a_n$ is nondecreasing. In the basic model $\E X_t^n=b\int_0^t k_n(u)du$. For $t\in[T/2,T]$ this is at least $b\int_0^{T/2} k_n(u)du$, which tends to a strictly positive limit by dominated convergence and \eqref{eq:kernel}. The uniform second moment bound follows from It\^o isometry and $k_n\le k\in L^2[0,T]$. H\"older's inequality $\E\sqrt{X}\ge(\E X)^{3/2}/(\E X^2)^{1/2}$ gives $a_n(t)\ge c>0$ on this interval. Let $P_h$ be the deterministic $L^2[0,T]$ projection onto cell constants. The centered Gaussian $U=\int_0^T(f_n-P_h f_n)dB$ is independent of the grid. By It\^o isometry, $\E[X_T^n U]=\nu\|f_n-P_h f_n\|_2^2$. Cauchy--Schwarz therefore bounds the information error below by $\nu^2\|f_n-P_h f_n\|_2^2$.

For $0\le u\le\eta_n$, $-k_n'(u)\ge e^{-\Lambda_n\eta_n}C_nd_n\ge c C_nd_n$. Hence on $[T-\eta_n,T]$, $f_n(t)-f_n(s)\ge c C_nd_n(t-s)$ for $s<t$. On each cell $I$ of length $h$ use
\[
 \int_I|f_n-\bar f_{n,I}|^2=\frac1{2h}\int_I\int_I|f_n(s)-f_n(t)|^2dsdt.
\]
If $h\le\eta_n$, sum over the final $\lfloor\eta_n/h\rfloor$ cells to get $c C_n^2d_n^2\eta_n h^2\asymp h^2\eta_n^{-1-2\alpha}$. For $h\ge\eta_n/\delta_*$ with a sufficiently small fixed $\delta_*>0$, compare lags $u\in[\delta_*h,2\delta_*h]$ and $v\in[h/2,h]$ in the last cell. Take $\delta_*<1/4$ with $c_T(2\delta_*)^{-\alpha}>2^\alpha$, using the lower constant $c_T$ of \eqref{eq:kernel}. Since $u\ge\eta_n$ and $v\ge h/2$, the lower bound on $k_n(u)$ and $k_n(v)\le v^{-\alpha}$ give $k_n(u)-k_n(v)\ge ch^{-\alpha}$, and monotonicity of $a_n$ transfers the same lower bound to the corresponding differences of $f_n$. The double integral gives $ch^{1-2\alpha}$. In the remaining range $\eta_n\le h<\eta_n/\delta_*$, the derivative lower bound $-k_n'\ge c_{\delta_*}C_nd_n$ holds throughout $[0,h]$, so the last-cell double integral is at least $c C_n^2d_n^2h^3\ge ch^{1-2\alpha}$. 
\end{proof}

\section*{Declarations}
\paragraph{Acknowledgements.} The author thanks Dai Taguchi for an exchange that helped motivate this research.

\paragraph{Institutional disclaimer.} This research was undertaken in the author's personal capacity and not on behalf of Sumitomo Mitsui Banking Corporation. The views expressed in this article are solely those of the author and do not necessarily reflect those of Sumitomo Mitsui Banking Corporation.

\paragraph{Statement on AI use.} The author used OpenAI's ChatGPT to explore proof strategies, develop draft arguments and check for gaps and counterexamples. It also assisted with literature searches, manuscript organization, drafting and English-language editing. The author formulated the research questions, selected the results, independently checked the main derivations and revised the manuscript. The author takes full responsibility for its contents.


\small
\begin{thebibliography}{99}
\setlength{\itemsep}{2pt}\setlength{\parskip}{0pt}
\bibitem{AJBBstate} E. Abi Jaber, C. Bayer and S. Breneis, State spaces of multifactor approximations of nonnegative Volterra processes, Stoch. Syst. 16 (2026), no. 4, 338--354, \href{https://doi.org/10.1287/stsy.2025.0101}{doi:10.1287/stsy.2025.0101}.
\bibitem{AJEMulti} E. Abi Jaber and O. El Euch, Multifactor approximation of rough volatility models, SIAM J. Financial Math. 10 (2019), 309--349.
\bibitem{ALP} E. Abi Jaber, M. Larsson and S. Pulido, Affine Volterra processes, Ann. Appl. Probab. 29 (2019), 3155--3200.
\bibitem{AlfonsiCIR} A. Alfonsi, Strong order one convergence of a drift implicit Euler scheme: application to the CIR process, Statist. Probab. Lett. 83 (2013), 602--607.
\bibitem{AlfonsiVolterra} A. Alfonsi, Nonnegativity preserving convolution kernels. Application to stochastic Volterra equations in closed convex domains and their approximation, Stochastic Process. Appl. 181 (2025), 104535.
\bibitem{AK} A. Alfonsi and A. Kebaier, Approximation of stochastic Volterra equations with kernels of completely monotone type, Math. Comp. 93 (2024), no. 346, 643--677.
\bibitem{BB} C. Bayer and S. Breneis, Markovian approximations of stochastic Volterra equations with the fractional kernel, Quant. Finance 23 (2023), no. 1, 53--70.
\bibitem{BBsim} C. Bayer and S. Breneis, Efficient option pricing in the rough Heston model using weak simulation schemes, Quant. Finance 24 (2024), no. 9, 1247--1261.
\bibitem{BBweak} C. Bayer and S. Breneis, Weak Markovian approximations of rough Heston, arXiv:2309.07023v1, 2023.
\bibitem{Cherny} A. S. Cherny, On the uniqueness in law and the pathwise uniqueness for stochastic differential equations, Theory Probab. Appl. 46 (2002), 406--419.
\bibitem{CR} A. Cozma and C. Reisinger, Strong order 1/2 convergence of full truncation Euler approximations to the Cox--Ingersoll--Ross process, IMA J. Numer. Anal. 40 (2020), 358--376.
\bibitem{DNA} S. Dereich, A. Neuenkirch and L. Szpruch, An Euler-type method for the strong approximation of the Cox--Ingersoll--Ross process, Proc. R. Soc. A 468 (2012), 1105--1115.
\bibitem{ERhedge} O. El Euch and M. Rosenbaum, Perfect hedging in rough Heston models, Ann. Appl. Probab. 28 (2018), 3813--3856.
\bibitem{Giles08} M. B. Giles, Multilevel Monte Carlo path simulation, Oper. Res. 56 (2008), 607--617.
\bibitem{Giles15} M. B. Giles, Multilevel Monte Carlo methods, Acta Numerica 24 (2015), 259--328.
\bibitem{HHadaptive} M. Hefter and A. Herzwurm, Optimal strong approximation of the one-dimensional squared Bessel process, Commun. Math. Sci. 15 (2017), 2121--2141.
\bibitem{HH} M. Hefter and A. Herzwurm, Strong convergence rates for Cox--Ingersoll--Ross processes---full parameter range, J. Math. Anal. Appl. 459 (2018), 1079--1101.
\bibitem{HHMG} M. Hefter, A. Herzwurm and T. M\"uller-Gronbach, Lower error bounds for strong approximation of scalar SDEs with non-Lipschitzian coefficients, Ann. Appl. Probab. 29 (2019), no. 1, 178--216.
\bibitem{HJ} M. Hefter and A. Jentzen, On arbitrarily slow convergence rates for strong numerical approximations of Cox--Ingersoll--Ross processes and squared Bessel processes, Finance and Stochastics 23 (2019), 139--172.
\bibitem{H} F. Huber, Pathwise non-uniqueness of the rough CIR and the rough Heston model, arXiv:2612.01310v1, 2026.
\bibitem{Hkernel} F. Huber, When does pathwise uniqueness fail for stochastic Volterra equations? A kernel criterion and the Mytnik--Salisbury threshold, arXiv:2612.11270v1, 2026.
\bibitem{Neuman} E. Neuman, Pathwise nonuniqueness in the rough Heston model, arXiv:2612.02277v1, 2026.
\bibitem{RTY} A. Richard, X. Tan and F. Yang, Discrete-time simulation of stochastic Volterra equations, Stochastic Process. Appl. 141 (2021), 109--138.
\bibitem{Shinozaki} Y. Shinozaki, Higher-order weak approximation for rough volatility models via Markovian approximation: drift-splitting time discretization and its extrapolation, Quant. Finance 26 (2026), no. 10, 1585--1604.
\bibitem{companion} A. Tanaka, Boundary Layer Limits for Markovian Approximations of the Volterra Square-Root Process, arXiv:2612.34446v1, 2026.
\bibitem{XZ} J. Xiong and J. Zheng, Pathwise nonuniqueness for fractional Volterra equations in the subcritical regime, arXiv:2612.05782v1, 2026.
\bibitem{Yaroslavtseva} L. Yaroslavtseva, On non-polynomial lower error bounds for adaptive strong approximation of SDEs, J. Complexity 42 (2017), 1--18.
\end{thebibliography}
\end{document}